\documentclass[11pt]{article}
\usepackage{lmodern}
\usepackage{amsmath, amsbsy, amssymb, amsthm, graphicx, tikz, subfiles, tocloft, longtable, xcolor, float, bm, url, hyperref}
\usepackage[margin=2.5cm]{geometry}
\usepackage{enumitem}
\usepackage[utf8]{inputenc}
\usepackage[english]{babel}
\usepackage{csquotes}
\usepackage{listings}
\usepackage{subcaption}
\usepackage{multirow}
\usepackage[table,xcdraw]{xcolor}
\usepackage[backend=biber,style=numeric,firstinits=true]{biblatex}
\usepackage{placeins}

\DeclareNameAlias{author}{last-first} 
\DeclareNameAlias{editor}{last-first}
\DeclareNameAlias{translator}{last-first}

\title{A self-consistent multispecies generalisation of the Richards and Gompertz models}
\author{C.P. Stickels, C.P. Chong, P.M. De Silva, C.E. Overton,  K. Pattni, K.S. Baker, K.J. Sharkey\footnote{Corresponding author Email: kjs@liverpool.ac.uk}}
\date{}
\begin{document}

\maketitle

\begin{abstract}
It has often been assumed that mathematical models of interacting species can be very general. However, a relatively under-appreciated self-consistency condition must be satisfied which significantly
constrains the possible ecological dynamics. Here, we apply this condition to construct the only feasible multispecies generalisation of the Richards growth law and also to obtain a multispecies generalisation of the classic
Gompertz growth law as a limiting case. We illustrate our model's effectiveness
in describing and predicting the observed dynamics of two strains of \textit{Escherichia coli} growing
simultaneously. We expect that this 
Richards/Gompertz competition model will be valuable when greater precision than
Lotka-Volterra is required.

\end{abstract}

\section{Introduction}
\label{sec1}
The  Lotka-Volterra competition model underpins much of our understanding of the dynamics of interacting species. As well as describing competing species\cite{gauze_struggle_1934,crombie_competition_1945}, it also 
provideds a basis upon which to frame ecological questions and gain insights into species coexistence and ecosystem stability\cite{hofbauer_evolutionary_1998, landi_complexity_2018, may_stability_1971}. 
 
 Several modifications and alternatives have been proposed to Lotka-Volterra, and it has been thought that the form of multispecies interacting models can be very general\cite{may_stability_1971,savageau_growth_1979, ayala_competition_1973}. 
 However, it has been recognised that such multispecies models should satisfy a self-consistency condition which becomes apparent when two species are identical\cite{iwasa_aggregation_1987,berryman_logistic_1995,drossel_influence_2001,murrell_moment_2004,ansmann_building_2021,moisset_de_espanes_avoiding_2021}. Adherence to this condition discounts a large proportion of potential multispecies ecological models including, for example, all ten models discussed in Ayala \it et al.\rm\cite{ayala_competition_1973}. Moisset de Espanés \textit{et al.}\cite{moisset_de_espanes_avoiding_2021} provide further examples of models which do not satisfy the condition. We discuss this condition in the next section.

The Lotka-Volterra competition model is the natural extension of single-species logistic growth to multiple competing species. Several alternatives and modifications to logistic growth have been proposed, and the Richards growth law \cite{richards_flexible_1959} is arguably the most popular and effective of these, optimising the tradeoff between extra parameters and accuracy in describing growth data \cite{zwietering_modeling_1990}. This phenomenological model also includes the Gompertz growth law \cite{gompertz_nature_1833} as a limiting case and enables a family of S-shaped curves interpolating between exponential growth and saturation. The question naturally arises as to whether a multispecies version of the Richards growth law can be constructed. Models that can be viewed as multispecies extensions to Richards include the Gilpin-Ayla model~\cite{ayala_competition_1973,gilpin_global_1973} and the model by Ram et al. (2019)~\cite{ram_predicting_2019}. However, these models do not satisfy the self-consistency condition.
In section~\ref{sec3}, we write down the only viable extension of the Richards growth law to multiple species. From this we obtain the multispecies Gompertz model as well as a hybrid Richards/Gompertz model.

In section~\ref{sec4} we illustrate the effectiveness of our multispecies Richards/Gompertz model against growth experiments on populations of \textit{Escherichia coli} (\textit{E. coli}). In particular, we show model parameter consistency between single-strain growth experiments and experiments with two strains, as well as correct prediction of the outcome of experiments that the model is not trained on.

\section{Self-consistency condition}
\label{sec2}
Self-consistency can be illustrated with the example of a single species growing according to a growth law, such as logistic growth. At a certain point in time, we can choose to arbitrarily label the individuals in the population as either `species $p$' or `species $q$' in some proportion, but otherwise everything remains the same. This generates two identical species, which can then be described by a two-species model with the initial conditions given as the proportions of $p$ and $q$ at the point of labeling them. Apart from the labelling of species, nothing has changed, so the dynamics of this two-species model must reduce to the original single-species model that we started with.

As an example, for two species, the Lotka-Volterra competition model can be written as:
\begin{eqnarray*}
\frac{dN_1}{dt}&=&\alpha_1N_1\left (1-\frac{N_1}{\kappa_1}-\beta_{12}\frac{N_2}{\kappa_2}\right ) \\
\frac{dN_2}{dt}&=&\alpha_2N_2\left (1-\frac{N_2}{\kappa_2}-\beta_{21}\frac{N_1}{\kappa_1}\right )
\end{eqnarray*}
for competing populations $N_1$ and $N_2$ at time $t$. Here, $\alpha_1$, $\alpha_2$,
$\kappa_1$ and $\kappa_2$ are positive parameters and $\beta_{12}, \beta_{21}$ are non-negative parameters.

Adding these equations together gives:
\begin{equation}
\frac{dN_1}{dt}+\frac{dN_2}{dt}=\alpha_1N_1\left (1-\frac{N_1}{\kappa_1}-\beta_{12}\frac{N_2}{\kappa_2}\right )+\alpha_2N_2\left (1-\frac{N_2}{\kappa_2}-\beta_{21}\frac{N_1}{\kappa_1}\right ).
\nonumber
\end{equation}
When the two species are identical, this reduces to
\begin{equation}
\frac{d(N_1+N_2)}{dt}=\alpha(N_1+N_2)\left (1-\frac{N_1+N_2}{\kappa}\right )
\nonumber
\end{equation}
where $\alpha=\alpha_1=\alpha_2$ and $\kappa=\kappa_1=\kappa_2$. Here we also used that $\beta_{12}=\beta_{21}=1$ for identical species. As expected, this is logistic growth which is the form of the Lotka-Volterra model for a single species with population $N=N_1+N_2$.

More generally, in continuous time, models of the form
\begin{equation}
    \frac{dx_i}{dt}=x_if_i\left (\sum_jb_{ij}x_j\right )
    \label{continuous}
\end{equation}
satisfy the self-consistency condition for arbitrary real-valued functions $f_i$ and real numbers $b_{ij}$ (see supplementary A.1 and Ansmann and Bollenbach (2021)\cite{ansmann_building_2021}). In discrete time, models of the form
\begin{equation}
    X_i(t+1)=X_i(t)F_i\left (\sum_jB_{ij}X_j(t)\right )
    \label{discrete}
\end{equation}
satisfy the condition for arbitrary real non-negative functions $F_i$ and real numbers $B_{ij}$ (see supplementary A.2).

 The self-consistency condition is easily seen to be satisfied by the main ecological models, including the Lotka-Volterra model (where $f_i(x)=f=1-x)$ and its discrete-time analogues~\cite{May_generations,hassell_discrete_1976} where $F_i(x)=R_i(1+x)^{-1}$ for positive $R_i$. For the discrete-time Comins-Hassell model\cite{hassell_discrete_1976}, $F_i(x)=R_i(1+x)^{-b_i}$ for positive $R_i$ and $b_i$. We note that Comins and Hassell \cite{hassell_discrete_1976} also consider the more general form with $F_i(x)=[G_i(x)]^{-b_i}$ for arbitrary functions $G_i(x)$, which is equivalent to equation~\ref{discrete} since $F(x)$ and $G(x)$ must be non-negative functions. 

We shall see in the following section that equations \eqref{continuous} and \eqref{discrete} are not mathematically unique in satisfying the self-consistency condition, but they are likely to capture the scope of biologically relevant models. 

\section{Multispecies Richards competition model}
\label{sec3}
The $n$-species Lotka-Volterra competition model\cite{gauze_struggle_1934} can be written in the form
\begin{equation}
\label{eq1}
    \frac{dN_i}{dt} = \alpha_i N_i \left( 1 - \sum_{j=1}^n \beta_{ij}\frac{N_j}{\kappa_j}\right),
\end{equation}
where $N_i$ is the population of species $i$ at time $t$, $\alpha_i>0$ is the uninhibited Malthusian growth rate of species $i$, $\kappa_i>0$ is the carrying capacity of species $i$, and $\beta_{ij}\geq 0$ represents the relative impact of species $j$ on species $i$. Here, $\beta_{ii}=1$ for all species $i\in\{1,2,...,n\}$. Allowing $\beta_{ij}$ to take negative values allows for antagonistic interactions such as predation~\cite{hofbauer_evolutionary_1998, hofbauer_coexistence_1987} but we do not consider this further here.

The Richards growth law has the form
\begin{equation}
\frac{dN}{dt} = \alpha N \left( 1 - \left(\frac{N}{\kappa}\right)^\nu\right)
\label{eq2}
\end{equation}
where the additional parameter $\nu$ enables the shape of the growth curve to be modified between initial exponential growth and reaching carrying capacity. The model includes logistic growth ($\nu=1$) as a special case and it also includes the Gompertz growth curve \cite{gompertz_nature_1833} as the limiting case $\nu\rightarrow 0$ if we allow the parameter $\alpha$ to scale inversely with $\nu$ so that $\alpha=\alpha^g/\nu$ for some constant $\alpha^g$. The resulting Gompertz equation is
\begin{equation}
    \frac{dN}{dt} = \alpha^g N \ln \left(\frac{\kappa}{N}\right).
    \label{gompertz}
\end{equation}

We return now to the question of whether the Richards model can be extended to a self-consistent multispecies version. 
\begin{table}
    \centering
    \begin{tabular}{c|cc}
         & Single Species 
         & Multispecies 
    \\ \hline\\
    Logistic    
    & $\displaystyle{ 
     \frac{dN}{dt} = \alpha N \left( 1 - \frac{N}{\kappa}\right)}$ 
     & $\displaystyle{\frac{dN_i}{dt} = \alpha_i N_i \left( 1 - \sum_{j=1}^n \beta_{ij}\frac{N_j}{\kappa_j}\right)}$ \\\\
    Richards   & $\displaystyle{\frac{dN}{dt} = \alpha N \left( 1 - \left(\frac{N}{\kappa}\right)^\nu\right)}$ & Required Model \\ 
    \end{tabular}
    \caption{Illustration of how a multispecies Richards model relates to the Richards and Lotka-Volterra models.}
    \label{Table1}
\end{table}
 Putting $\nu=1$ in Table~\ref{Table1} moves from Richards to logistic, and we might expect that in the multispecies case, there will be a parameter $\nu_i$ for each species such that if $\nu_i=1$ for all species $i$, then the Lotka-Volterra competition model is recovered. Example models that satisfy this and could be considered as multispecies extensions of Richards are the Gilpin-Ayala model \cite{ayala_competition_1973,gilpin_global_1973} and the model by Ram \textit{et al.} \cite{ram_predicting_2019}. However, neither of these satisfies the self-consistency (see Supplementary A.3 and A.4, respectively).

From a comparison of equation \eqref{eq2} with equation \eqref{continuous} in the single species case, we see that $f_i(x)=1-x^{\nu_i}$. So, the multispecies Richards model becomes
\begin{equation}
\label{eq:multi_prop}
    \frac{dN_i}{dt} = \alpha_i N_i \left(1 -  \left( \sum_{j} \beta_{ij}\frac{N_j}{\kappa_j}\right)^{\nu_i} \right)
\end{equation}
where the parameters $\alpha_i, \kappa_i, \beta_{ij}$ have the same meaning as in the Lotka-Volterra model. We note that with modified parameterisation, this can be viewed as a special case of an ecological model proposed by Ansmann and Bollenbach \cite{ansmann_building_2021}. 

Equation~\ref{eq:multi_prop} is not mathematically unique in terms of satisfying self-consistency and the requirement to reduce to the Lotka-Volterra and Richards models. For example, adding arbitrary terms to equation \eqref{eq:multi_prop} with the factor $N_iN_j(\beta_{ij}-1)(\nu_i-1)$ also satisfies self-consistency and reduces to Richards and Lotka-Volterra since these terms become zero in the relevant limits. However, these contrived terms seem unlikely to represent valid biological processes.

Since the Richards model has the Gompertz model as a limiting case, it is also interesting for us to take the same limit here to obtain a multispecies competition version of the Gompertz model. By specifying $\alpha_i^g=\alpha_i/\nu_i$ in equation \eqref{eq:multi_prop} and taking the limit $\nu_i\rightarrow 0$, we obtain (see supplementary B):

\begin{equation}
\label{Equ: Gomperz limit}
    \begin{aligned}
    \frac{dN_i}{dt} = -\alpha^g_i N_i \ln \left( \sum_j\beta_{ij}\frac{N_j}{k_j}\right), \\
    \end{aligned}
\end{equation}
which reduces to the Gompertz model for a single species, as expected. This limiting case also has the form of equation \eqref{continuous} where $f(x) = -\alpha^g_i\ln(x)$. We can also consider a hybrid model in which some species are best-described by the Gompertz limit while others better-suit the Richards form with its additional parameter. We find this hybrid form valuable in the next section.

In the two-species case, equation \eqref{eq:multi_prop} has the same equilibria  as the Lotka-Volterra model: $(0,0), (\kappa_1,0), (0,\kappa_2),$ and $\left(\kappa_1 \left(\frac{1-\beta_{12}}{1-\beta_{12}\beta_{21}}\right),\kappa_2 \left(\frac{1-\beta_{21}}{1-\beta_{12}\beta_{21}}\right)\right)$. The point (0,0) is always unstable. The latter three points are stable when $\beta_{21}>1$, $\beta_{12}>1$, and $\beta_{12}<1$ \& $\beta_{21}<1$, respectively. These are the same conditions as for the Lotka-Volterra competition model.\cite{edelstein-keshet_mathematical_2005} This suggests that while the Lotka-Volterra model should capture the main qualitative behaviour, the parameters $\nu_i$ should enable an improved description of interacting species data, which is what we find below.

\section{Validation against 
\textit{Escherichia coli} growth experiments}
\label{sec4}
We test our Richards competition model against growth data from two strains of \textit{Escherichia coli} MG1655, which we term `tagged' and `untagged'. Here, untagged is the wild-type strain and tagged has been tagged with a fluorescent label to express Green Fluorescence Protein (GFP). The addition of the fluorescence tag allows us to differentiate the bacteria from one another in a mixed culture. Seven technical replicates of each growth experiment were analysed.

\begin{figure}
     \centering
     \begin{subfigure}[t]{0.4\textwidth}
         \centering
         \includegraphics[width=\linewidth]{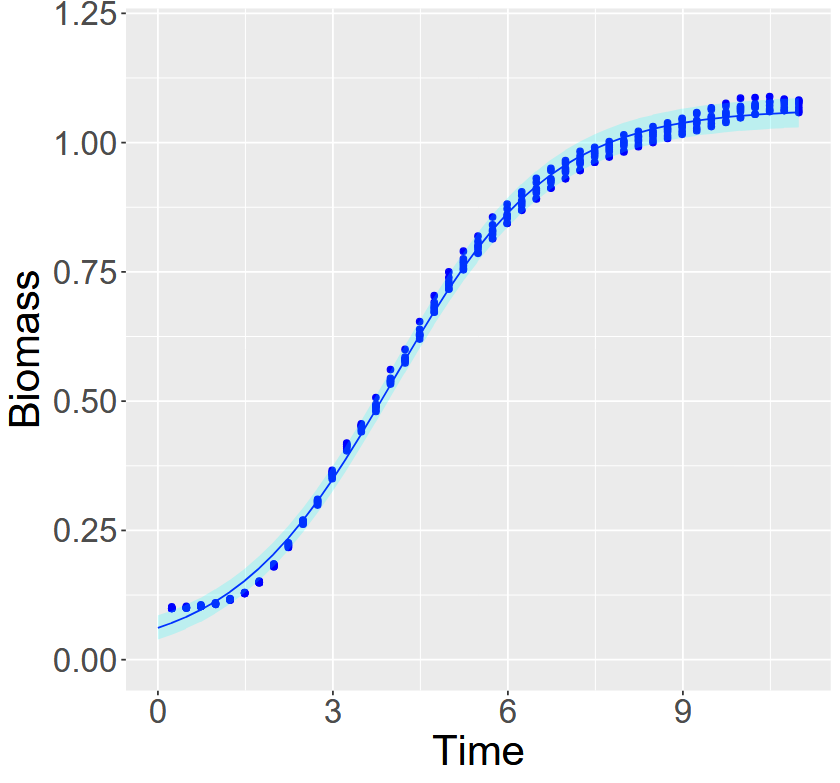}
         \caption{Tagged Logistic (0.016, -1723)}
     \end{subfigure}
     ~
        \begin{subfigure}[t]{0.4\textwidth}
         \centering
         \includegraphics[width=\linewidth]{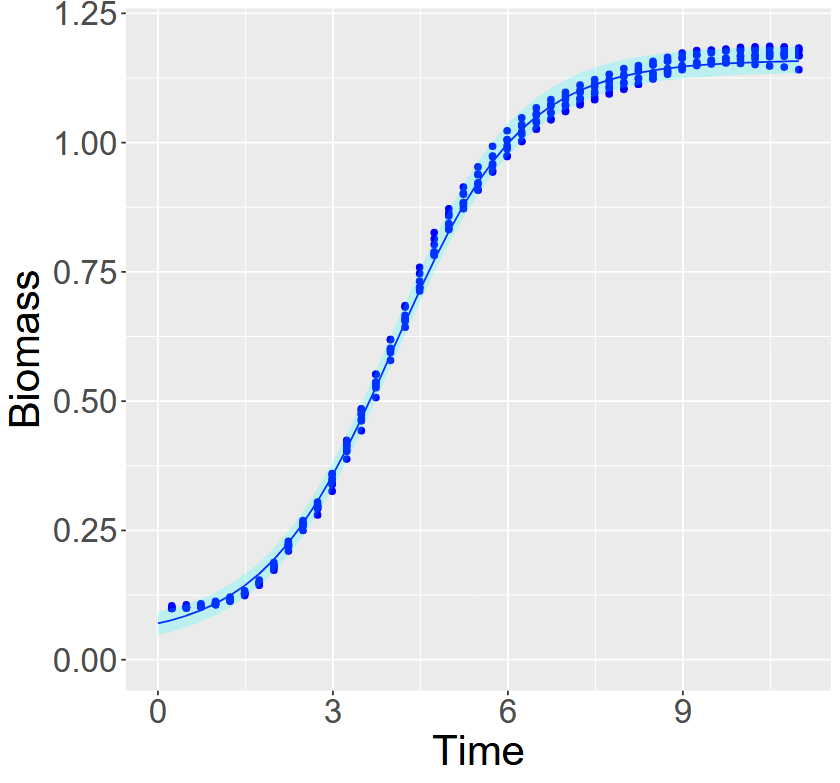}
         \caption{Untagged Logistic (0.016,-1790)}
     \end{subfigure}
     \\
     \begin{subfigure}[t]{0.4\textwidth}
         \centering
         \includegraphics[width=\linewidth]{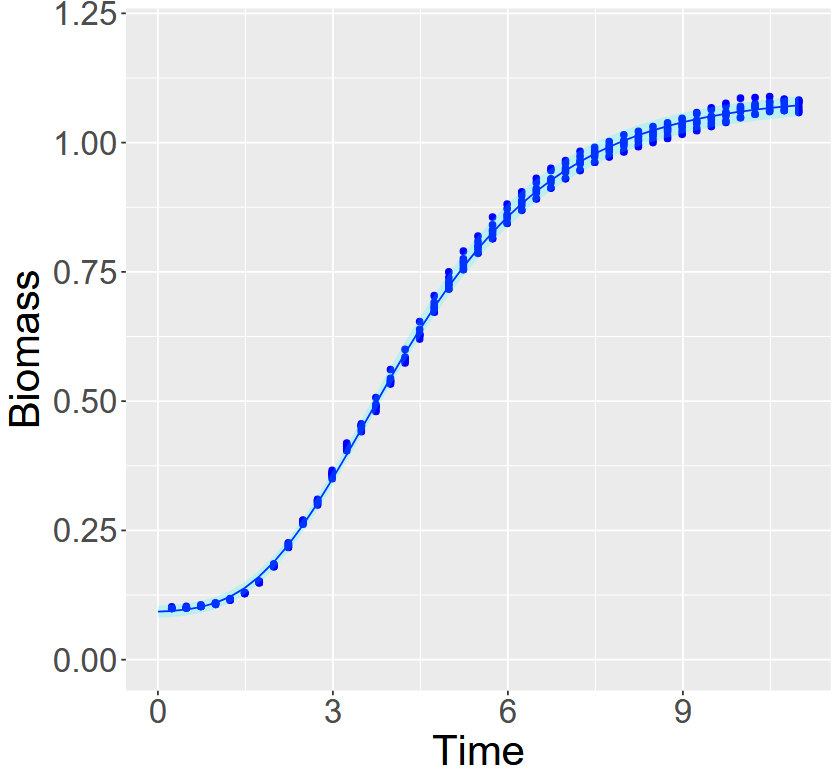}
         \caption{Tagged Gompertz (0.010,-2155)}
     \end{subfigure}
~
  \begin{subfigure}[t]{0.4\textwidth}
         \centering
         \includegraphics[width=\linewidth]{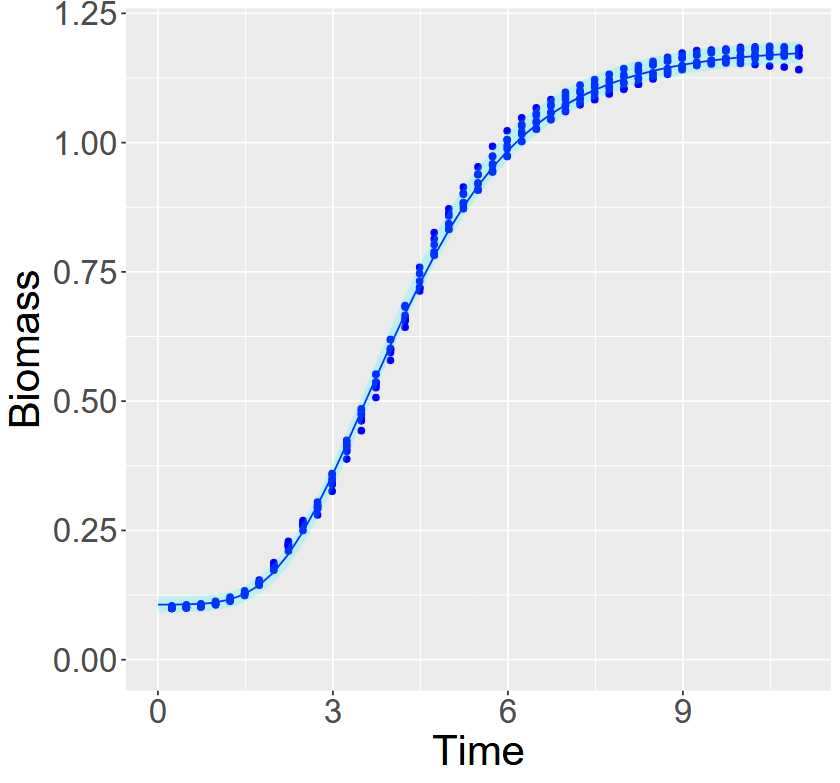}
         \caption{Untagged Gompertz (0.012,-2017)}
     \end{subfigure}
     \\
     \begin{subfigure}[t]{0.4\textwidth}
         \centering
         \includegraphics[width=\linewidth]{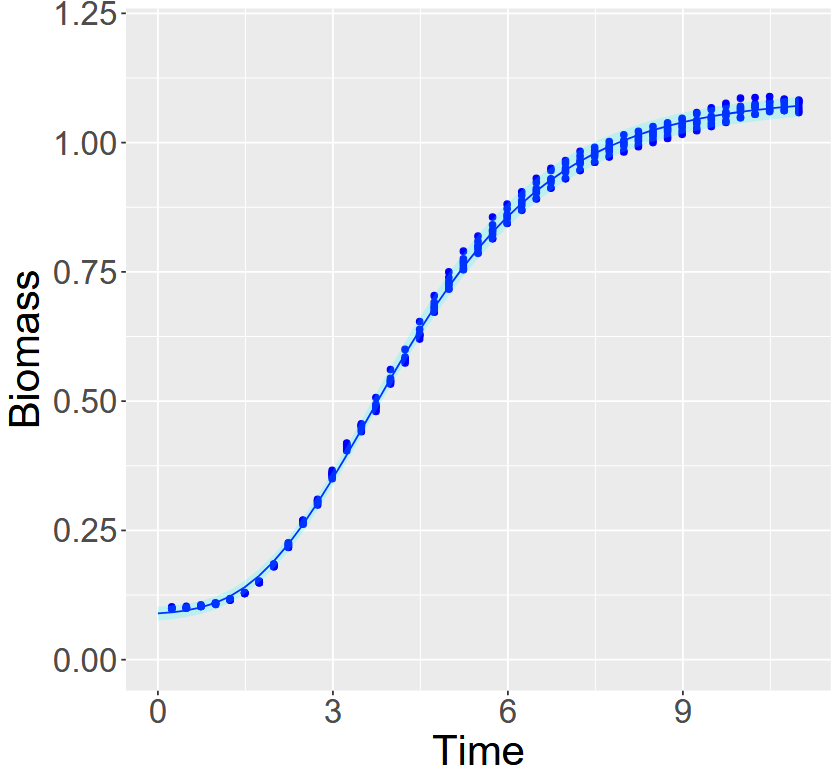}
         \caption{Tagged Richards (0.010,-2142)}
     \end{subfigure}
     ~
     \begin{subfigure}[t]{0.4\textwidth}
         \centering
         \includegraphics[width=\linewidth]{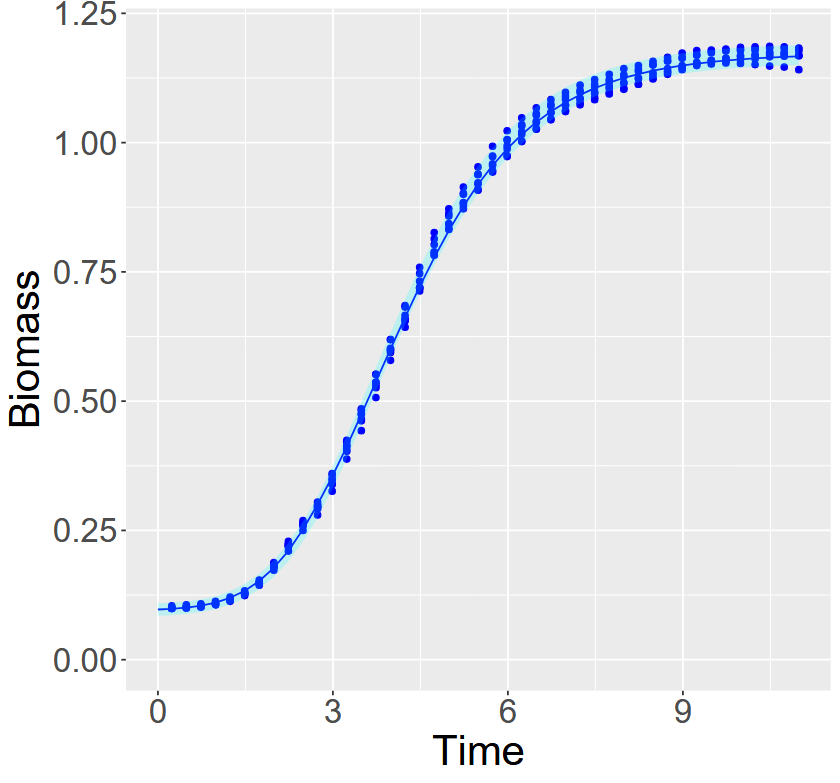}
         \caption{Untagged Richards (0.011,-2138)}
     \end{subfigure}
     \caption{Single-species model fits to tagged and untagged single species growth experiments. The measured biomass data (dots) is shown for the tagged (a,c,e) and untagged (b,d,f) bacteria for seven replicates. Fits are shown for the logistic (a,b), Gompertz (c,d) and Richards (e,f) models. The median (solid line) and 95\% credible interval (shaded regions) are shown (see methods). The first number in the subfigure captions gives the median absolute deviation for the fit to 3 significant figures. The second number gives the Akaike information criterion for the parametres in the MCMC chain that yeilded the highest liklihood.}
     \label{Fig: Single fitting}
 \end{figure}

Figure~\ref{Fig: Single fitting} shows Markov-Chain Monte Carlo (MCMC) fits of the Logistic, Gompertz and Richards models to the biomass of single-species growth experiments for both strains (see supplementary C for fitted parameter distributions). The median absolute deviation (MAD)\cite{wilcox_3_2003} of each of the fits from the measured biomass curves is also given as well as the Akaike Information Criterion\cite{burnham_model_2002,richards_model_2011} (AIC) for the parameters in the MCMC chain with the largest liklihood. 
The plots, the median absolute deviation and the AIC values show that the Richards model is an improved description of both strains when compared with the logistic model; as expected, the extra parameter $\nu$ fine-tunes the description of the data. Note that the observed biomass is formed from adding a background biomass, observed in empty wells, to the biomass of the \it E. coli \rm (see methods). The cruder description by the logistic model leads to an inconsistency with the observed background biomass measurements in empty wells (see supplementary C). This is caused by the underestimation of the initial population visible in figures~\ref{Fig: Single fitting}a and~\ref{Fig: Single fitting}b.

Due to the large value of $\alpha$ and small value of $\nu$ in the Richards fits, especially for the tagged strain (supplementary figure S3), both strains are also well-described by the Gompertz limit. The Richards model gives a better fit for the untagged strain according to its lower MAD and AIC values. There is little to choose between Gompertz and Richards for the tagged strain in terms of MAD values and we could use either description, but the AIC values give a preference for Gompertz which we choose as the preferred description of the data. 

For two-species competition experiments, the situation is complicated by the requirement of separating the contributions to biomass of the tagged and untagged strains. We conducted competition experiments with different initial concentrations of tagged:untagged \textit{E. coli} in the ratios 90:10, 70:30, 50:50, 30:70. The data from the single species experiments was also included as extra constraints on the system (100:0 and 0:100). To observe the dynamics, we simultaneously measured total biomass using optical density at 600 nm (OD$_{600}$) and strain-specific abundance via GFP fluorescence (excitation at 488 nm, emission at 510 nm), allowing us to track both overall growth and the relative proportions of tagged and untagged E. coli strains.

\begin{figure}
    \centering
    \begin{subfigure}[t]{0.4\textwidth}
        \centering
        \includegraphics[width=\linewidth]{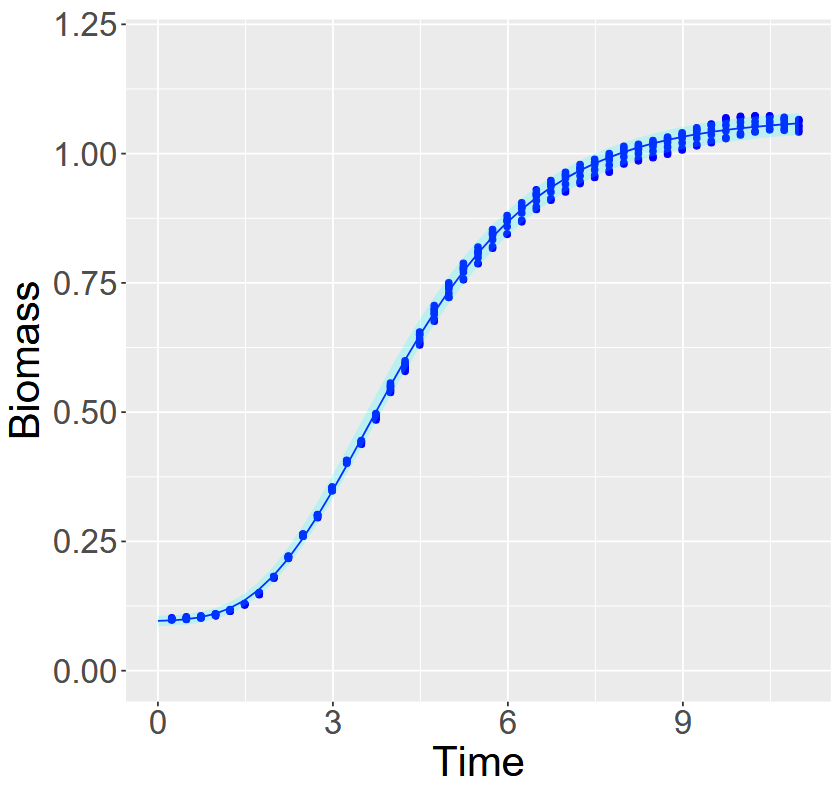}
        \caption{Biomass 90:10}
    \end{subfigure}
    ~
    \begin{subfigure}[t]{0.4\textwidth}
        \centering
        \includegraphics[width=\linewidth]{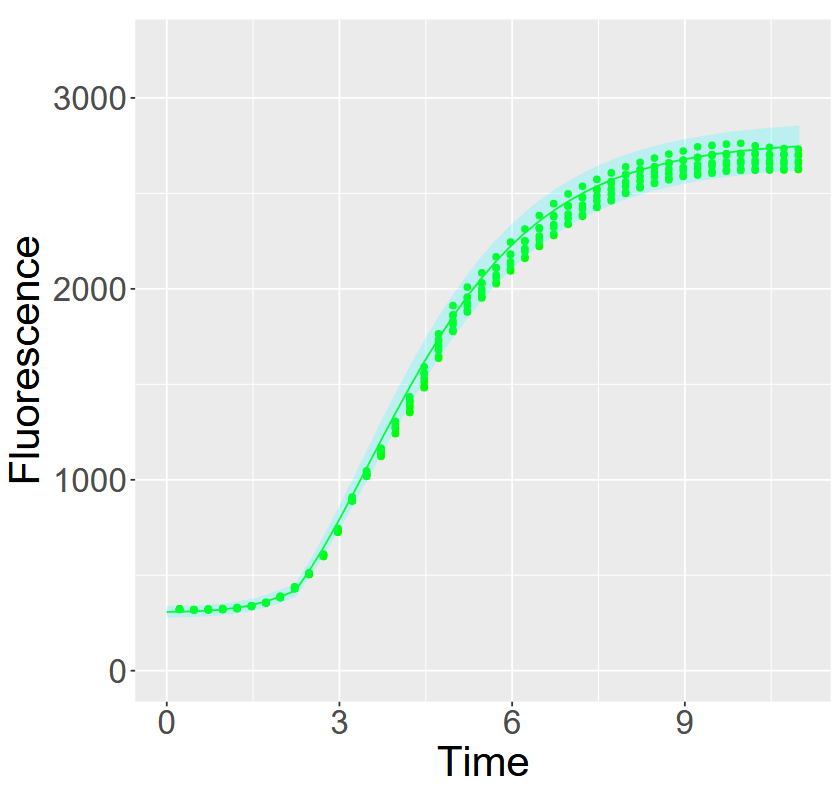}
        \caption{Fluorescence 90:10}
    \end{subfigure}
    \\
    \begin{subfigure}[t]{0.4\textwidth}
        \centering
        \includegraphics[width=\linewidth]{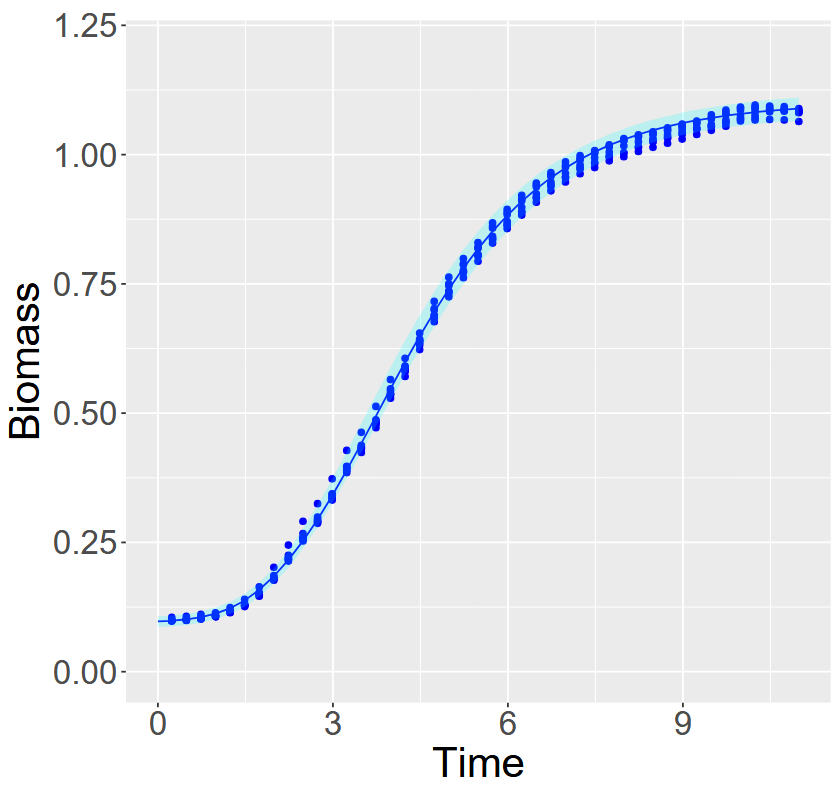}
        \caption{Biomass 70:30}
    \end{subfigure}
    ~
    \begin{subfigure}[t]{0.4\textwidth}
        \centering
        \includegraphics[width=\linewidth]{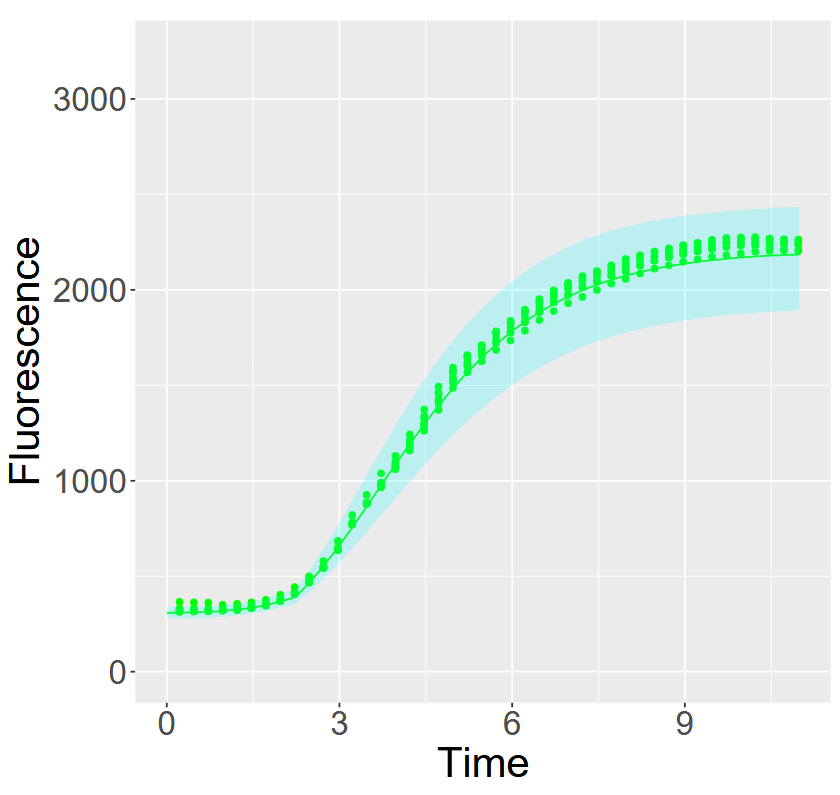}
        \caption{Fluorescence 70:30}
    \end{subfigure}
    \\
    \begin{subfigure}[t]{0.4\textwidth}
        \centering
        \includegraphics[width=\linewidth]{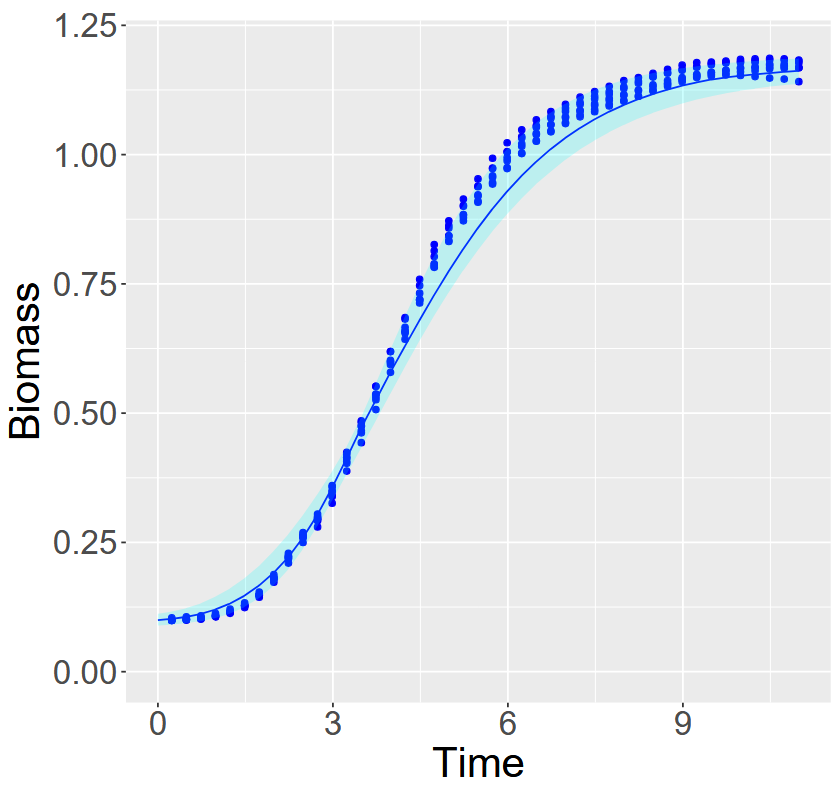}
        \caption{Biomass 0:100}
    \end{subfigure}
    ~
        \begin{subfigure}[t]{0.4\textwidth}
        \centering
        \includegraphics[width=\linewidth]{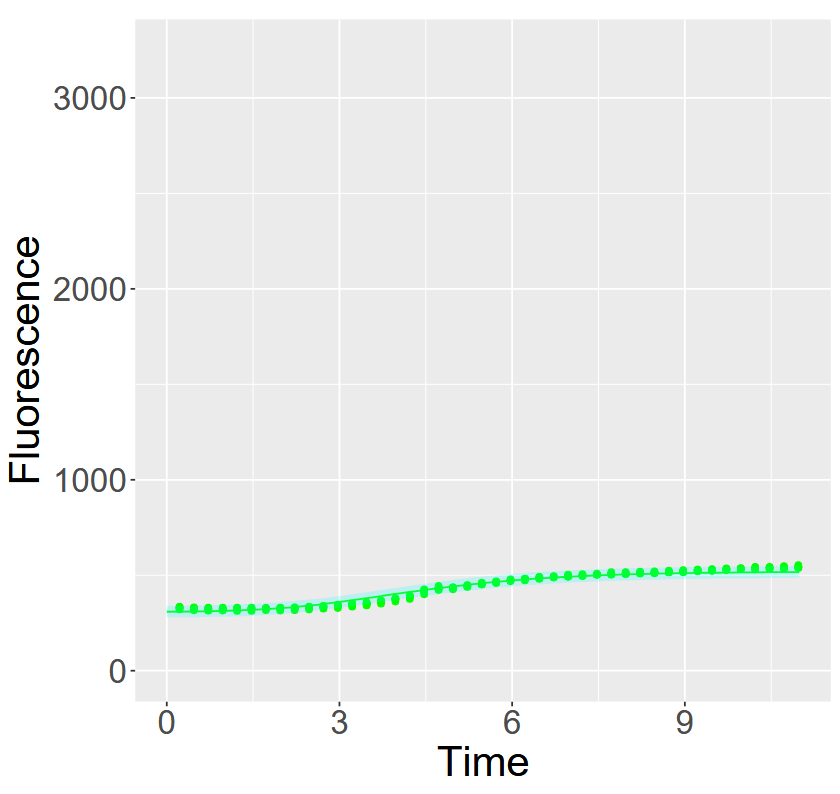}
        \caption{Fluorescence 0:100}
        \label{Fig: GR Fit_f}
    \end{subfigure}
    \caption{Simultaneous fit of our hybrid multispecies model (equation~\ref{hybrid})  to growth curves for three different initial conditions. The measured data (dots) is shown for biomass (a,c,e) and fluorescence (b,d,f) for seven replicates. Fits are shown for initial tagged:untagged populations in the ratios 90:10 (a,b), 70:30 (c,d), and 0:100 (e,f). The median and 95\% credible interval are shown (see methods).}
    \label{Fig: GR Fit}
\end{figure}

\begin{figure}
	\centering
	\begin{subfigure}[t]{0.3\textwidth}
		\centering
		\includegraphics[width=\linewidth]{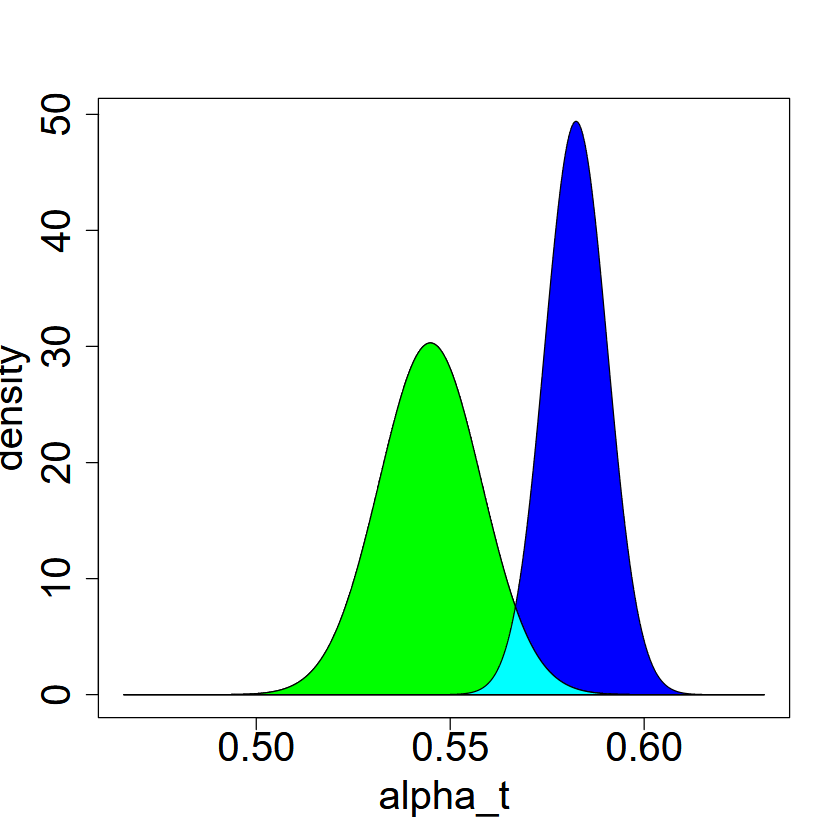}
		\caption{$\alpha^g_\tau$}
	\end{subfigure}~
		\begin{subfigure}[t]{0.3\textwidth}
		\centering
		\includegraphics[width=\linewidth]{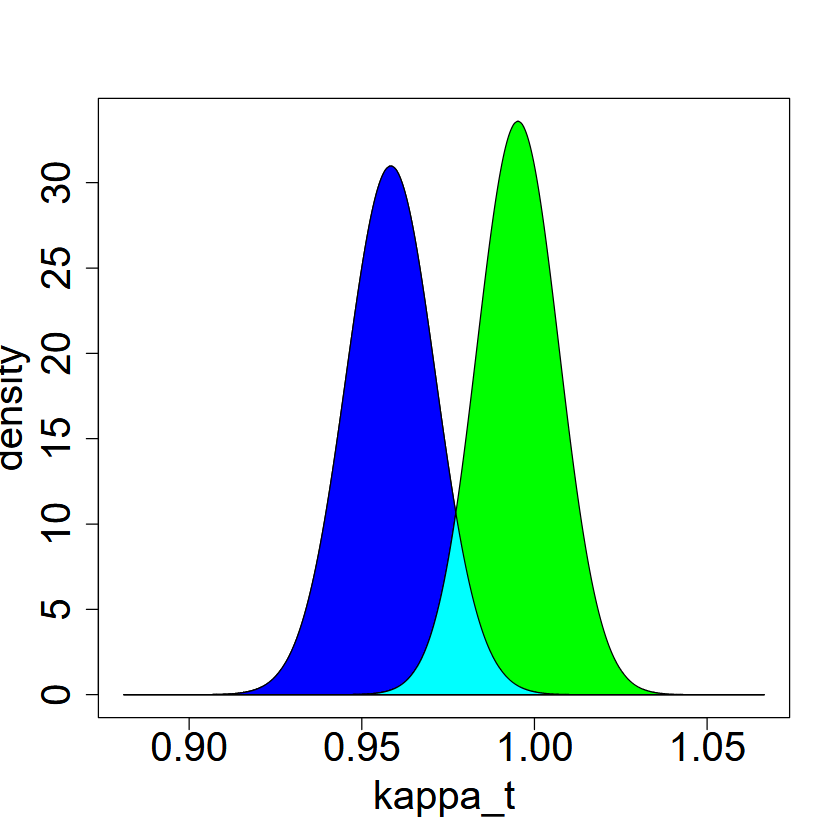}
		\caption{$\kappa_\tau$}
	\end{subfigure}~
	\begin{subfigure}[t]{0.3\textwidth}
		\centering
		\includegraphics[width=\linewidth]{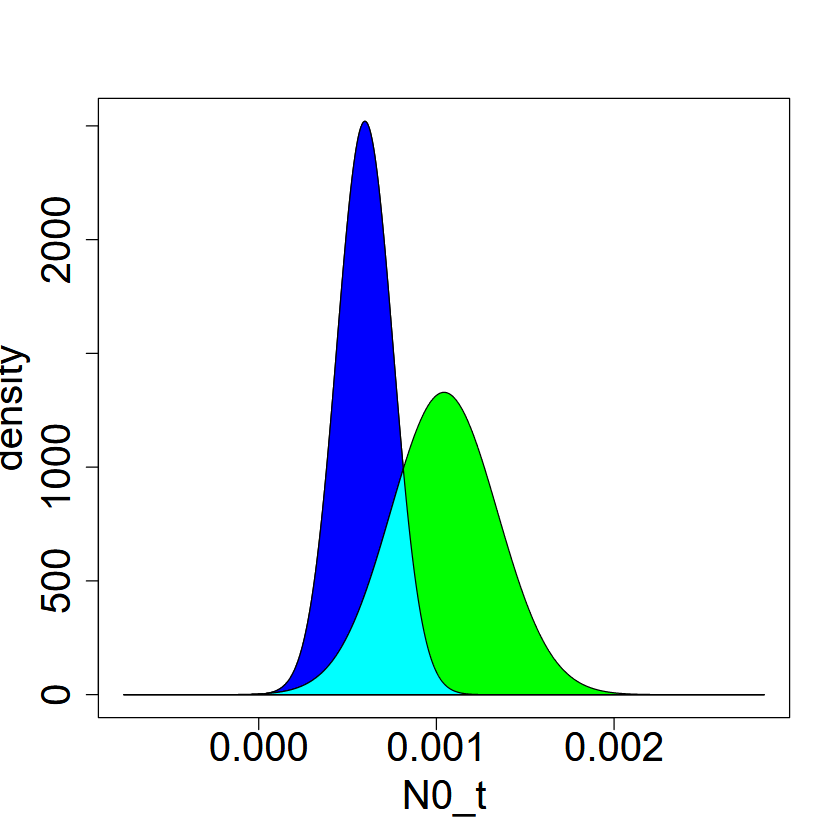}
		\caption{$c_\tau$}
	\end{subfigure} \\
	\begin{subfigure}[t]{0.3\textwidth}
		\centering
		\includegraphics[width=\linewidth]{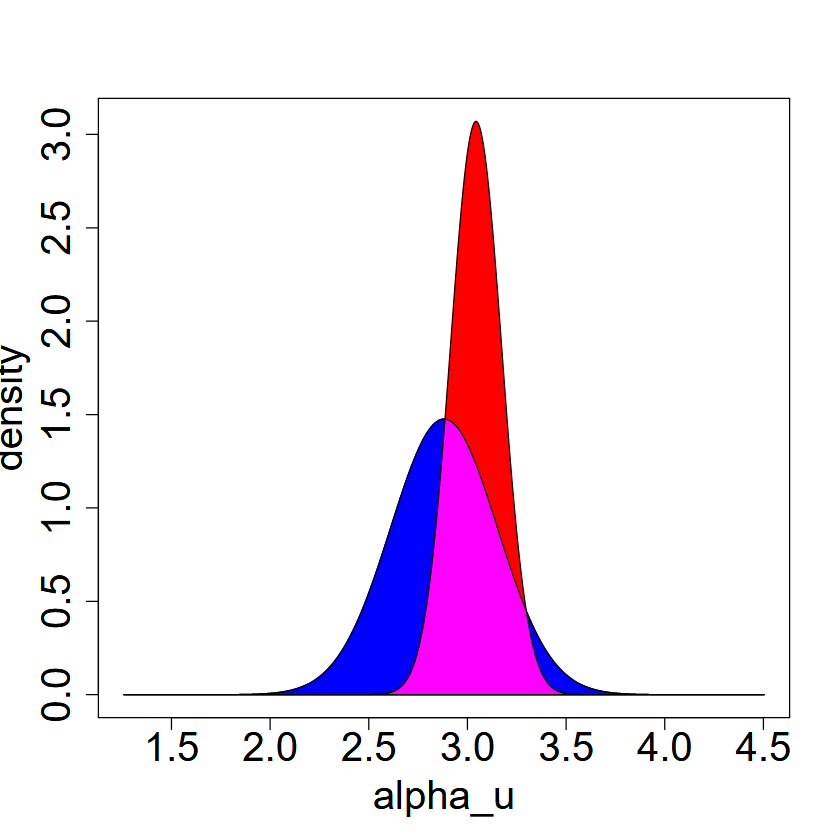}
		\caption{$\alpha_\omega$}
	\end{subfigure}~
	\begin{subfigure}[t]{0.3\textwidth}
		\centering
		\includegraphics[width=\linewidth]{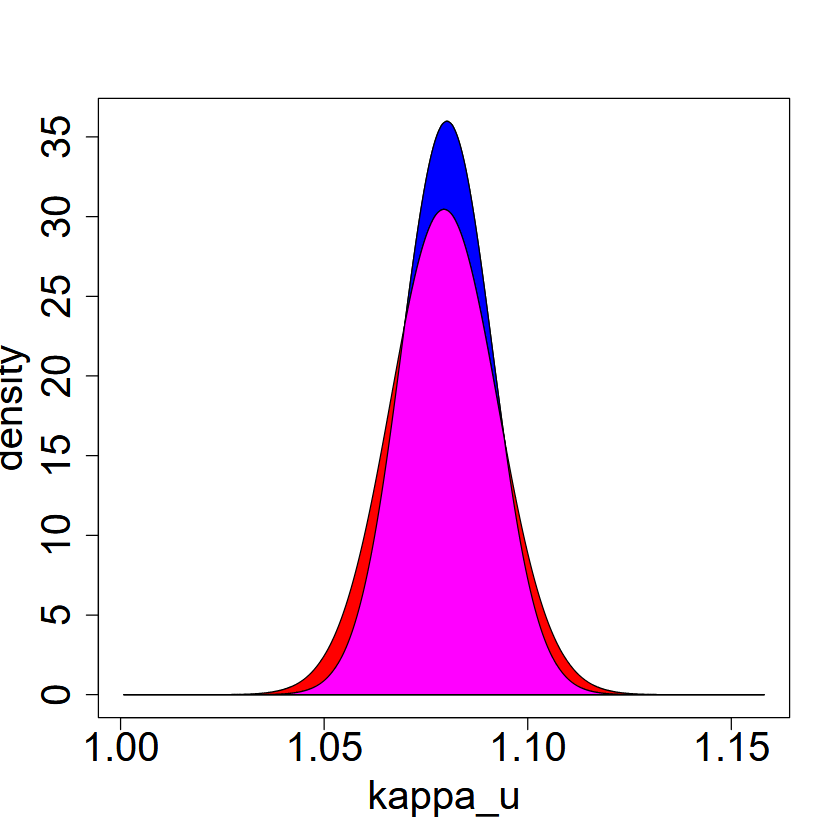}
		\caption{$\kappa_\omega$}
	\end{subfigure}~
	\begin{subfigure}[t]{0.3\textwidth}
		\centering
		\includegraphics[width=\linewidth]{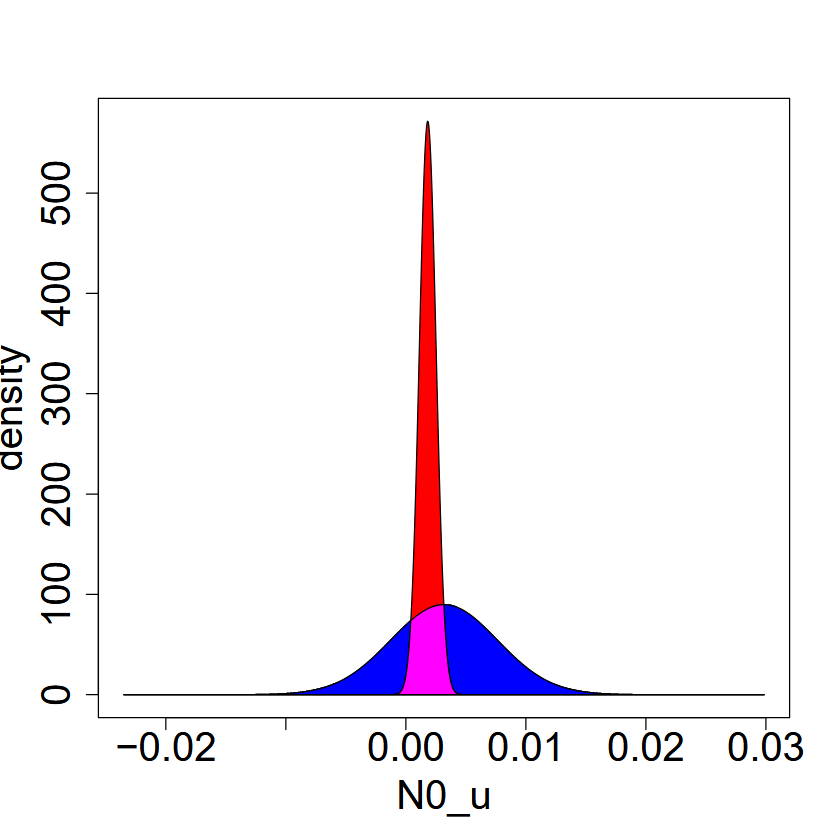}
		\caption{$c_\omega$}
	\end{subfigure} \\
	\begin{subfigure}[t]{0.3\textwidth}
		\centering
		\includegraphics[width=\linewidth]{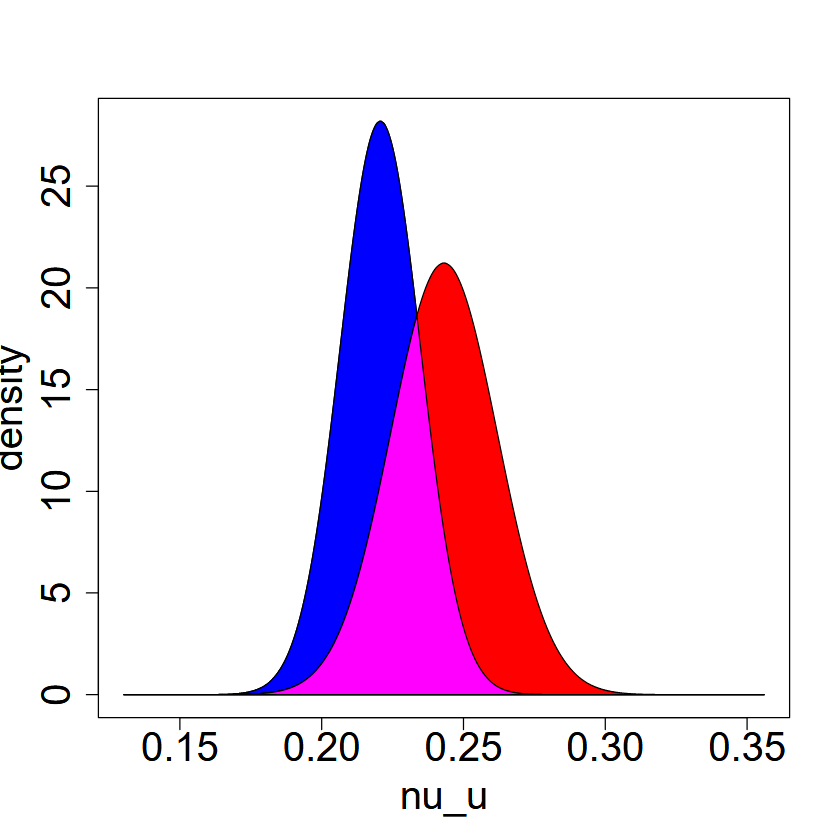}
		\caption{$\nu_\omega$ }
	\end{subfigure}
	\caption{Hyperparameter posterior distributions $\left(\alpha^g_\tau,\kappa_\tau,c_\tau,\alpha_\omega,\kappa_\omega,c_\omega\right)$, and parameter posterior distribution $(\nu_\omega)$ comparing single-species tagged (green) and untagged (red) model fits to the two-species hybrid model fit (blue). Areas of intersection are shown by cyan (tagged) and magenta (untagged). The mean parameter values and percentage overlaps are in table~\ref{Model Compar}.}
	\label{fig:meta-pop-art}
\end{figure}

\begin{figure}
    \centering
     \begin{subfigure}[t]{0.4\textwidth}
        \centering
        \includegraphics[width=\linewidth]{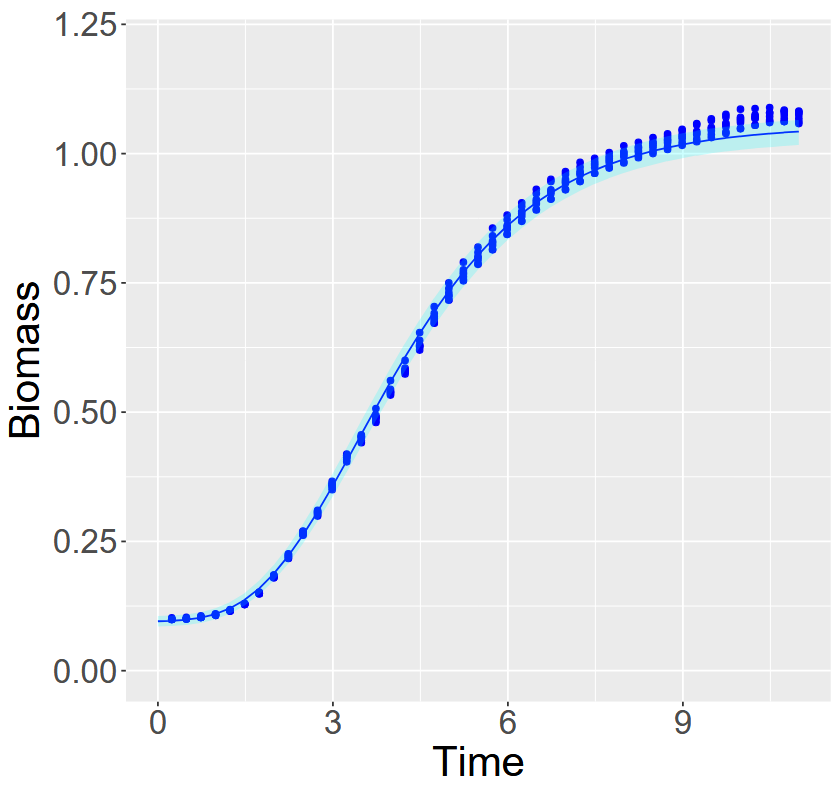}
        \caption{Biomass prediction 100:0}
    \end{subfigure}
    ~
    \begin{subfigure}[t]{0.4\textwidth}
        \centering
        \includegraphics[width=\linewidth]{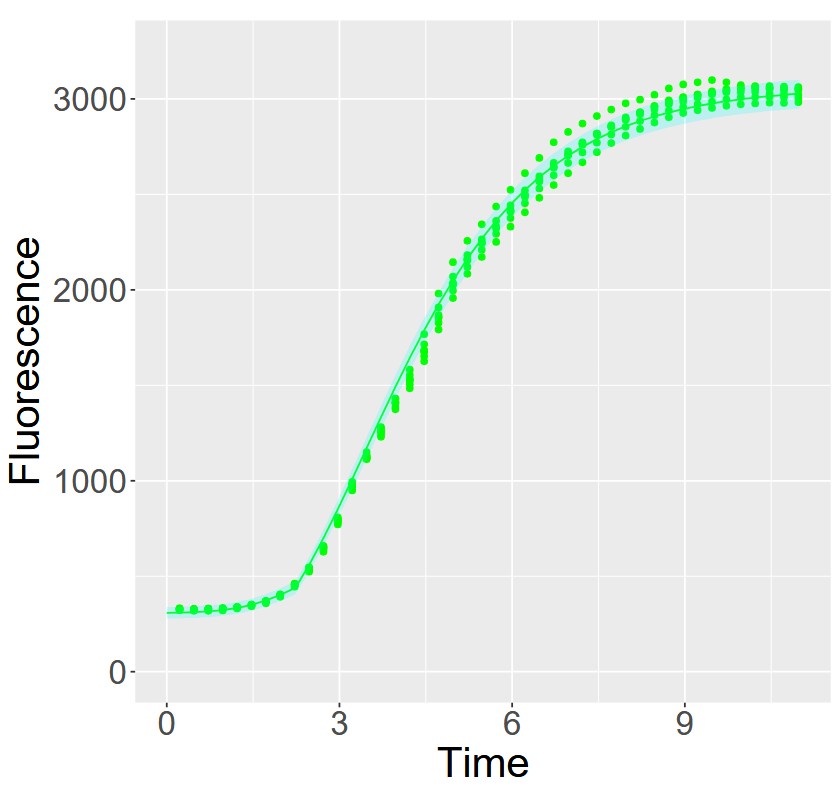}
        \caption{Fluorescence prediction 100:0}
    \end{subfigure}    
    \\
    \begin{subfigure}[t]{0.4\textwidth}
        \centering
        \includegraphics[width=\linewidth]{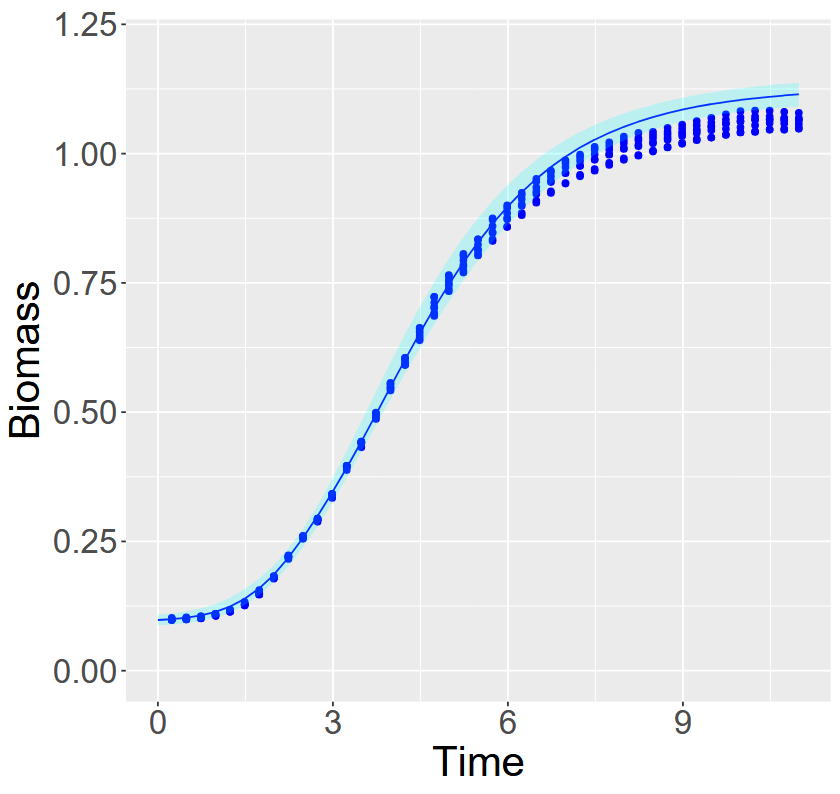}
        \caption{Biomass prediction 50:50}
    \end{subfigure}
    ~
    \begin{subfigure}[t]{0.4\textwidth}
        \centering
        \includegraphics[width=\linewidth]{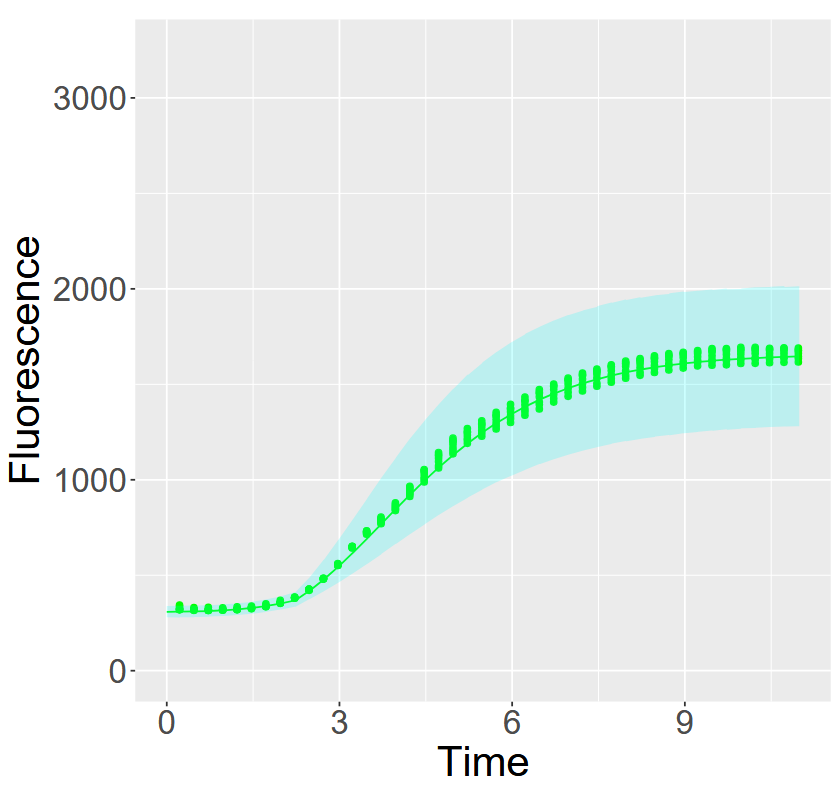}
        \caption{Fluorescence prediction 50:50}
    \end{subfigure}
    \\
       \begin{subfigure}[t]{0.4\textwidth}
        \centering
        \includegraphics[width=\linewidth]{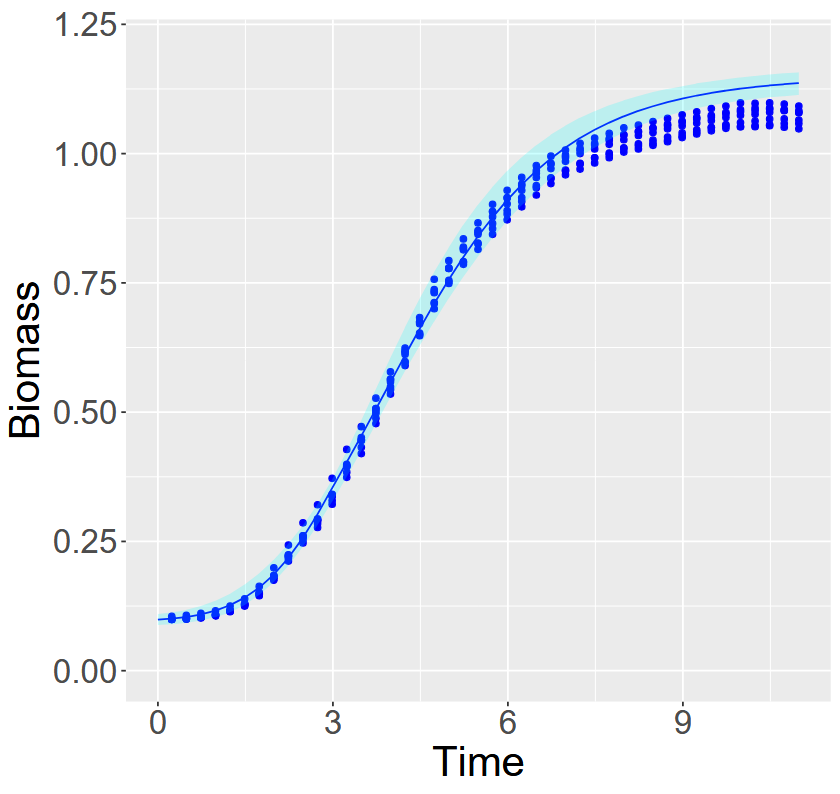}
        \caption{Biomass prediction 30:70}
    \end{subfigure}
    ~
    \begin{subfigure}[t]{0.4\textwidth}
        \centering
        \includegraphics[width=\linewidth]{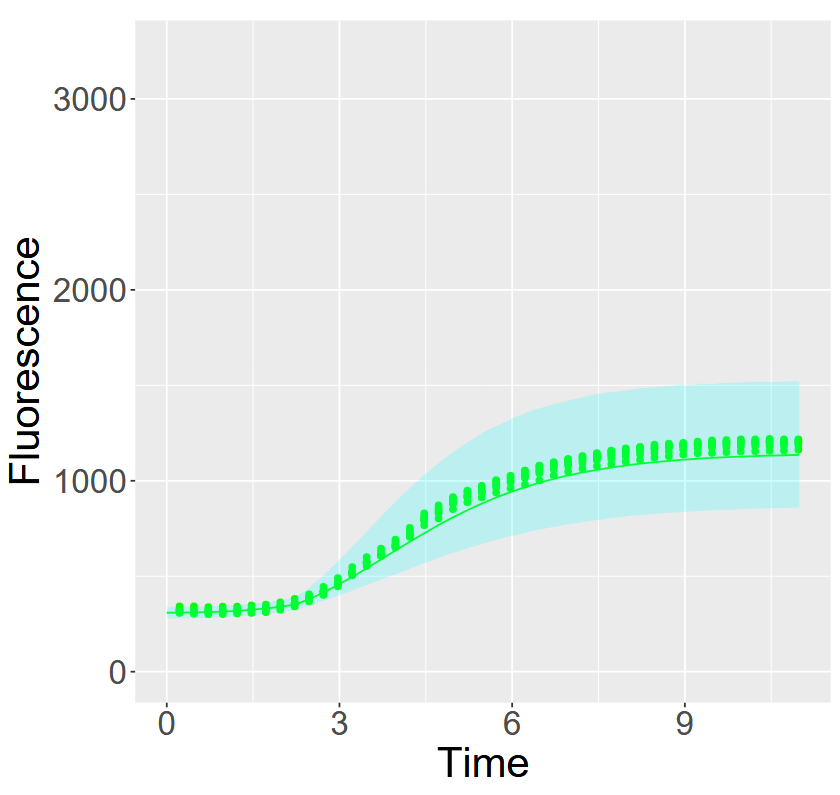}
        \caption{Fluorescence prediction 30:70}
    \end{subfigure}
    \caption{Predictions from the two-species hybrid model using fitted parameters from the two-species fit (figures~\ref{Fig: GR Fit_f},~\ref{fig:meta-pop-art}) and table~\ref{Model Compar}). Biomass and fluorescence predictions are shown against experimental data from seven replicates (dots). Predictions are shown for initial tagged:untagged populations in the ratios 100:0 (a,b), 50:50 (c,d) and 30:70 (e,f). The median and 95\% credible interval are shown (see methods).  }
    \label{Fig: Predict}
\end{figure}

Based on the single-species results, we fit to a hybrid Richards/Gompertz model to describe these dynamics:
\begin{equation}
\begin{aligned}
    \frac{dN_{\tau}}{dt} &= \alpha^g_{\tau} N_{\tau} \ln \left( \frac{\kappa_{\tau}\kappa_{\omega}}{\kappa_{\omega}N_{\tau} + \beta_{\omega\tau}\kappa_{\tau}N_{\omega}}\right), \\
    \frac{dN_{\omega}}{dt} &= \alpha_{\omega} N_{\omega} \left(1 -  \left(\frac{N_{\omega}}{\kappa_{\omega}} + \beta_{\tau\omega}\frac{N_{\tau}}{\kappa_{\tau}}\right)^{\nu_{\omega}} \right),
    \end{aligned}
    \label{hybrid}
\end{equation}
where $N_\omega$ is the wild type population and $N_\tau$ is the tagged population modified with the addition of the green fluorescence gene and with associated subscripts for the corresponding parameters. We also define fit parameters $c_\tau$ and $c_\omega$ as the initial concentrations of $N_\tau$ and $N_\omega$ respectively. Fits were performed simultaneously to the initial tagged:untagged ratios 90:10, 70:30 and 0:100 and are shown in figure~\ref{Fig: GR Fit}. The model parameters (figure~\ref{fig:meta-pop-art} and~table~\ref{Model Compar}) are consistent with the single species parameters in the sense that they overlap; the lowest overlap being 7.4\% for $\alpha_\tau$ (see supplementary table S1 and supplementary figure S4 for four additional fit parameters required by our experimental setup). Figure~\ref{Fig: Predict} shows predictions of the model for initial tagged:untagged ratios 30:70, 100:0, 50:50.

For comparison, the Lotka-Volterra model also generates accurate and largely consistent fits between single and double species as well as accurate predictions (table~\ref{tab:MAE two} and supplementary sections~D.2 and~E.2). The separate MCMC chains did not all converge to each other, suggesting local maxima. This is likely exacerbated by the impact of using the measured background biomass as a prior distribution, making convergence to the true maximum liklihood for this model difficult. For comparison, we chose two of the five MCMC chains which converged to each other and which were most consistent with the single species fits (supplementary D.2).  Table~\ref{tab:MAE two} shows that our multispecies model is closer than Lotka-Volterra in biomass for all but one of the fits and predictions. The picture with fluorescence is less clear. We carefully mapped fluorescence to biomass (see methods), but we expect biomass measurements to be more representative of the underlying biology than the fluorescence curves, so some deviation from these is expected. Visually, our model is more accurate than Lotka-Volterra, especially at the lower end (supplementary E). This is supported by the AIC evaluated on the parameterisation in the MCMC chain with the highest liklihood, which gave a value of 1412 for our hybrid Richards/Gompertz model and 3452 for Lotka-Volterra, showing that the Richards/Gompertz model is a significantly more likely description of this data.

For the model by Ram \it et al.\rm, we obtained fits (local minima) consistent with single species (supplementary table S3), but they were visually poor (supplementary figure S11) which is also reflected in their median absolute deviation in table~\ref{tab:MAE two} and AIC value of 2,684,494. Similarly, predictions for this model were poor (supplementary figure S12). We were unable to get MCMC fits to converge using the Gilpin-Alaya for parameters consistent with single species fits (see supplementary D.4).

\begin{table}[]
\begin{tabular}{ll|lll}
&& Multi-species Richards & Lotka-Volterra &  Ram \textit{et al.} \\ \hline

\multirow{2}{*}{90:10} & Biomass      & 0.010   & 0.016   &  0.137           \\
& Fluorescence & 46  & 52   &  1399           \\ \hline

\multirow{2}{*}{70:30} & Biomass      & 0.012   & 0.018  &  0.134           \\
& Fluorescence &  60  &  47   &  1089           \\ \hline
    \multirow{2}{*}{0:100} & Biomass      &  0.022    &  0.020     &  0.080           \\
& Fluorescence &   17       &    26 &    35  \\ \hline
\rowcolor[HTML]{C0C0C0} 
\cellcolor[HTML]{C0C0C0} & Biomass &  0.013   & 0.018     &  0.150            \\
\rowcolor[HTML]{C0C0C0} 
\multirow{-2}{*}{\cellcolor[HTML]{C0C0C0}100:0}& Fluorescence &   40    & 43 &  504  \\ \hline

\rowcolor[HTML]{C0C0C0} 
\cellcolor[HTML]{C0C0C0} & Biomass      & 0.022    & 0.031   &  0.128            \\
\rowcolor[HTML]{C0C0C0} 
\multirow{-2}{*}{\cellcolor[HTML]{C0C0C0}50:50}& Fluorescence & 65    & 43    &  677  \\ \hline

\rowcolor[HTML]{C0C0C0} 
\cellcolor[HTML]{C0C0C0} & Biomass      &  0.028   & 0.040    &  0.140           \\
\rowcolor[HTML]{C0C0C0} 
\multirow{-2}{*}{\cellcolor[HTML]{C0C0C0}30:70}& Fluorescence & 71   &  41  &   350  \\ \hline
  
\end{tabular}
\caption{Median absolute error of each model for each initial condition. Rows in white are fitted simultaneously and rows in grey are predicted using the fitted parameters.}
\label{tab:MAE two}
\end{table}

\begin{table}
\centering
\begin{tabular}{l|llll}
               & Untagged single          & Tagged single        & Two-species & Overlap (\%)\\ \hline
$\alpha^g_\tau$     &                          & 0.545 ($\pm 0.0263 $)  & 0.582 ($\pm 0.0162$)    &  7.4  \\
$\kappa_\tau$     &                          & 0.995 ($\pm 0.0237$)  & 0.958 ($\pm 0.0258$)    &  13.7  \\
$c_\tau$      &                          & 0.00104 ($\pm 0.000600$) & 0.000598 ($\pm 0.000317 $)   & 30.9  \\
$\alpha_\omega$     & 3.044 ($\pm 0.260$)      &                      & 2.88 ($\pm 0.541$)    &  56.9  \\
$\kappa_\omega$     & 1.079 ($\pm 0.026$)      &                      & 1.08 ($\pm 0.0222$)   &  91.7   \\
$c_\omega$      & 0.00182 ($\pm 0.00140$)    &                      & 0.00318 ($\pm 0.00889$)  &  28.1  \\
$\nu_\omega$        & 0.243 ($\pm 0.0376$)      &                      & 0.221 ($\pm 0.0283$)    &   48.7     \\
$\beta_{\omega\tau}$   &                          &                      & 0.997 ($\pm 0.0166$)    &  n/a  \\
$\beta_{\tau\omega}$   &                          &                      & 0.987 ($\pm 0.0349$)    &  n/a\\\end{tabular}
\caption{Comparison of the mean ($\pm2$s.d.) of the single fit parameters to the parameters of our multispecies model fit (equation~\ref{hybrid}).}
\label{Model Compar}
\end{table}

\section{Discussion}
The self-consistency condition for multispecies models\cite{iwasa_aggregation_1987,berryman_logistic_1995,drossel_influence_2001,murrell_moment_2004,ansmann_building_2021,moisset_de_espanes_avoiding_2021} encompasses the most important models in both discrete and continuous time. However, it is also very restrictive, preventing most forms of multispecies ecological model that we might consider. 

Here, we used this condition to obtain the only biologically viable multispecies version of the Richards growth law~\cite{richards_flexible_1959} although we note that with modified parameterisation, this can be viewed as a special case of an ecological model by Ansmann and Bollenbach \cite{ansmann_building_2021}. Other models which can also be viewed as extensions to Richards, such as the Gilpin-Ayala model~\cite{ayala_competition_1973,gilpin_global_1973} or the model by Ram \textit{et al.}~\cite{ram_predicting_2019}, do not satisfy the self-consistency condition.

For single species, the Richards growth law is arguably the optimal modification to logistic growth in terms of the trade-off between accuracy and extra parameters (Zwietering \textit{et al.}~\cite{zwietering_modeling_1990}). As such, it is the natural basis upon which to formulate a generalisation of the Lotka-Volterra competition model as we have done here. We also obtained a new multispecies `Gompertz competition model' as a limiting case. Hybrid models incorporating both the Richards and Gompertz forms for different species can also be formed (eq~\ref{hybrid}) and proved to be valuable for describing our experimental data. Indeed, we found that our model returned an Akaike Information Criterion (AIC) value of 1412 which contrasts with an AIC value of 3452 for Lotka-Volterra.

A hallmark of a consistent multispecies model is that the parameters describing a single species remain the same in the multispecies model. Our model demonstrated this consistency in fits to our \textit{E. coli} growth experiments (Table~\ref{Model Compar}). Furthermore, altering the initial concentrations in the model enabled us to produce predictions of the resulting population dynamics which were validated against against experimental data (Figure~\ref{Fig: Predict}). In contrast, for models which do not satisfy self-consistency, we found that it was not possible to obtain accurate descriptions of the data using consistent parameters. 
It is worth noting that a lag phase is sometimes introduced at the beginning of the bacterial growth~\cite{baranyi_dynamic_1994,ram_predicting_2019}, which may improve the results for these models, at least in part, by increasing the number of model parameters. However, the Lotka-Volterra model has fewer parameters than these models and is consistent from one to two strains. We contend that the primary reason that these models fail is because they do not satisfy the self-consistency condition and so fundamentally cannot reliably describe the jump from one to two species using consistent parameters.

The only issue identified in fits to the Lotka-Volterra model is an inconsistency with the measured background biomass due to a relatively crude fit. This may be resolved by the addition of a lag phase with its extra fit parameter. It could also be that our Richards-based model is accounting for this lag in a different way. Nevertheless, our model's consistency from one to two species and capacity for prediction shows that it is capturing the underlying biological processes from a phenomenological perspective.

 The multispecies Richards model presented here is best viewed as a refinement of Lotka-Volterra competition dynamics for when higher precision is needed, similar to the use of Richards over logistic growth. This view is supported by the model having the same equilibria and stability conditions as the Lotka-Volterra model and that this is the behaviour seen in our fits to experimental data.

\section{Methods}

\subsection{\textit{E. coli} growth experiments}
\label{Sec: Physical Experiments}
Bacterial growth experiments were conducted using two E. coli MG1655 strains. These are the wild-type strain, which we refer to as ‘untagged’, and a labelled derivative which carries a constitutively expressed GFP fluorescence gene stably integrated into the chromosome at the attB lambda attachment site\cite{bottery_adaptive_2017} which we refer to as ‘tagged’.

Bacterial cultures were grown in 5 mL of tryptone soy broth (TSB) (Sigma Aldrich, UK) for 18 hours at 37°C with continuous shaking (250 RPM). Overnight cultures were then diluted into fresh TSB to a final optical density at 600 nm (OD$_{600}$) of 0.05.  Overnight cultures were mixed at defined starting ratios (100:0, 90:10, 70:30, 50:50, 30:70 and 0:100 [tagged:untagged]), and a total volume of 150 $\mu$L of each diluted culture was added to each of the seven replicate wells per ratio in a black 96-well flat-bottom microplate (Corning, UK). Each experiment included these seven technical replicates. Plates were incubated at 37 °C in a Synergy H1 multi-mode microplate reader (BioTek, UK) over a 24-hour period. Optical density at 600 nm (OD$_{600}$) and GFP fluorescence (excitation: 485 nm; emission: 528 nm) were measured every 15 minutes, with continuous shaking (250 RPM) between readings.

This methodology ensures that, within experimental precision, the initial population, population density, nutrient density, and fluid volume are the same between each well. 
We chose this methodology to capture real-time dynamics of the bacteria. However, due to fluorescence tags having an activation time,\cite{khmelinskii_tandem_2012}\cite{hebisch_high_2013} we could not find two suitable tags with quick maturation rates to effectively use fluorescence as a proxy for cell count. We instead use the fluorescence of the GFP tag as a proxy for cell density as a fast-activating tag, and use the optical density of the bacteria as the measure of total cell count. 

\subsection{Markov chain Monte Carlo (MCMC) fits}
\label{sec: MCMC}

We treat each technical replicate as an independent experiment with parameters drawn from a distribution. We denote the experimentally observed total biomass at time $t$ in well $i$ by $b_i(t)$. We denote the
 model output for well $i$ at time $t$, with parameter vector $\bm{p}_i$ by $N_{\omega,i}(\bm{p}_i,t)$ for the wild type and by $N_{\tau,i}(\bm{p}_i,t)$ for the strain tagged with the green fluorescence gene.

Experiments on empty wells within the same plate indicate the presence of background biomass (see supplementary figure~S16a). We therefore introduce a parameter $\epsilon$ to represent this background biomass, which gives the following model prediction for total biomass in well $i$:
\begin{equation}
    N_i(\bm{p}_i,\epsilon_{b,i},t) = N_{\tau,i}(\bm{p}_i,t)+N_{\omega,i}(\bm{p}_i,t)+\epsilon_i.
\end{equation}
where the subscript $i$ on $\epsilon$ allows it to vary across wells.

We assume that well gives a single realisation of the growth curve for that well with some normally distributed error around each of the measurements. We include the standard deviation $\sigma$ of this error to be a parameter in the model fit. 

For single species fits (i.e. tagged:untagged in initial proportions (100,0) or (0,100)), we fit all seven technical replicates together in a hierarchical model where all hyperparameters are 
normally distributed. Using the index $i$ to vary parameters across wells, we considered that $\alpha_i, \kappa_i, c_i$ and $\epsilon_i$ might vary between wells due to experimental variation. For example, for all seven wells $i$, $\alpha_i \sim N(\alpha,\sigma_\alpha)$, where $\alpha_i$ is the growth rate in well $i$, $\alpha$ is the hyperparameter mean of the growth rate, and $\sigma_j$ is the hyperparameter standard deviation of parameter $j$. We assume that $\nu$ does not vary between wells to reduce the number of fit parameters, although there will likely be some variation in this as well due to slight experimental variation.

The log-likelihood function of a single well, given biomass data $b_i$, is given by 
\begin{equation}
	\label{equ:ll_biomass}
	l_i(\bm{p}_i,\epsilon_i,\sigma) = \sum_t\ln\left( \frac{1}{2\pi\sigma^2} e^{\frac{-(N_i(\bm{p}_i,\epsilon_i,t) -b_i(t))^2}{2\sigma^2}} \right).
\end{equation}
The log-likelihood for the full single-species fit is then the sum of the log-likelihoods of each well.
 
For the two-species experiments, in addition to the total biomass, we also measure total fluorescence $f_i(t)$ for well $i$. Total fluorescence for well $i$ is given by our model variables as:
\begin{equation}
    F_i(\bm{p}_i,\delta_i,\rho_\omega,t)=G(N_{\tau,i}(\bm{p}_i,t),t)+ \rho_\omega N_{w,i}(\bm{p}_i,t) +\delta_i
    \label{fluorescence_function}
\end{equation}
where
\begin{equation}
    G(x(t),t) = \begin{cases}
        \rho_1 x(t) & t\leq t^* \\
        \rho_2\left(x(t)-x(t^*)\right)+\rho_1x(t^*) & t > t^*
    \end{cases},
\end{equation}
with $\rho_1=1035$, and $\rho_2=3159$
(see supplementary F) and where, similar to biomass, empty wells have a background fluorescence which we denote by $\delta_i$ for well $i$. This background fluorescence is in part caused by the background biomass. The second term in equation~\ref{fluorescence_function} accounts for a small amount of fluorescence which is emitted from the untagged strain at a rate $\rho_\omega$ (see Fig~\ref{Fig: GR Fit}f) and supplementary F).

For a single well $i$, the log-likelihood function is $l_i=l_{b_i}+l_{f_i}$, where $l_{b_i}$ and $l_{f_i}$ are the fitness functions for the total biomass and total fluorescence respectively. Again, the log-likelihood for the fit is the sum of the log-likelihoods of each well. Given biomass $b_i$ and fluorescence $f_i$, $l_{b_i}$ takes the form 
\begin{equation}
	\label{equ:ll_biomass_2}
	l_{b_i}(\bm{p}_i,\epsilon_i,\sigma) = \sum_t \ln\left( \frac{1}{2\pi\sigma^2}e^{\frac{-(N_{i}(\bm{p}_i,\epsilon_i,t)-b_i(t))^2}{2\sigma^2}} \right),
\end{equation}
and $l_{f_i}$ is given by
\begin{equation}
	\label{equ:ll_flor}
	l_{f_i}(\bm{p}_i,\delta_i,\rho_\omega,\sigma,\rho_2) = \sum_t \ln\left(\frac{1}{2\pi(\rho_2\sigma)^2}e^{\frac{-(F_i(\bm{p}_i,\delta_i,\rho_\omega,t)-f_i(t))^2}{2(\rho_2\sigma)^2}} \right).
\end{equation}
We fit to $\delta$ using an informative prior which is obtained from fits to the fluorescence in empty wells (supplementary F). For the fluorescence fits, we also scale the standard deviation $\sigma$ by $\rho_2$ to account for the difference in scale.
To constrain the model fits reliably, we needed to simultaneously fit to time courses corresponding to three initial conditions and, as with the single species-fits, we employed a hierarchical model for all parameters except for $\nu_\omega$ which gives the hyperparameters alongside specific parameterisations of each well. The priors used for model fits are given in supplementary G.

MCMC fits were performed in STAN~\cite{Stan} to maximise the log-likelihood. In each case, five chains of $10,000$ steps were generated after a burn-in period of $2500$ steps each. Convergence was established using the Gelman-Rubin convergence diagnostics~\cite{gelman_inference_1992} and examination of traces (see supplementary H). Median values and credible intervals for plotting were obtained by sampling from the obtained posterior distribution of individual wells $10,000$ times and running the model each time. The median and relevant percentiles were then determined at each time point.

The apparent steady-state observed in multispecies experiments is due to limiting factors of volume and availability of nutrients. In these experiments, decreases in population are difficult to observe and these experiments are only meaningful for characterising the initial growth phase. The measurement data was cropped at time $t=11$ hours before fitting which captured this phase. In our model fits, we assume the same competitive stresses due to resource limitations are acting on all populations through the time-course, however we do not assume that a genuine steady state has been reached in the sense that if the experiment could be continued with fixed resource limitations, then the proportion of tagged and untagged bacteria could continue to change.
\section*{Data availability}
The bacterial time courses used in this study are deposited on GitHub (\href{https://github.com/kieranjsharkey/Stan-code-for-self-consistent-multispecies-models}{https://github.com/kieranjsharkey/Stan-code-for-self-consistent-multispecies-models}).
\section*{Code availability}
The computer code used in this study is deposited on GitHub (\href{https://github.com/kieranjsharkey/Stan-code-for-self-consistent-multispecies-models}{https://github.com/kieranjsharkey/Stan-code-for-self-consistent-multispecies-models}).

\printbibliography[heading=bibintoc]

\section*{Acknowledgements}
 The E. coli strain MG1655 wild type and with the fluorescence gene were provided by Dr Micheal Bottery, University of Manchester.
 \section*{Funding}
This work was supported by the Engineering and Physical Sciences Research Council [EP/T031727/1].
\section*{Author contributions}
K.J.S. conceptualised, designed and supervised the study. C.P.S. and K.J.S. performed the analysis and wrote the paper. C.E.O. and K.P. assisted with MCMC model fitting, C.P.C. and P.M.D.S performed the experiments. K.S.B. designed and supervised the experiments. All authors read and approved the final manuscript.
\appendix
\renewcommand{\thefigure}{S\arabic{figure}}
\setcounter{figure}{0}

\renewcommand{\thetable}{S\arabic{table}}
\setcounter{table}{0}

\renewcommand{\theequation}{S\arabic{equation}}
\setcounter{equation}{0}

\newpage
\section*{Supplementary Information}
\section{Self-consistency condition}
\subsection{Continuous-time self-consistency}
For equation~1, let us add the equations for species $p$ and species $q$ together:
\begin{equation}
    \frac{dx_p}{dt}+\frac{dx_q}{dt}=x_pf_p\left (\sum_jb_{pj}x_j\right )+x_qf_q\left (\sum_jq_{qj}x_j\right )
\end{equation}
When species $p$ and $q$ are identical, we have $f_p(x)=f_q(x)=f(x)$ for all $x$ and $b_{pi}=b_{qi}$ for all species $i$. We also have $b_{pq}=b_{qp}$ and it follows that $b_{pp}=b_{qp}=b_{pq}=b_{qq}=b$ and so:
\begin{eqnarray*}
    \frac{dx_p}{dt}+\frac{dx_q}{dt}&=&x_pf\left (\sum_{j\notin\{p,q\}}b_{pj}x_j+b_{pp}x_p+b_{pq}x_q\right )+x_qf\left (\sum_{j\notin\{p,q\}}b_{qj}x_j+b_{qp}x_p+b_{qq}x_q\right ) \\
    &=&(x_p+x_q)f\left (\sum_{j\notin\{p,q\}}b_{pj}x_j+b(x_p+x_q)\right )
    \end{eqnarray*}
    which is the form of the equation for a species with population $x_p+x_q$ as required.
\subsection{Discrete-time self-consistency}
Exactly as for the continuous-time case, for equation~2, let us add the equations for species $p$ and species $q$ together:
\begin{equation}
    X_p(t+1)+X_q(t+1)=X_p(t)F_p\left (\sum_jB_{pj}X_j(t)\right )+X_q(t)F_q\left (\sum_jB_{qj}X_j(t)\right ) \nonumber
\end{equation}
When species $p$ and $q$ are identical we have $F_p(x)=F_q(x)=F(x)$ for all $x$ and $B_{pj}=B_{qj}$ for all species $j$. We also have $B_{pq}=B_{qp}$ and it follows that $B_{pp}=B_{qp}=B_{pq}=B_{qq}=B$ and so:
\begin{eqnarray*}
X_p(t+1)+X_q(t+1)&=X_p(t)F\left (\sum_{j\notin\{p,q\}}B_{pj}X_j(t)+B_{pp}X_p(t)+B_{pq}X_q(t)\right ) \\
&+X_q(t)F\left (\sum_{j\notin\{p,q\}}B_{qj}X_j(t)+B_{qp}X_p(t)+B_{qq}X_q(t)\right ) \\
    &=(X_p(t)+X_q(t))F\left (\sum_{j\notin\{p,q\}}B_{pj}X_j(t)+B(X_p(t)+X_q(t))\right )
\end{eqnarray*}
which is the form of the equation for a species with population $X=X_p+X_q$ as required.

\subsection{Gilpin-Ayala self-consistency}

The Gilpin-Ayala model \cite{ayala_competition_1973,gilpin_global_1973} can be written as 
\begin{equation}
    \frac{dN_i}{dt} = \alpha_i N_i \left(1 - \left(\frac{N_i}{\kappa_i}\right)^{\nu_i} - \sum_{j=1, j\neq i}^n \beta_{ij}N_j\right)
\end{equation}
for $n$ species with populations $N_i$ where $i\in\{1,2,...,n\}$. It reduces to the Richards model for single species and it reduces to the Lotka-Volterra model when $\nu_i=1$ for all species $i$. However, we can show that this does not satisfy the self-consistency condition as follows. 

Consider the system for two species:
\begin{eqnarray}
    \frac{dN_1}{dt} &=& \alpha_1N_1\left(1-\left(\frac{N_1}{\kappa_1}\right)^{\nu_1}-\beta_{12}N_2\right) \\
    \frac{dN_2}{dt} &=& \alpha_2N_2\left(1-\left(\frac{N_2}{\kappa_2}\right)^{\nu_2}-\beta_{21}N_1\right).
\end{eqnarray}
Now suppose that the two species are identical:
\begin{eqnarray}
    \frac{dN_1}{dt} &=& \alpha N_1\left(1-\left(\frac{N_1}{\kappa}\right)^{\nu}-N_2\right) \\
    \frac{dN_2}{dt} &=& \alpha N_2\left(1-\left(\frac{N_2}{\kappa}\right)^{\nu}-N_1\right).
\end{eqnarray}
We can now sum these equations to retrieve an equation for the population as a whole: 
\begin{eqnarray}
    \frac{dN_1}{dt} + \frac{dN_2}{dt} &=& \alpha\left(N_1\left(1-\left(\frac{N_1}{\kappa}\right)^{\nu}-N_2\right) + N_2\left(1-\left(\frac{N_2}{\kappa}\right)^{\nu}-N_1\right)\right) \\
    &=& \alpha\left(N_1 + N_2 -2N_1N_2-\frac{N_1^{\nu+1}+N_2^{\nu+1}}{\kappa^\nu}\right).
\end{eqnarray}
This does not reduce to the Richards equation (or any function of $N_1+N_2$), and so the self-consistency condition is not met. 

\subsection{Ram \textit{et al.} self-consistency}

The model by Ram \textit{et al.}\cite{ram_predicting_2019} is another possibility for generalising Richards to multispecies. This was proposed as an extension of the Baranyi–Roberts model~\cite{baranyi_dynamic_1994} to two species where the Baranyi–Roberts model is a generalisation of the Richards model with the addition of a lag-term. Without the lag term, the model by Ram \textit{et al.} can be written as 
\begin{equation}
    \frac{dN_i}{dt} = \alpha_i N_i \left(1 - \sum_{j=1}^n \beta_{ij}\left(\frac{N_j}{\kappa_j}\right)^{\nu_j}\right).
    \label{Rametal}
\end{equation}
This reduces to the Richards model for a single species and reduces to Lotka-Volterra when $\nu_i=1$ for all species $i$.  We can show that this model does not satisfy the self-consistency condition by considering the two-species case:
\begin{eqnarray}
    \frac{dN_1}{dt} &=& \alpha_1N_1\left(1-\left(\frac{N_1}{\kappa_1}\right)^{\nu_1}-\beta_{12}\left(\frac{N_2}{\kappa_2}\right)^{\nu_2}\right) \\
    \frac{dN_2}{dt} &=& \alpha_2N_2\left(1-\left(\frac{N_2}{\kappa_2}\right)^{\nu_2}-\beta_{21}\left(\frac{N_1}{\kappa_1}\right)^{\nu_1}\right).
\end{eqnarray}
If the two species are identical, this becomes
\begin{eqnarray}
    \frac{dN_1}{dt} &=& \alpha N_1\left(1-\left(\frac{N_1}{\kappa}\right)^{\nu}-\left(\frac{N_2}{\kappa}\right)^{\nu}\right) \\
    \frac{dN_2}{dt} &=& \alpha N_2\left(1-\left(\frac{N_2}{\kappa}\right)^{\nu}-\left(\frac{N_1}{\kappa}\right)^{\nu}\right).
\end{eqnarray}
Summing these equations gives
\begin{equation}
    \frac{dN_1}{dt} + \frac{dN_2}{dt} = \alpha\left(N_1 + N_2\right)\left(1-\frac{N_1^\nu + N_2^\nu}{\kappa^\nu}\right).
\end{equation}
which is not the Richards equation (or any model that can be written as a function of $N_1+N_2$).
\section{Multi-species Gompertz limit}
Consider the multispecies Richards model (equation~6) and make the reparameterisation $\alpha_i=\alpha^g_i/\nu_i$ where the superscript $g$ denotes `Gompertz':
\begin{equation}
    \frac{dN_i}{dt} = \frac{\alpha_i^g}{\nu_i} N_i \left(1 -  \left( \sum_{j} \beta_{ij}\frac{N_j}{\kappa_j}\right)^{\nu_i} \right). \nonumber
\end{equation}
Now we make use of the limit
\begin{equation}
    \lim_{\nu\rightarrow 0}\frac{1}{\nu}\left (1-x^\nu\right )=-\ln(x)
\end{equation}
where we identify $x$ with $\sum_{j} \beta_{ij}\frac{N_j}{\kappa_j}$ and $\nu$ with $\nu_i$. This gives the Gompertz limit ($\nu_i\rightarrow 0$):
\begin{equation}
    \frac{dN_i}{dt}=-\alpha^g_iN_i\ln\left (\sum_{j} \beta_{ij}\frac{N_j}{\kappa_j}\right )
\end{equation}
\section{Single-species parameter distributions}
\label{C}
\begin{figure}
\centering
    \begin{subfigure}[t]{0.25\textwidth}
        \centering
        \includegraphics[width=\linewidth]{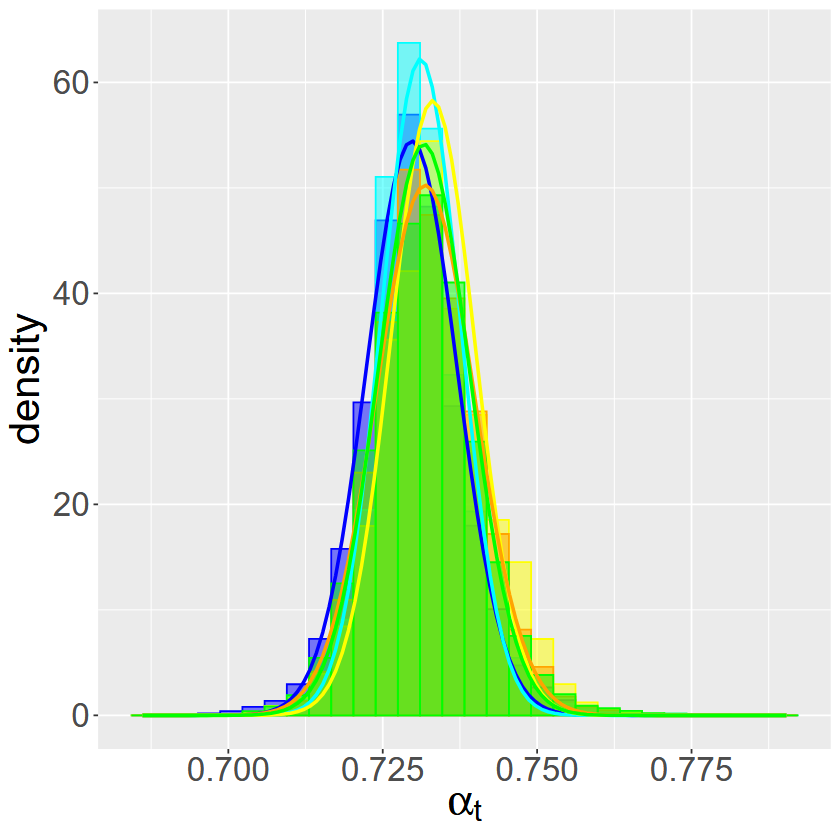}
        \caption{$\alpha_\tau$}
    \end{subfigure}
    ~
    \begin{subfigure}[t]{0.25\textwidth}
        \centering
        \includegraphics[width=\linewidth]{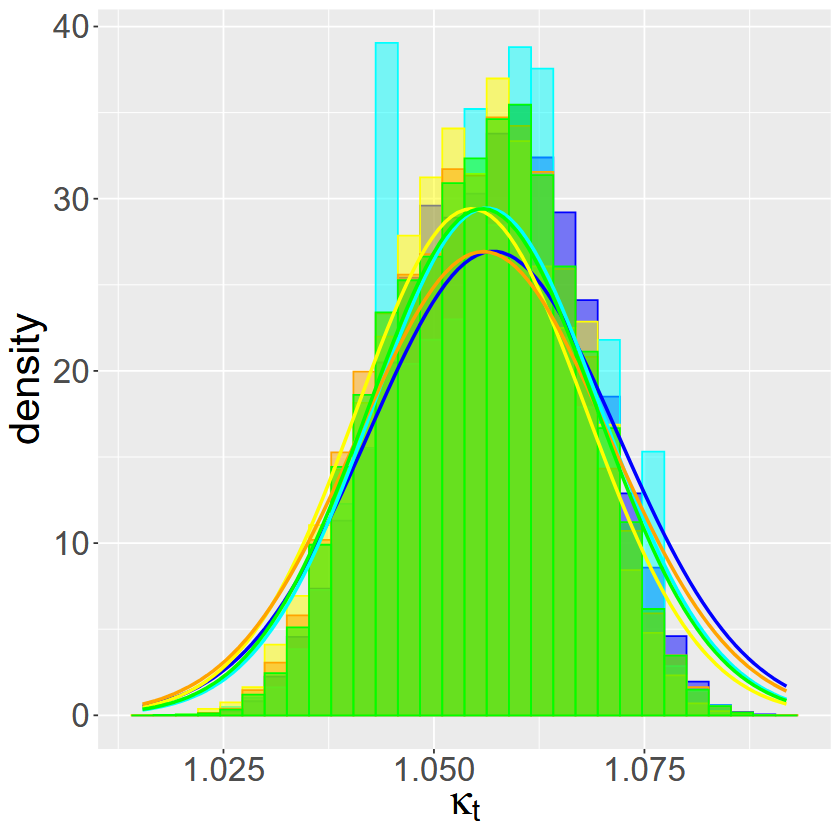}
        \caption{$\kappa_\tau$}
    \end{subfigure}
    ~
    \begin{subfigure}[t]{0.25\textwidth}
        \centering
        \includegraphics[width=\linewidth]{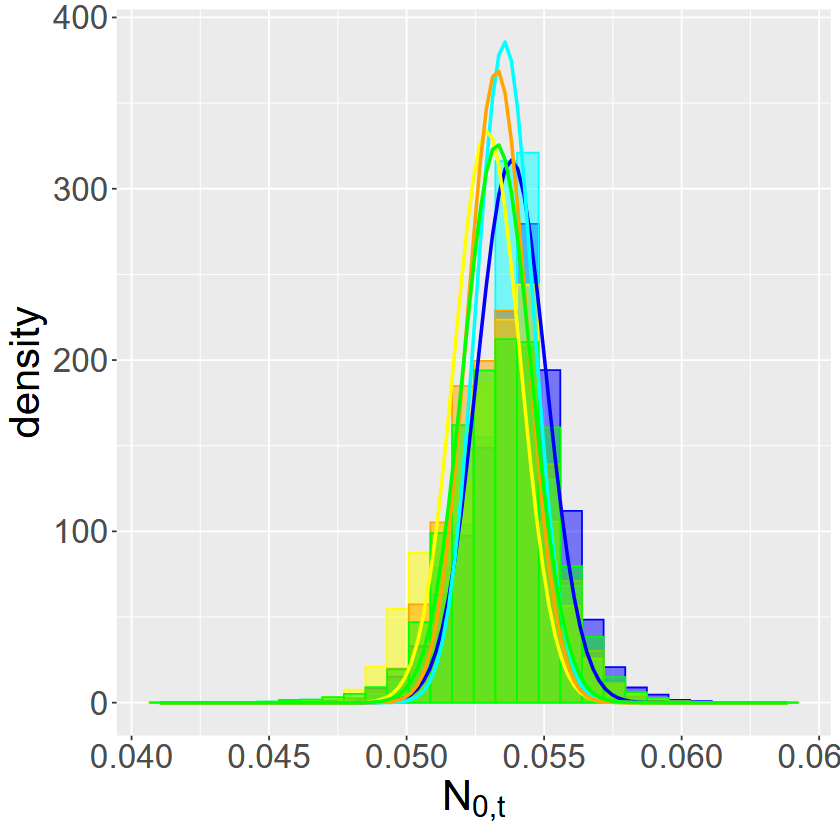}
        \caption{$c_\tau$}
    \end{subfigure}
    \\
    \begin{subfigure}[t]{0.25\textwidth}
        \centering
        \includegraphics[width=\linewidth]{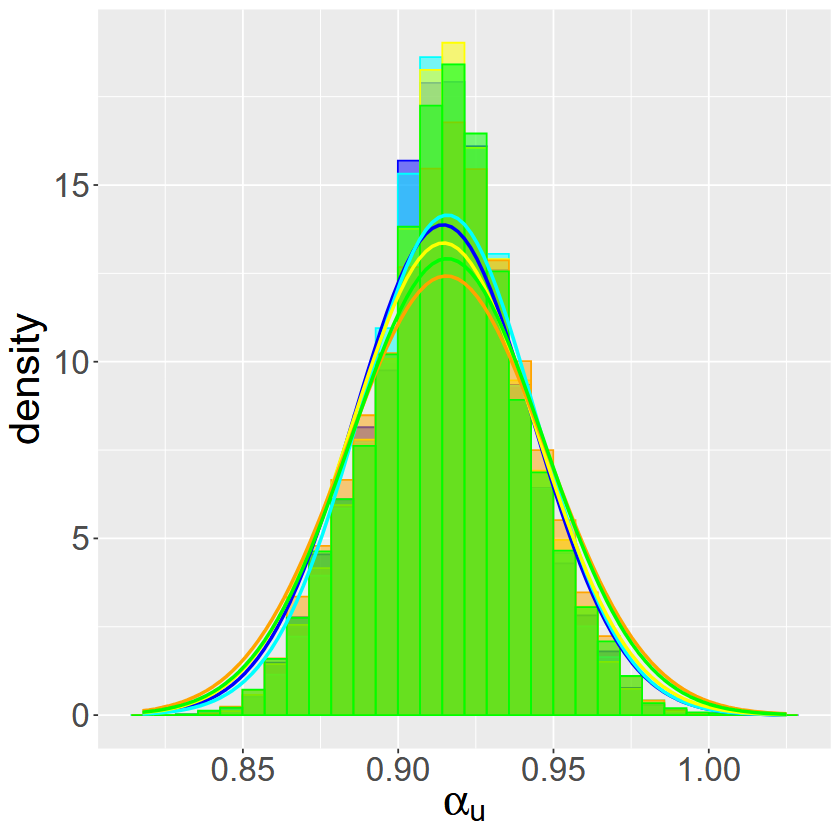}
        \caption{$\alpha_\omega$}
    \end{subfigure}
    ~
    \begin{subfigure}[t]{0.25\textwidth}
        \centering
        \includegraphics[width=\linewidth]{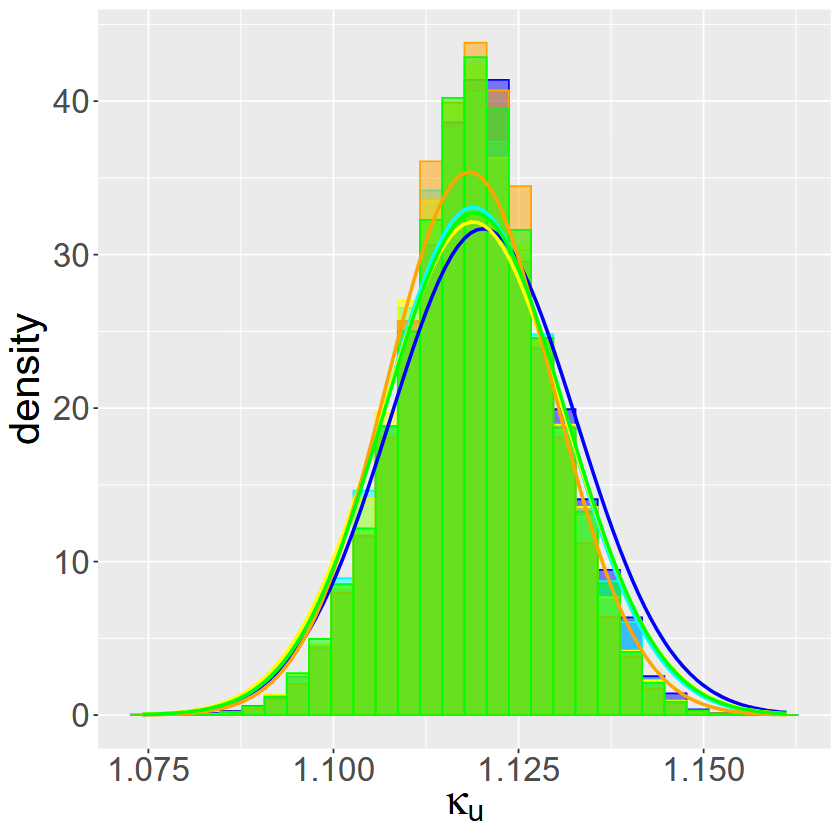}
        \caption{$\kappa_\omega$}
    \end{subfigure}
    ~
    \begin{subfigure}[t]{0.25\textwidth}
        \centering
        \includegraphics[width=\linewidth]{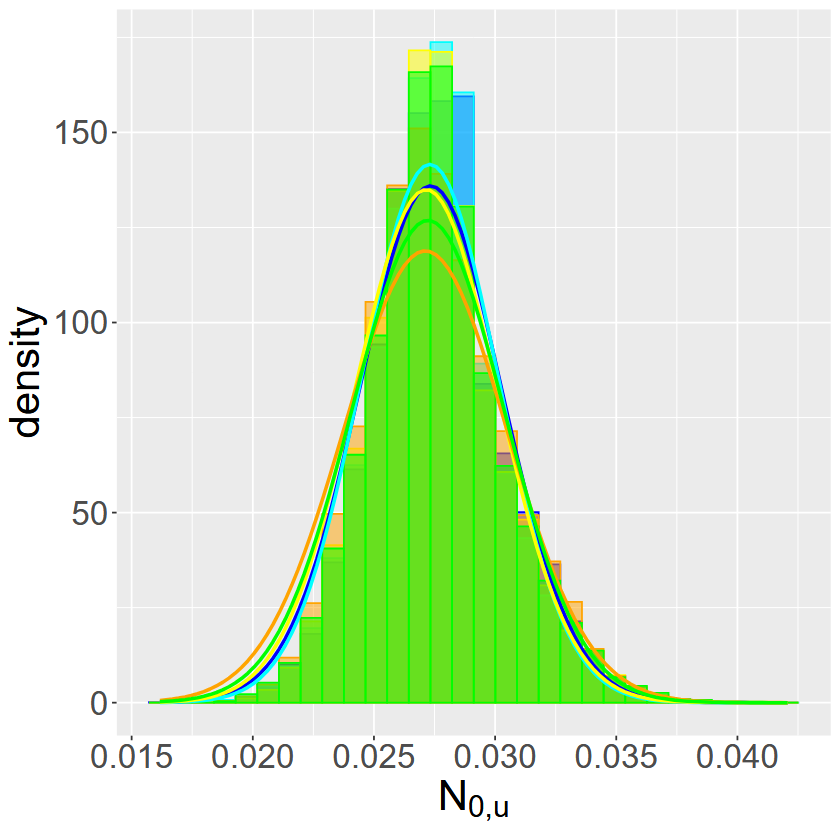}
        \caption{$c_\omega$}
    \end{subfigure}
    \\
    \begin{subfigure}[t]{0.25\textwidth}
        \centering
        \includegraphics[width=\linewidth]{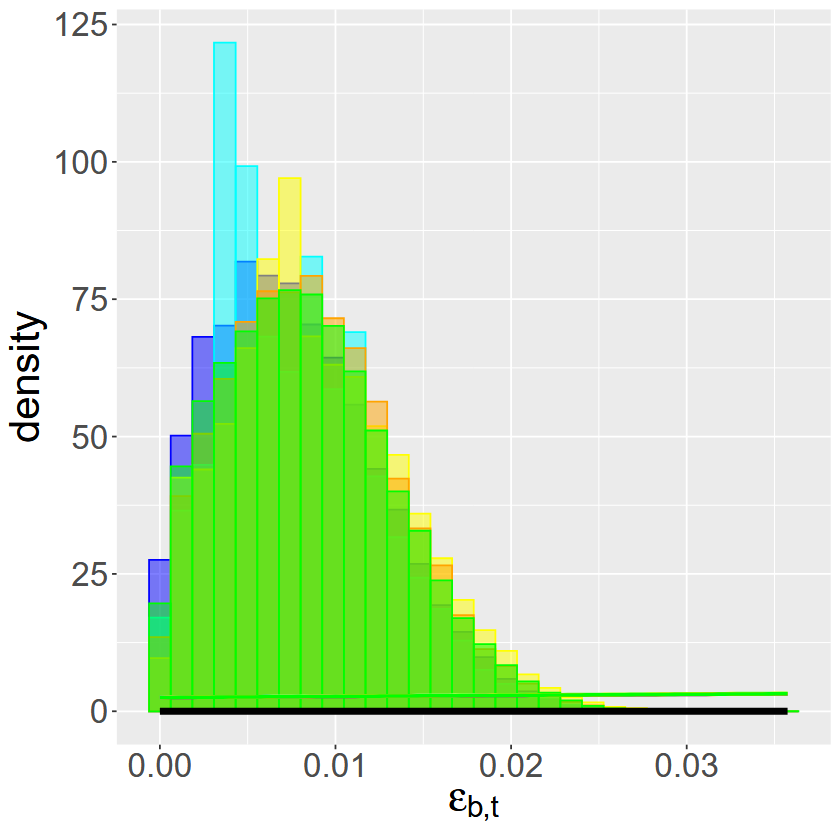}
        \caption{$\epsilon_\tau$}
    \end{subfigure}~
    \begin{subfigure}[t]{0.25\textwidth}
        \centering
        \includegraphics[width=\linewidth]{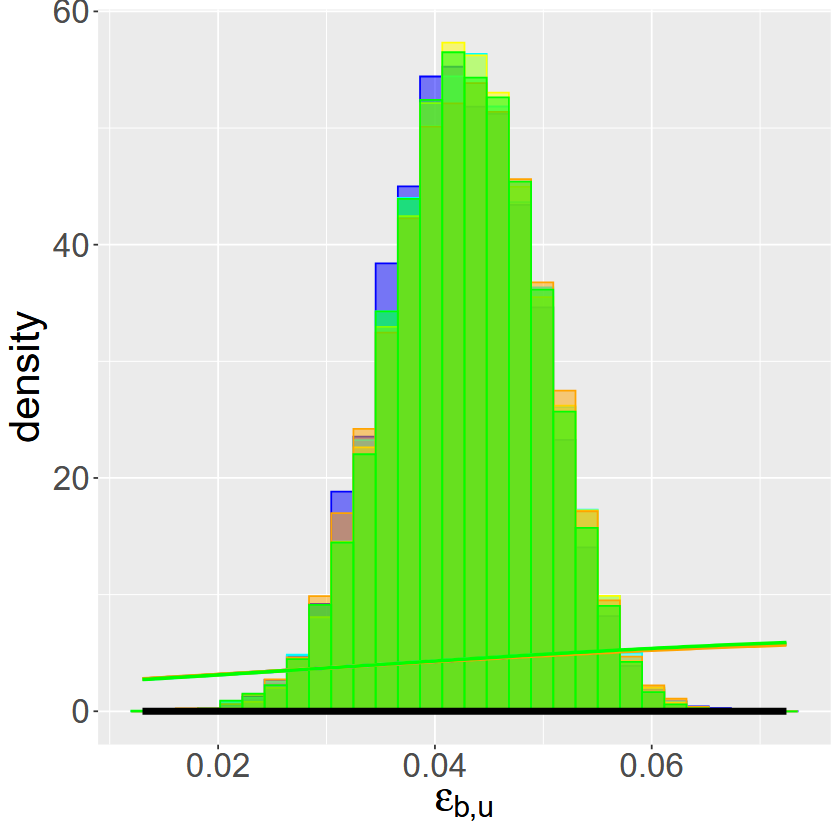}
        \caption{$\epsilon_\omega$}
    \end{subfigure}
    \caption{Histograms of the posterior distributions of the parameters of the logistic model fitted to both the tagged and untagged strains. Each colour represents a distinct chain of the MCMC and histograms are a combination of parameters from all wells. Lines represent the average metaparameter distribution, and the black curves in figures g and h represents the prior on the meta-parameter mean of $\epsilon$ (section~\ref{background priors}).}
    \label{S1}
\end{figure}

\begin{figure}
\centering
    \begin{subfigure}[t]{0.25\textwidth}
        \centering
        \includegraphics[width=\linewidth]{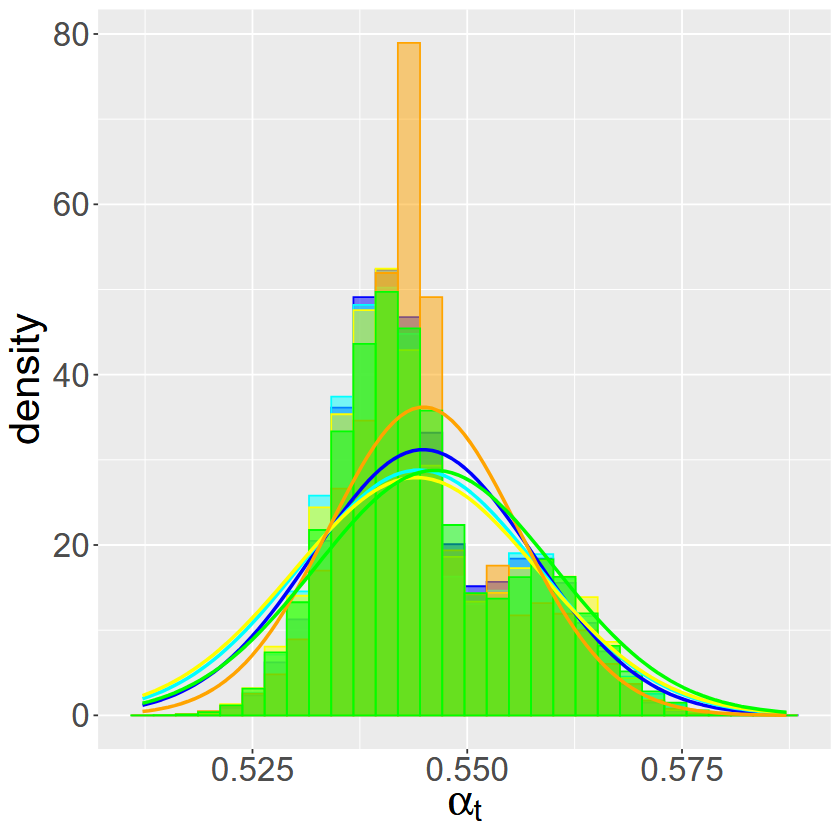}
        \caption{$\alpha^g_\tau$}
    \end{subfigure}
    ~
    \begin{subfigure}[t]{0.25\textwidth}
        \centering
        \includegraphics[width=\linewidth]{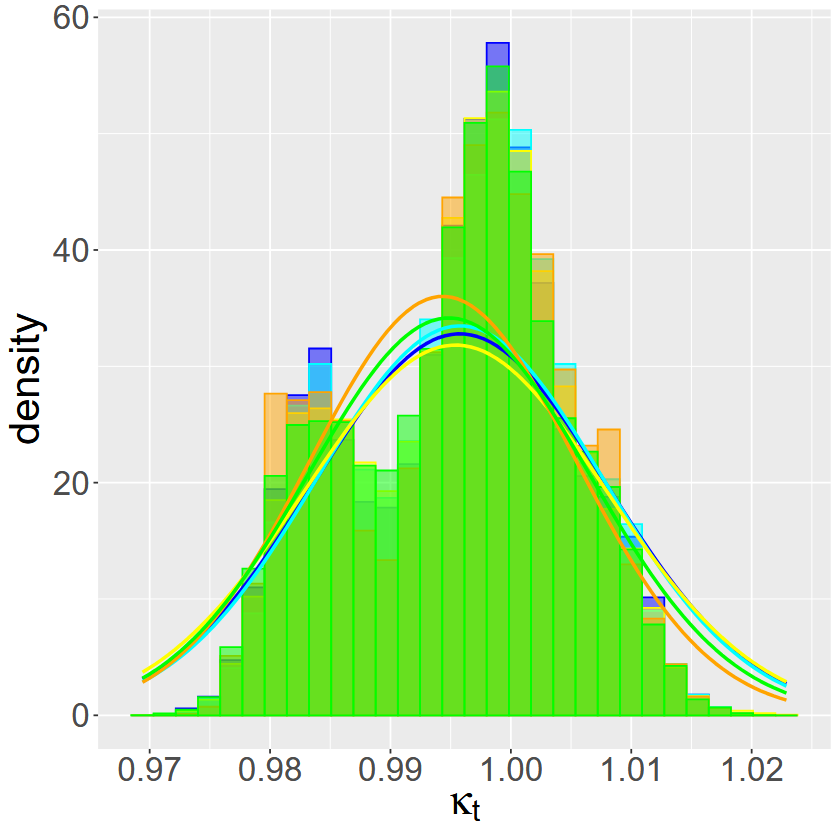}
        \caption{$\kappa_\tau$}
    \end{subfigure}
    ~
    \begin{subfigure}[t]{0.25\textwidth}
        \centering
        \includegraphics[width=\linewidth]{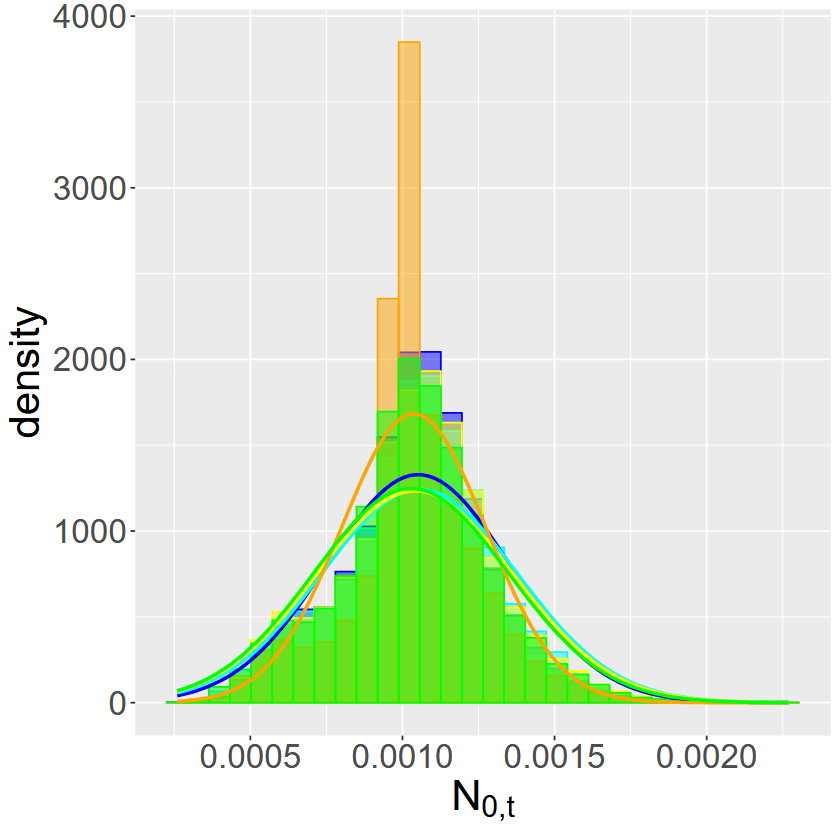}
        \caption{$c_\tau$}
    \end{subfigure}
    \\
    \begin{subfigure}[t]{0.25\textwidth}
        \centering
        \includegraphics[width=\linewidth]{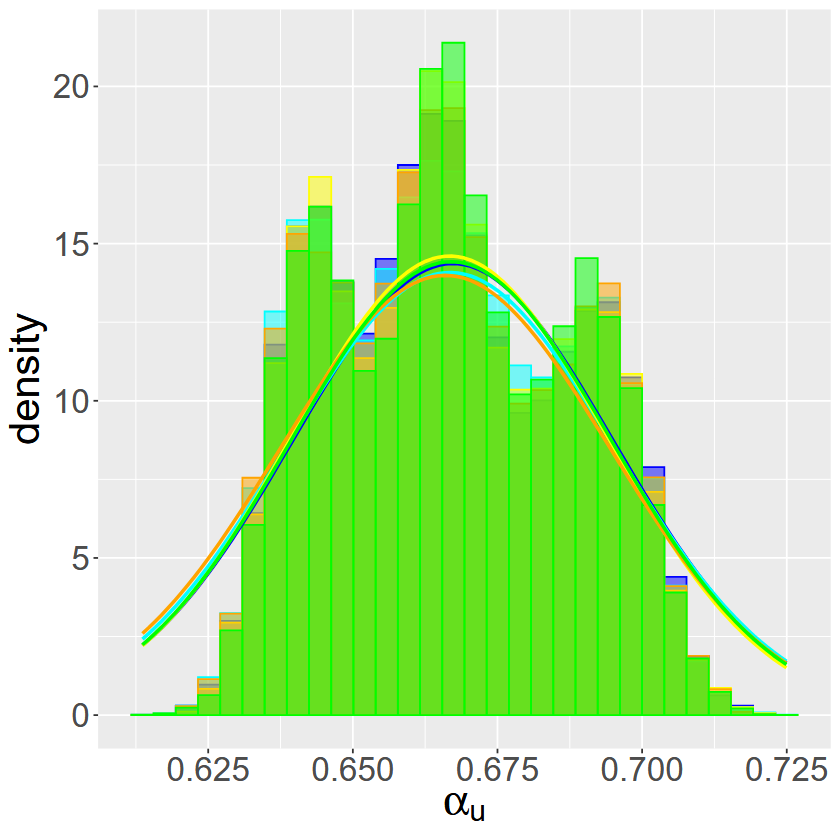}
        \caption{$\alpha^g_\omega$}
    \end{subfigure}
    ~
    \begin{subfigure}[t]{0.25\textwidth}
        \centering
        \includegraphics[width=\linewidth]{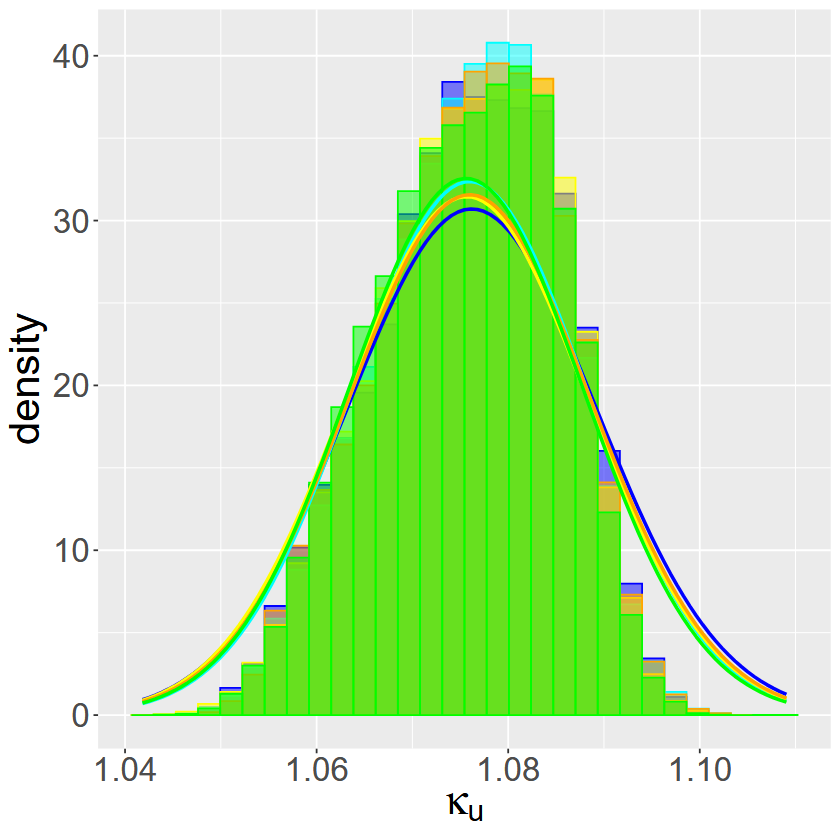}
        \caption{$\kappa_\omega$}
    \end{subfigure}
    ~
    \begin{subfigure}[t]{0.25\textwidth}
        \centering
        \includegraphics[width=\linewidth]{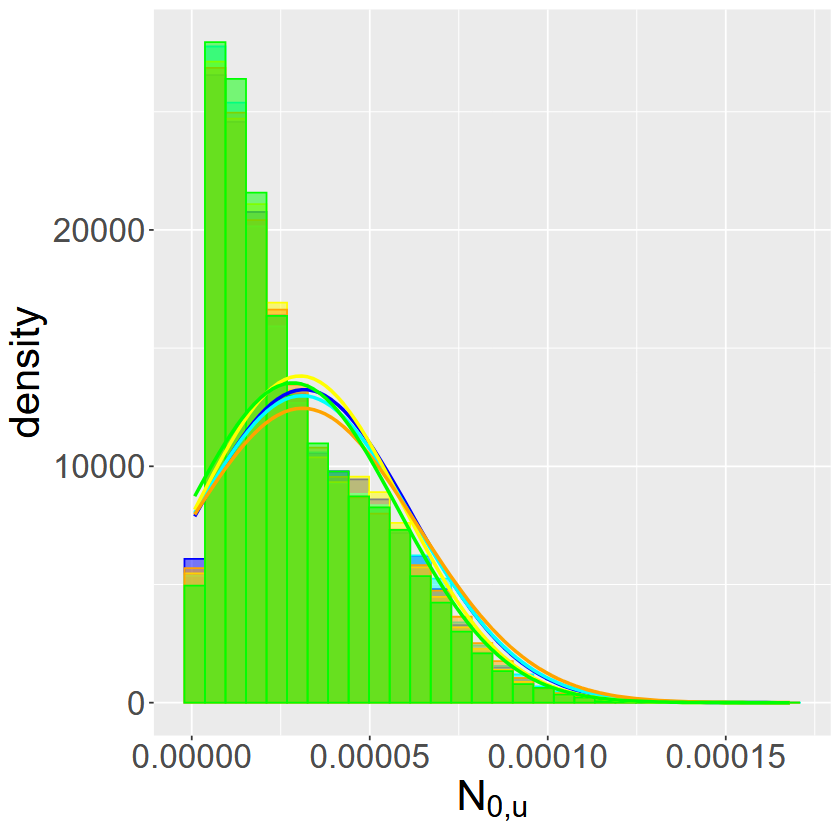}
        \caption{$c_\omega$}
    \end{subfigure}
    \\
    \begin{subfigure}[t]{0.25\textwidth}
        \centering
        \includegraphics[width=\linewidth]{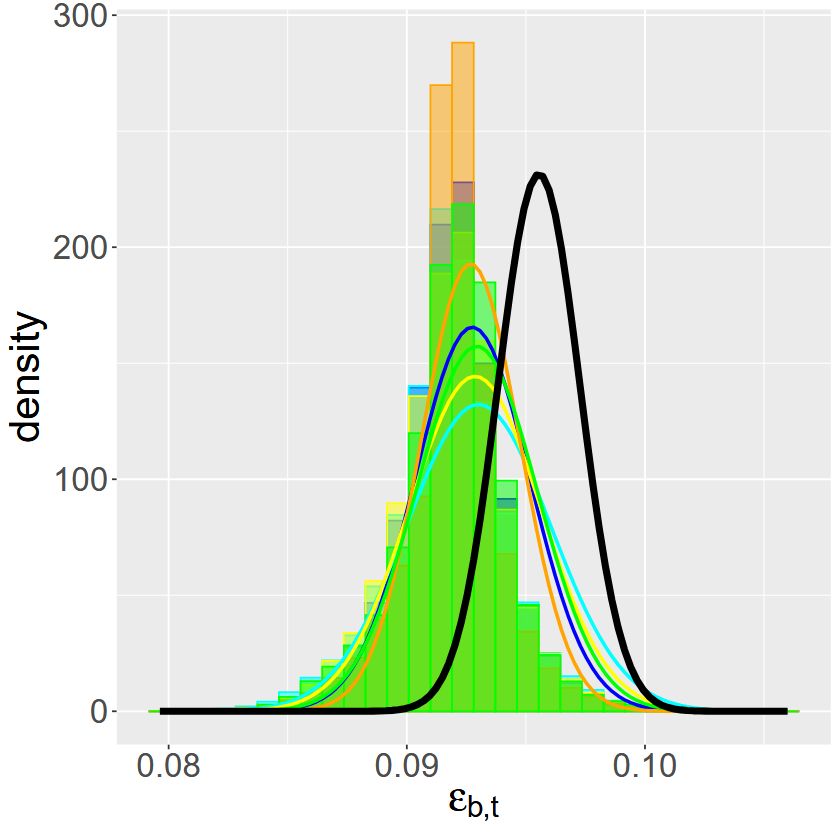}
        \caption{$\epsilon_\tau$}
    \end{subfigure}
    ~
    \begin{subfigure}[t]{0.25\textwidth}
        \centering
        \includegraphics[width=\linewidth]{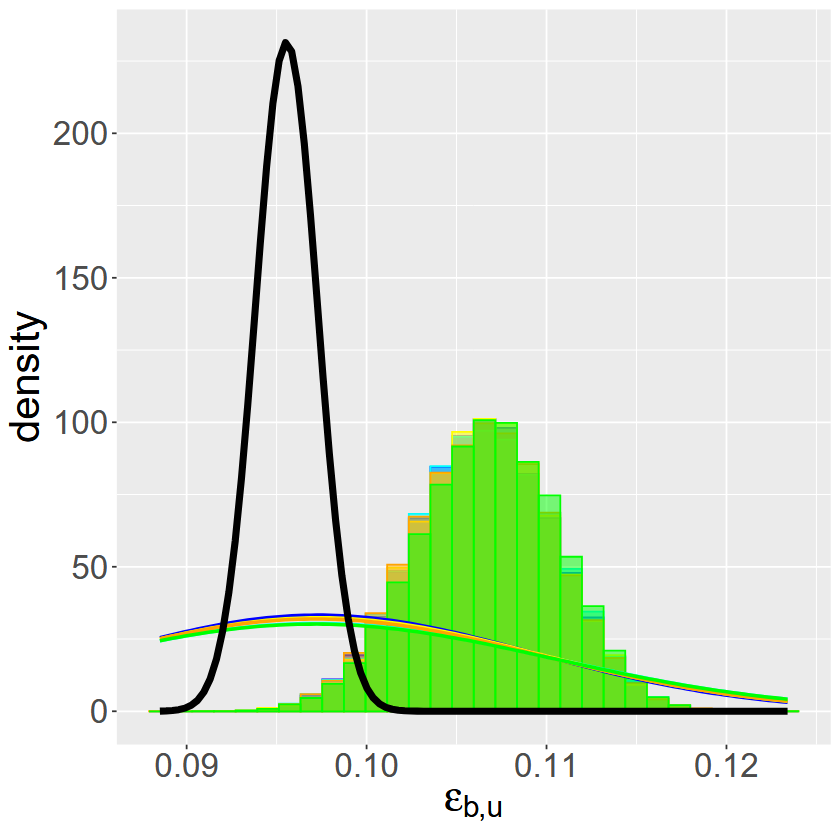}
        \caption{$\epsilon_\omega$}
    \end{subfigure}
    \caption{Histograms of the posterior distributions of the parameters of the Gompertz model fitted to both the tagged and untagged strains. Each colour represents a distinct chain of the MCMC and histograms are a combination of parameters from all wells. Lines represent the average metaparameter distribution, and the black curves in figures g and h represents the prior on the meta-parameter mean of $\epsilon$ (section~\ref{background priors}).}
    \label{S2}
\end{figure}

\begin{figure}
    \centering
    \begin{subfigure}[t]{0.25\textwidth}
        \centering
        \includegraphics[width=\linewidth]{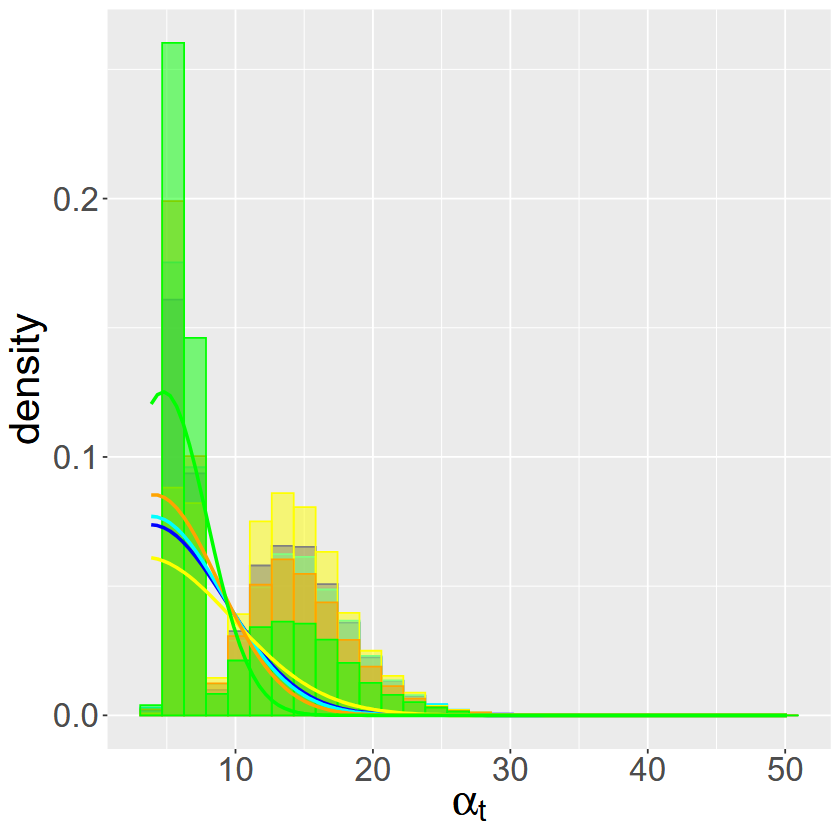}
        \caption{$\alpha_\tau$}
    \end{subfigure}
    ~
    \begin{subfigure}[t]{0.25\textwidth}
        \centering
        \includegraphics[width=\linewidth]{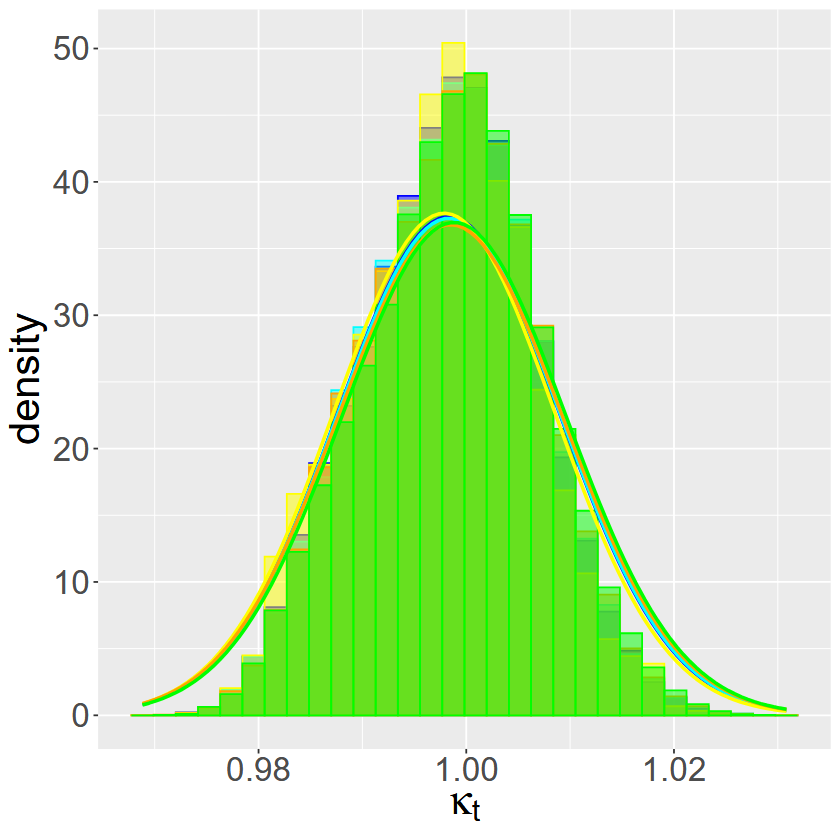}
        \caption{$\kappa_\tau$}
    \end{subfigure}
    ~
    \begin{subfigure}[t]{0.25\textwidth}
        \centering
        \includegraphics[width=\linewidth]{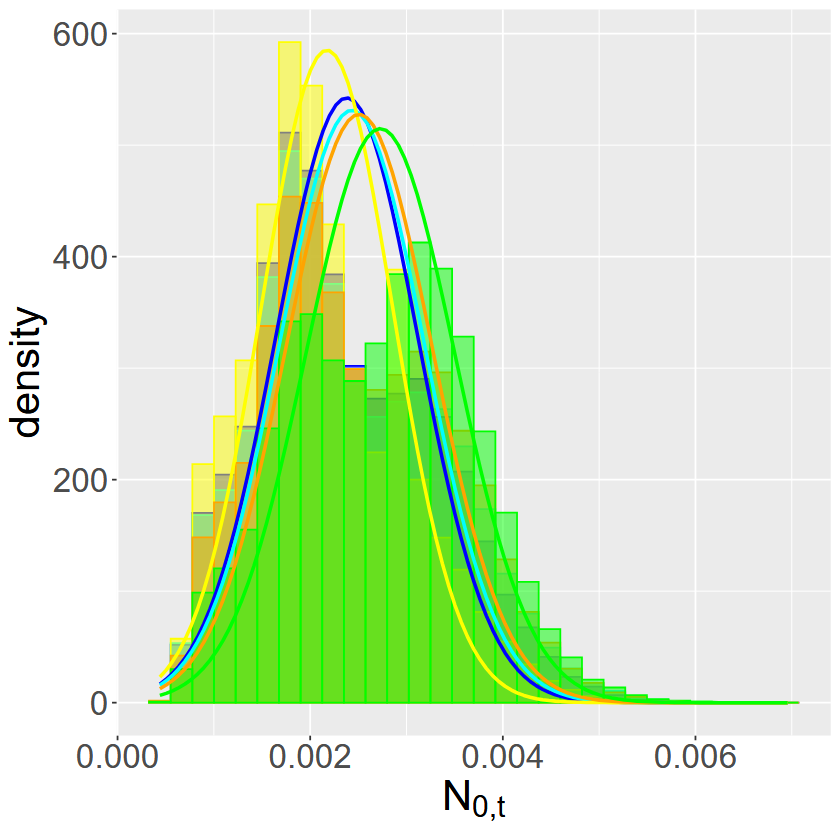}
        \caption{$c_\tau$}
    \end{subfigure}
    \\
    \begin{subfigure}[t]{0.25\textwidth}
        \centering
        \includegraphics[width=\linewidth]{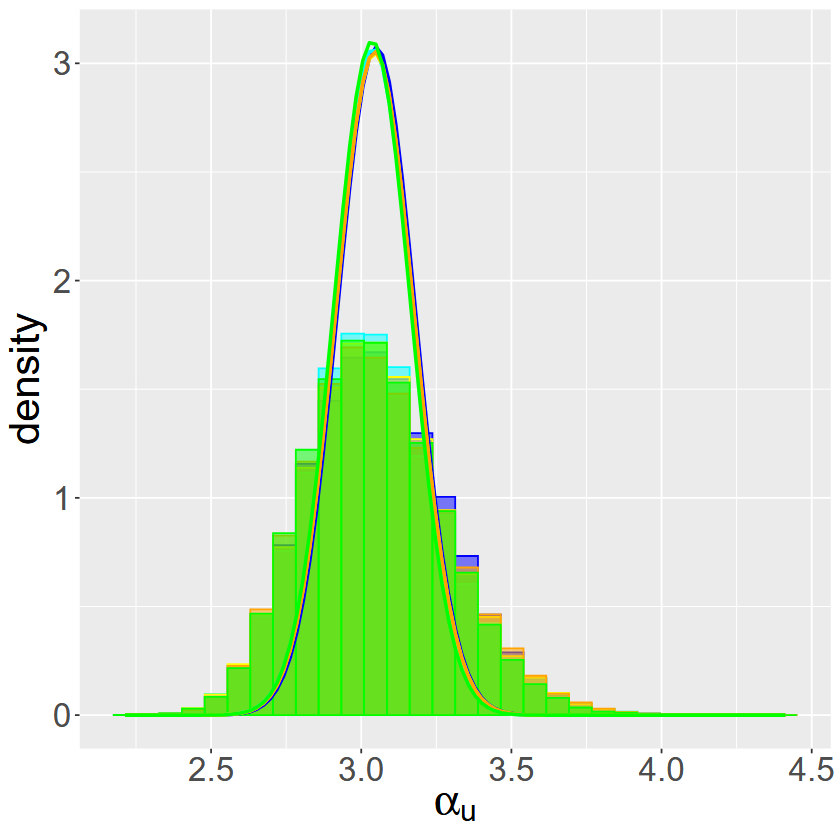}
        \caption{$\alpha_\omega$}
    \end{subfigure}
    ~
    \begin{subfigure}[t]{0.25\textwidth}
        \centering
        \includegraphics[width=\linewidth]{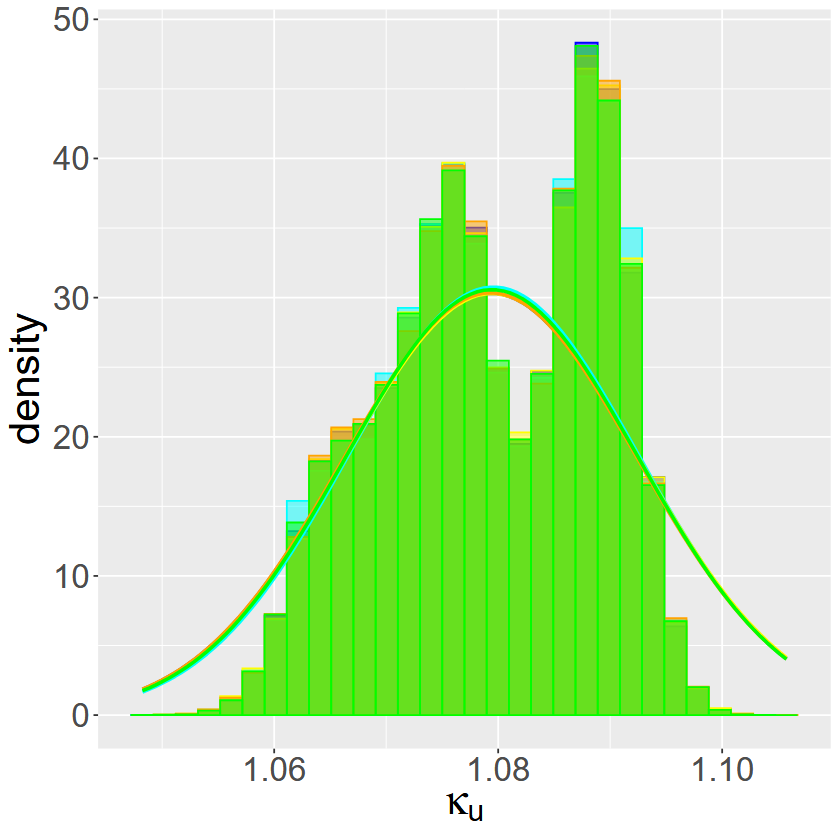}
        \caption{$\kappa_\omega$}
    \end{subfigure}
    ~
    \begin{subfigure}[t]{0.25\textwidth}
        \centering
        \includegraphics[width=\linewidth]{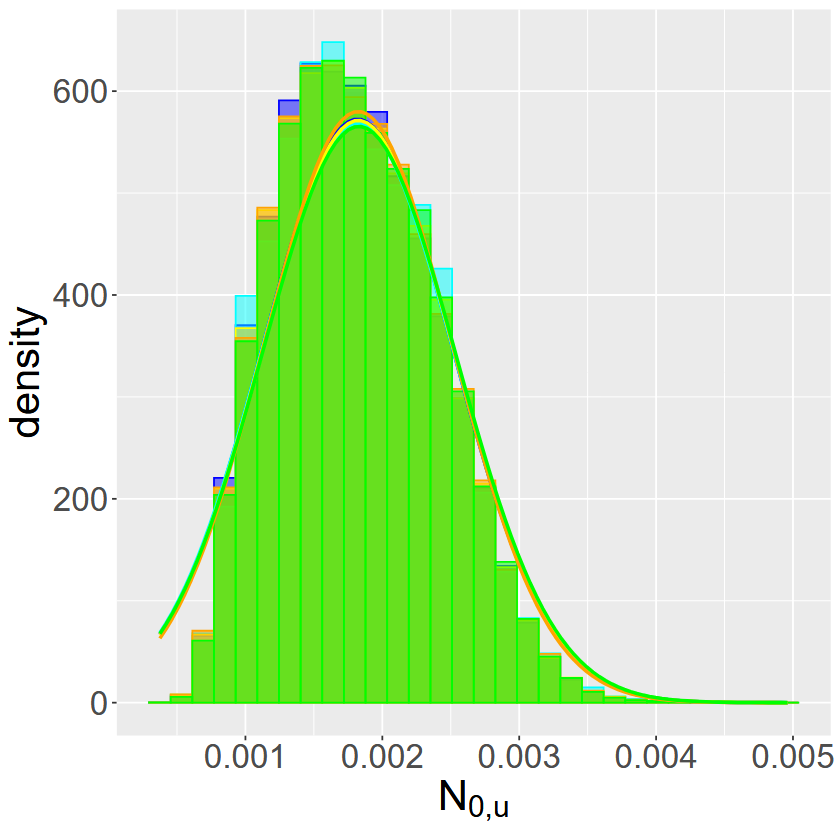}
        \caption{$c_\omega$}
    \end{subfigure}
    \\
    \begin{subfigure}[t]{0.25\textwidth}
        \centering
        \includegraphics[width=\linewidth]{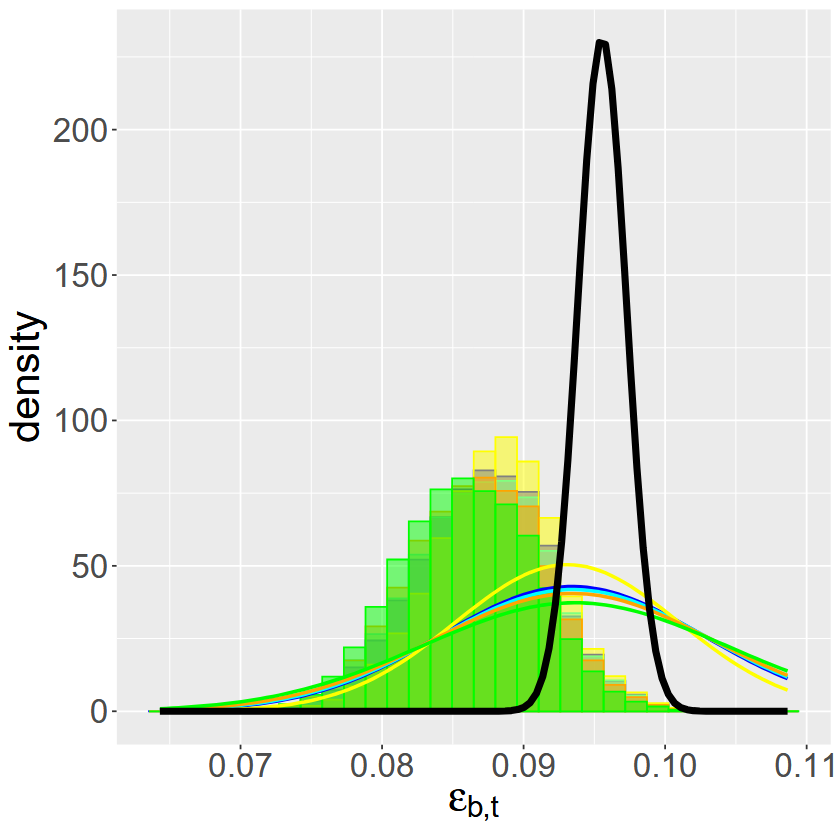}
        \caption{$\epsilon_\tau$}
    \end{subfigure}
    ~
    \begin{subfigure}[t]{0.25\textwidth}
        \centering
        \includegraphics[width=\linewidth]{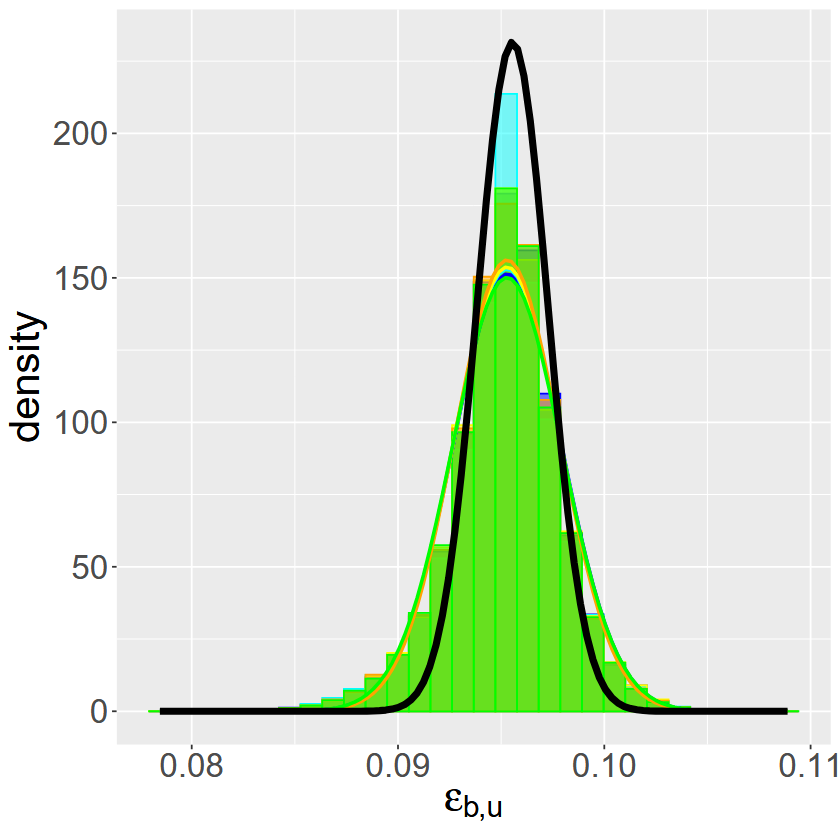}
        \caption{$\epsilon_\omega$}
    \end{subfigure}
    ~
    \begin{subfigure}[t]{0.25\textwidth}
        \centering
        \includegraphics[width=\linewidth]{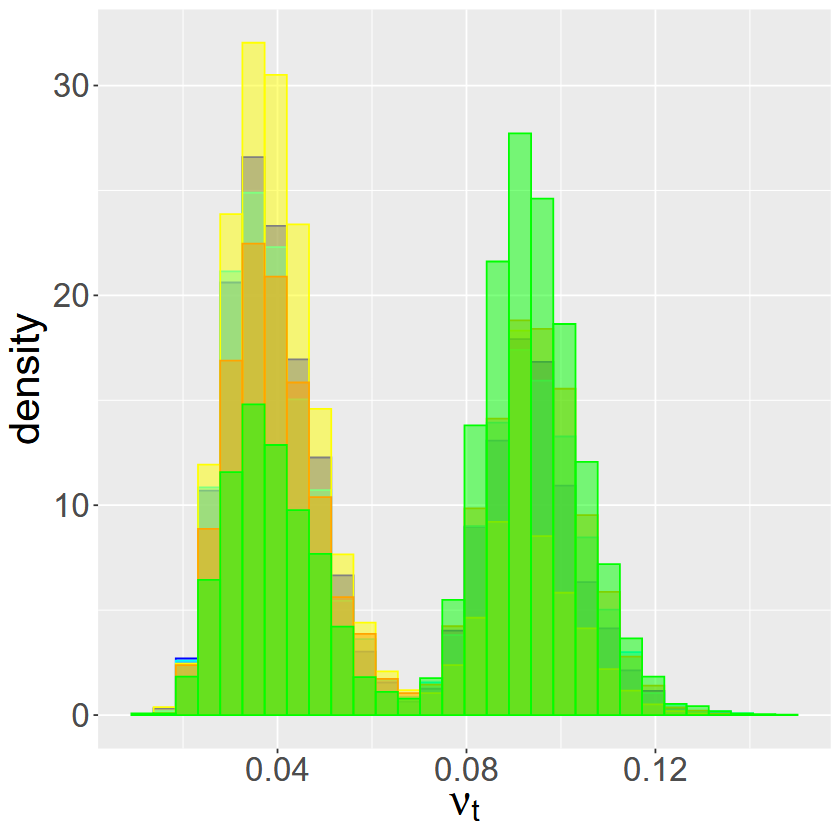}
        \caption{$\nu_\tau$}
    \end{subfigure}
    ~
    \begin{subfigure}[t]{0.25\textwidth}
        \centering
        \includegraphics[width=\linewidth]{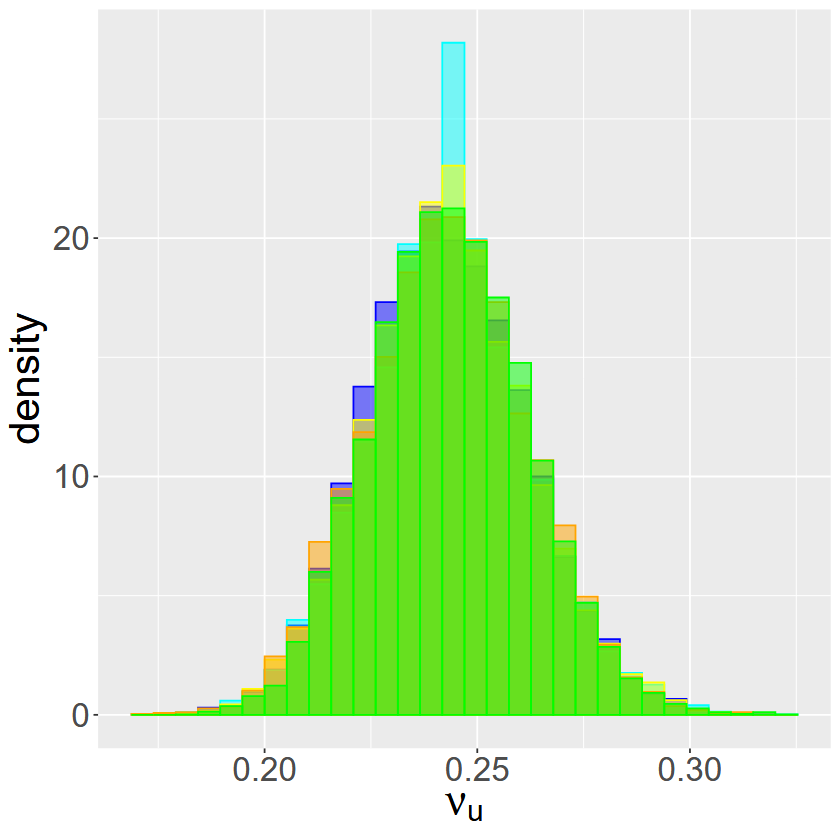}
        \caption{$\nu_\omega$}
    \end{subfigure}
    \caption{Histograms of the posterior distributions of the parameters of the Richards model fitted to both the tagged and untagged strains. Each colour represents a distinct chain of the MCMC and histograms are a combination of parameters from all wells. Lines represent the average metaparameter distribution, and the black curves in figures g and h represents the prior on the meta-parameter mean of $\epsilon$ (section~\ref{background priors}).}
    \label{S3}
\end{figure}

The posterior parameter distributions from our MCMC fits for the Logistic, Gompertz and Richards models are shown in figures~\ref{S1},~\ref{S2} and~\ref{S3} respectively. Note that the histograms for tagged ($\tau$ subscripts) are from a separate fit to those for untagged ($\omega$ subscripts). Prior distributions for all fits are discussed in section~\ref{priors}.

Figures~\ref{S1}g and~~\ref{S1}h show that the logistic model returns background biomass values $\epsilon_\tau$ and $\epsilon_\omega$ which are well outside the priors for this parameter (black line) which are obtained from measurements on empty wells (section~\ref{background priors}). The fits to the growth curves are of good quality (figure~1a,1b and table 2), but higher values of $c_\tau$ and $c_\omega$ are needed than for the Gompertz and Richards models and this is being offset by lower values of background biomass which are inconsistent with the measured values (section~\ref{background priors}).


In figure~\ref{S2}, we see that the Gompertz model is in better agreement with our data-informed prior for $\epsilon$. The histograms are not always unimodal (e.g. figures~\ref{S2}a and~\ref{S2}b) which suggests that the use of a metaparameter model is capturing the slight differences that can occur in the parameters between wells. There may be some edge effects for the distribution of $c_\omega$, with clustering around $0$ caused by a hard bound at $0$ to keep that parameter biologically feasible and as already mentioned, there is some tradeoff between this parameter and the background biomass which could cause the greater discrepancy observed in $\epsilon_w$ with background biomass than in $\epsilon_\tau$.

For the Richards model (figure~\ref{S3}), the large values of $\alpha_\tau$ and $\alpha_\omega$ and the small values of $\nu_\tau$ and $\nu_\omega$ suggest that both strains are near the Gompertz limit. This is particularly true of the tagged strain for which the Gompertz form gives a very good fit (table 2). The Richards model is poorly parametersied in this regime. Although we chose not to use a metaparameter form for $\nu_\tau$ and $\nu_\omega$ to reduce fit parameters, it is also expected to have some variation from well to well and this effect is seen in figure~\ref{S3}a and~\ref{S3}i, magnified by the poor parameterisation. The MCMC traces (not shown) indicate that all 5 MCMC chains flip between the two modes of this distribution. In the Gompertz form (figure~\ref{S2}a), this bimodal effect due to variation across wells is reduced by the better parameterisation and resolved because all parameters in this model are metaparameters. 

\section{Two-species parameter distributions}
\label{D}
We present the posterior parameter distributions from our two-species model fits in the cases where they converged. Prior distributions for all fits are discussed in section~\ref{priors}.

\subsection{Two-species hybrid model (equation~8)}
\begin{figure}
	\centering
		\begin{subfigure}[t]{0.3\textwidth}
		\centering
		\includegraphics[width=\linewidth]{Paper_Images/Fig_meta-norms/GR/GR_alpha_t.png}
		\caption{$\alpha^g_\tau$}
	\end{subfigure}~
		\begin{subfigure}[t]{0.3\textwidth}
		\centering
		\includegraphics[width=\linewidth]{Paper_Images/Fig_meta-norms/GR/GR_kappa_t.png}
		\caption{$\kappa_\tau$}
	\end{subfigure}~
	\begin{subfigure}[t]{0.3\textwidth}
		\centering
		\includegraphics[width=\linewidth]{Paper_Images/Fig_meta-norms/GR/GR_N0_t.png}
		\caption{$c_\tau$}
	\end{subfigure} \\
	\begin{subfigure}[t]{0.3\textwidth}
		\centering
		\includegraphics[width=\linewidth]{Paper_Images/Fig_meta-norms/GR/GR_alpha_u.png}
		\caption{$\alpha_\omega$}
	\end{subfigure}~
	\begin{subfigure}[t]{0.3\textwidth}
		\centering
		\includegraphics[width=\linewidth]{Paper_Images/Fig_meta-norms/GR/GR_kappa_u.png}
		\caption{$\kappa_\omega$}
	\end{subfigure}~
	\begin{subfigure}[t]{0.3\textwidth}
		\centering
		\includegraphics[width=\linewidth]{Paper_Images/Fig_meta-norms/GR/GR_N0_u.png}
		\caption{$c_\omega$ }
	\end{subfigure} \\
	\begin{subfigure}[t]{0.3\textwidth}
		\centering
		\includegraphics[width=\linewidth]{Paper_Images/Fig_meta-norms/GR/GR_nu_u.png}
		\caption{$\nu_\omega$ }
	\end{subfigure}~
	 \begin{subfigure}[t]{0.3\textwidth}
	 	\centering
	 	\includegraphics[width=\linewidth]{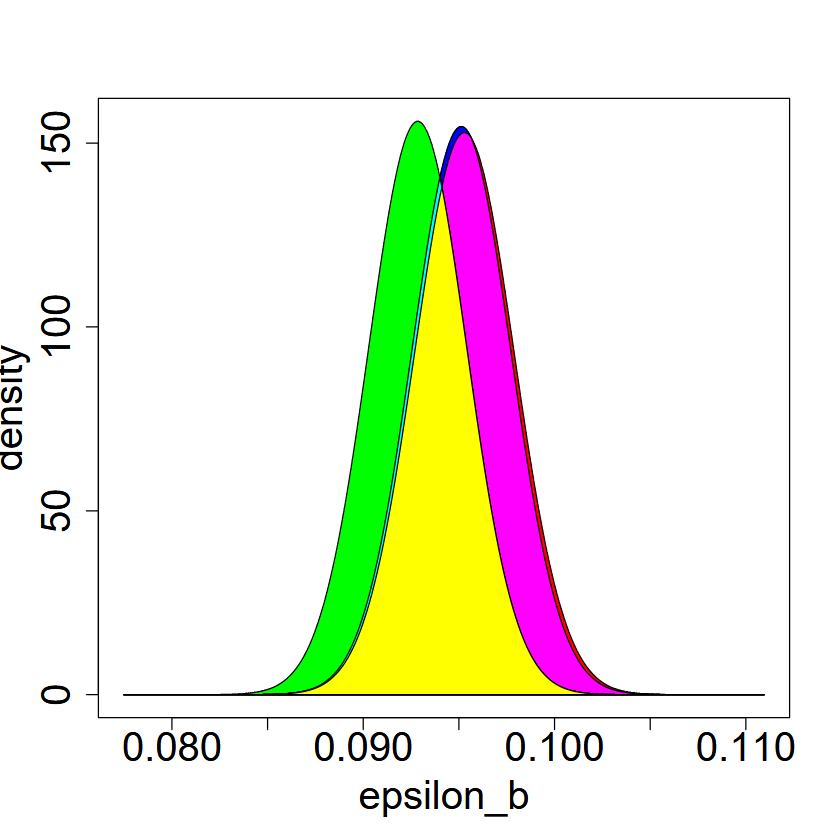}
	 	\caption{$\epsilon$}
	 \end{subfigure}
	\caption{Metaparameter posterior distributions $\left(\alpha^g_\tau,\kappa_\tau,c_\tau,\alpha_\omega,\kappa_\omega,c_\omega\right)$, and parameter posterior distribution $(\nu_\omega)$ comparing single-species tagged (green), and untagged (red), model fits to our two-species hybrid model (blue). Areas of intersection for two-species models are given by cyan (tagged), magenta (untagged), yellow (tagged and untagged). The very small orange area in h signifies  where the tagged and untagged distributions overlap but not the two-species distribution.}
	\label{fig:meta-pop-art-app-GR}
\end{figure}

For this model, all five MCMC chains converged and overlapped (figure~\ref{fig:Multi-Richards Traces}). Figure~\ref{fig:meta-pop-art-app-GR} shows the parameter overlaps with single species. This is the same as figure~3 but with the addition of the background biomass $\epsilon$. Similarly, table~\ref{hybrid parameter table} is the same as table~4 but with the additional parameters connected with fluorescence and background biomass. 


\begin{table}
\centering
\begin{tabular}{l|llll}
               & Untagged single          & Tagged single        & Two-species & Overlap (\%)\\ \hline
$\alpha^g_\tau$     &                          & 0.585 ($\pm 0.026$)  & 0.582 ($\pm 0.016$)    &  7.4  \\
$\kappa_\tau$     &                          & 0.995 ($\pm 0.024$)  & 0.958 ($\pm 0.026$)    &  13.7  \\
$c_\tau$      &                          & 0.001 ($\pm 0.0006$) & 0.0006 ($\pm 0.003$)   & 30.9  \\
$\alpha_\omega$     & 3.044 ($\pm 0.260$)      &                      & 2.88 ($\pm 0.541$)    &  56.9  \\
$\kappa_\omega$     & 1.079 ($\pm 0.026$)      &                      & 1.080 ($\pm 0.022$)   &  91.7   \\
$c_\omega$      & 0.0018 ($\pm 0.0014$)    &                      & 0.0032 ($\pm 0.0089$)  &  28.1  \\
$\nu_\omega$        & 0.243 ($\pm 0.019$)      &                      & 0.221 ($\pm 0.014$)    &   48.7     \\
$\epsilon$   & 0.095 ($\pm 0.005$)      & 0.093 ($\pm 0.005$)  & 0.095 ($\pm 0.005$)    &  63.7*\\
$\delta$   &                          &                      & 308.2 ($\pm 5.92$)     & n/a\\
$\beta_{\omega\tau}$   &                          &                      & 0.997 ($\pm 0.008$)    &  n/a  \\
$\beta_{\tau\omega}$   &                          &                      & 0.987 ($\pm 0.017$)    &  n/a\\
$\rho_\omega$       &                          &                      & 195.68 ($\pm 2.189$)   &   n/a\\
$\sigma$   & 0.00698 ($\pm 0.000590$)      & 0.00680 ($\pm 0.000597$)  & 0.00572 ($\pm 0.000204$)    &  n/a
\end{tabular}
\caption{Comparison of the mean($\pm2$s.d.) of the single fit parameters and the two species parameters from our hybrid Richards/Gompertz model (equation~8). For hierarchical parameters, the standard deviation is the mean of the standard deviation parameter across all chains. * overlap refers to the overlap of all three fits.}
\label{hybrid parameter table}
\end{table}
\FloatBarrier
\subsection{Lotka-Volterra Model}

From figure~\ref{fig:Multi-LV Traces}, we see that the Lotka-Volterra model did not fully converge with all five chains. This may suggest that Lotka-Volterra is not a sufficiently accurate representation of the data and/or that the priors on the background biomass made consistently finding the true minimum difficult. We instead use the two chains most similar to our single-species results for our analysis. 


\begin{figure}
	\centering
	\begin{subfigure}[t]{0.3\textwidth}
		\centering
		\includegraphics[width=\linewidth]{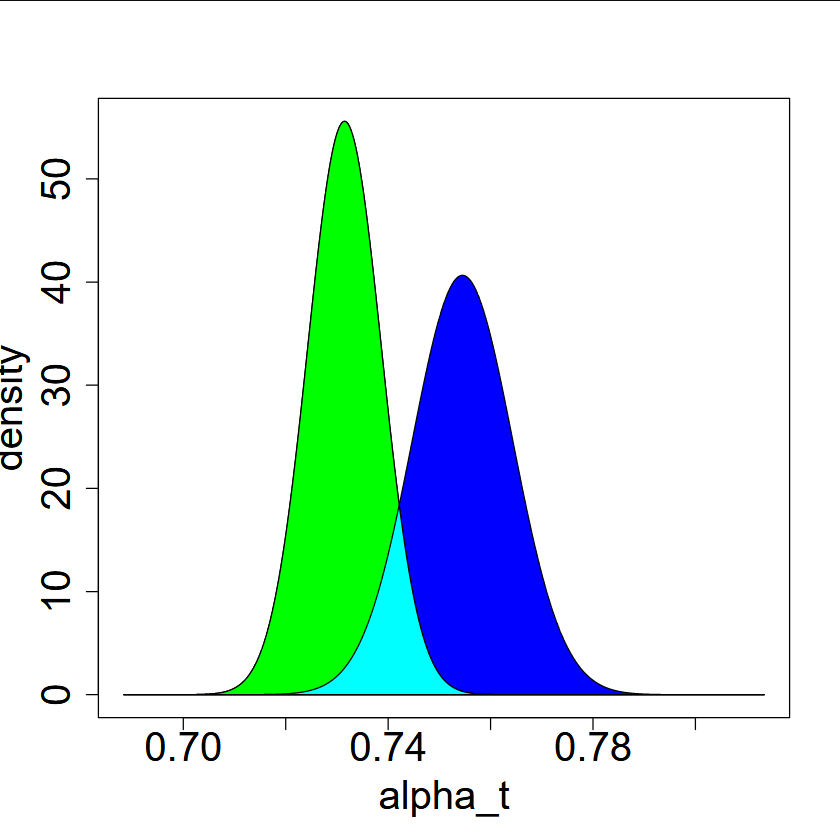}
		\caption{$\alpha_\tau$}
	\end{subfigure}~
		\begin{subfigure}[t]{0.3\textwidth}
		\centering
		\includegraphics[width=\linewidth]{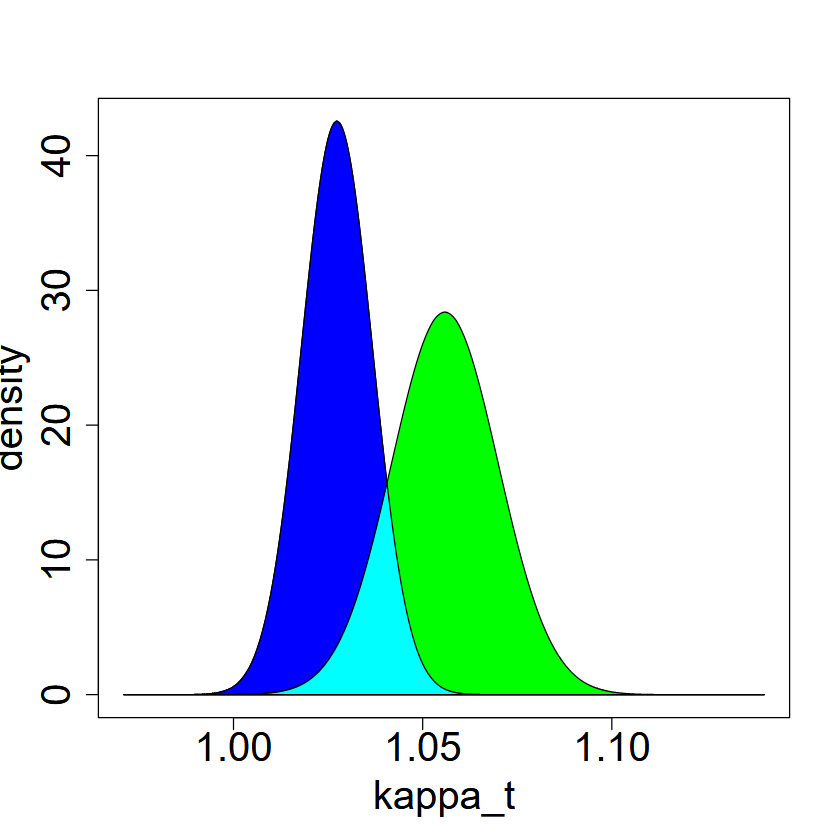}
		\caption{$\kappa_\tau$}
	\end{subfigure}~
	\begin{subfigure}[t]{0.3\textwidth}
		\centering
		\includegraphics[width=\linewidth]{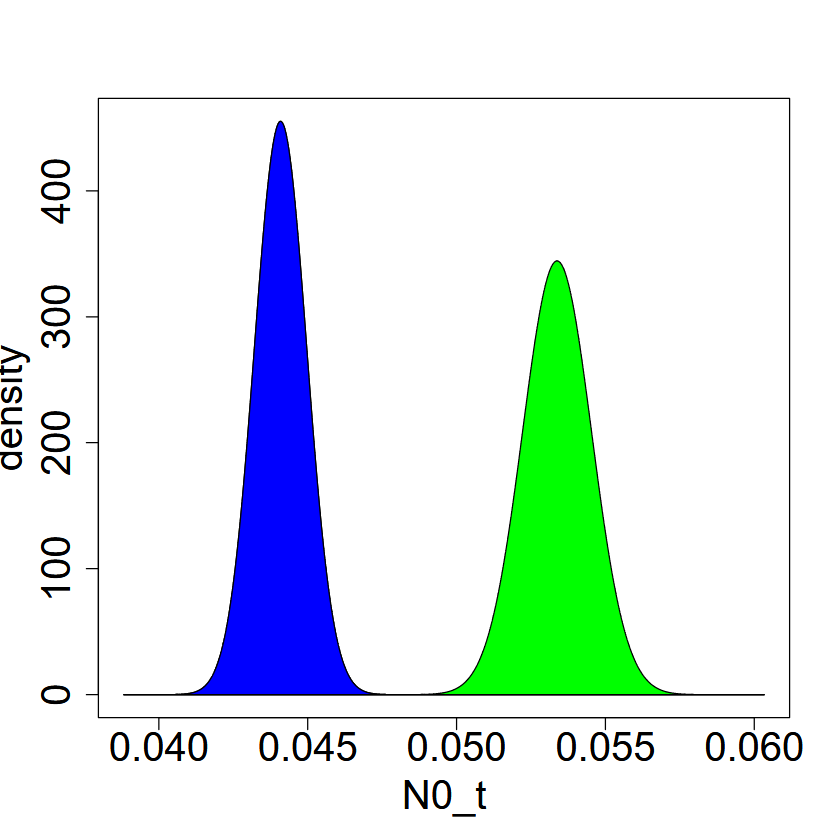}
		\caption{$c_\tau$}
	\end{subfigure} \\
	\begin{subfigure}[t]{0.3\textwidth}
		\centering
		\includegraphics[width=\linewidth]{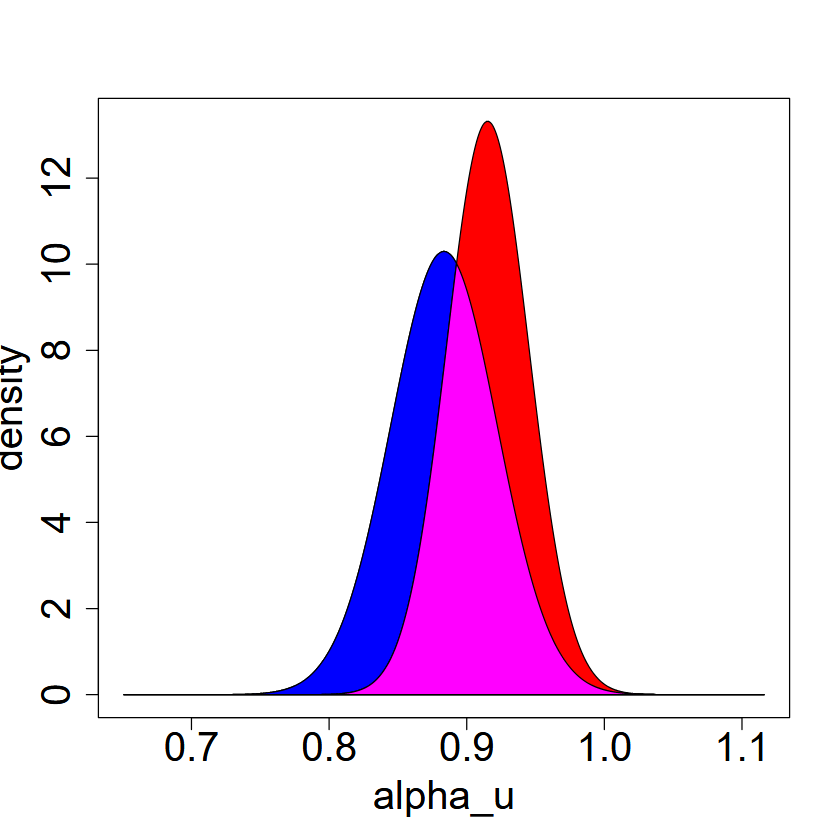}
		\caption{$\alpha_\omega$}
	\end{subfigure}~
	\begin{subfigure}[t]{0.3\textwidth}
		\centering
		\includegraphics[width=\linewidth]{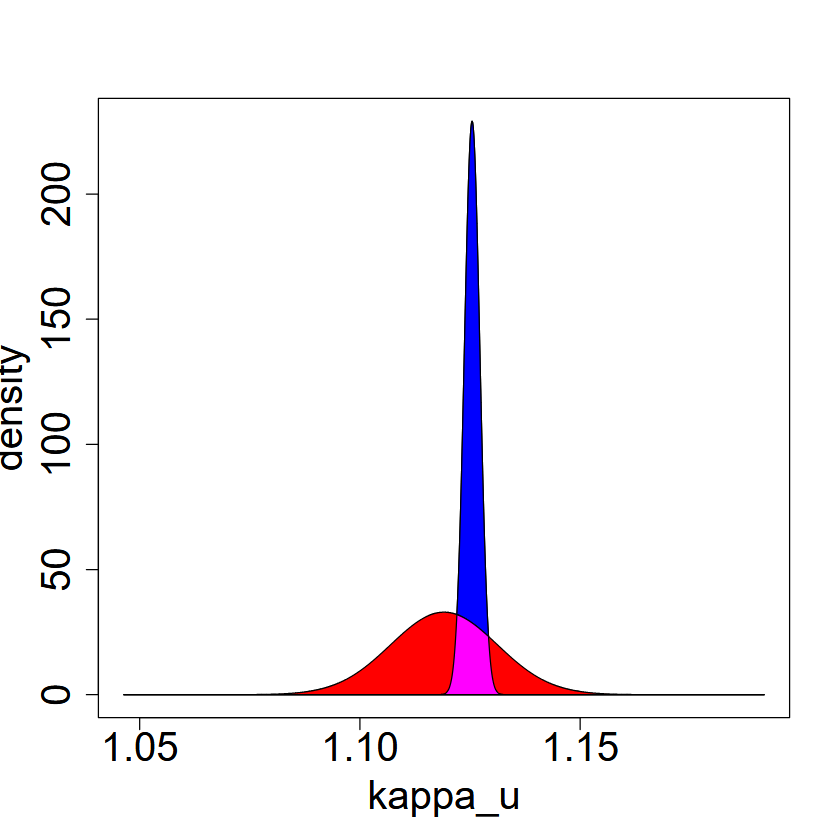}
		\caption{$\kappa_\omega$}
	\end{subfigure}~
	\begin{subfigure}[t]{0.3\textwidth}
		\centering
		\includegraphics[width=\linewidth]{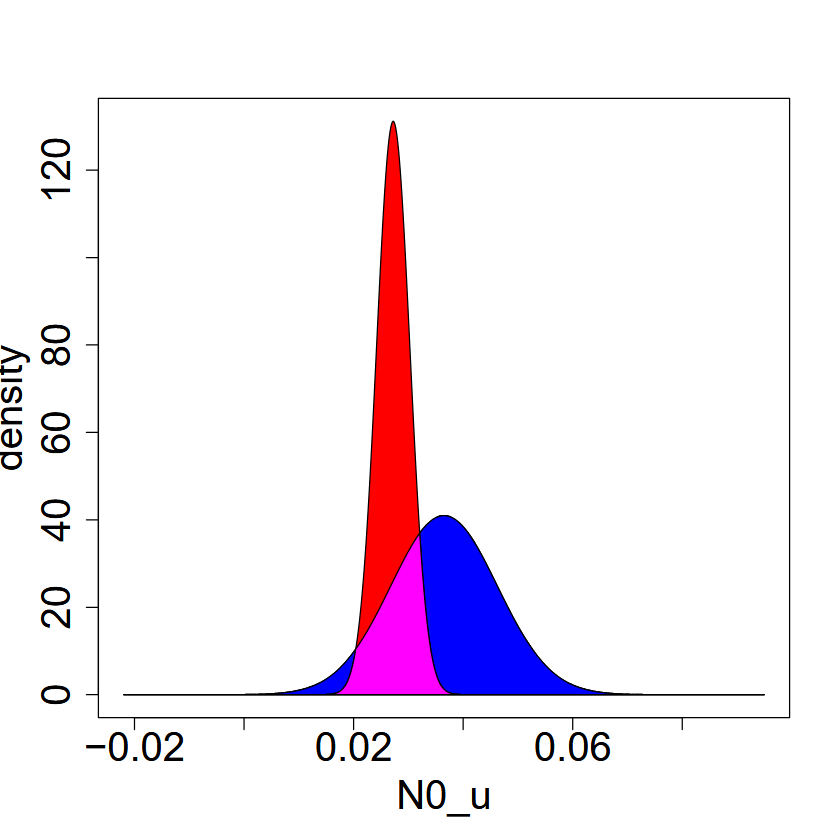}
		\caption{$c_\omega$ }
	\end{subfigure} \\
	 \begin{subfigure}[t]{0.3\textwidth}
	 	\centering
	 	\includegraphics[width=\linewidth]{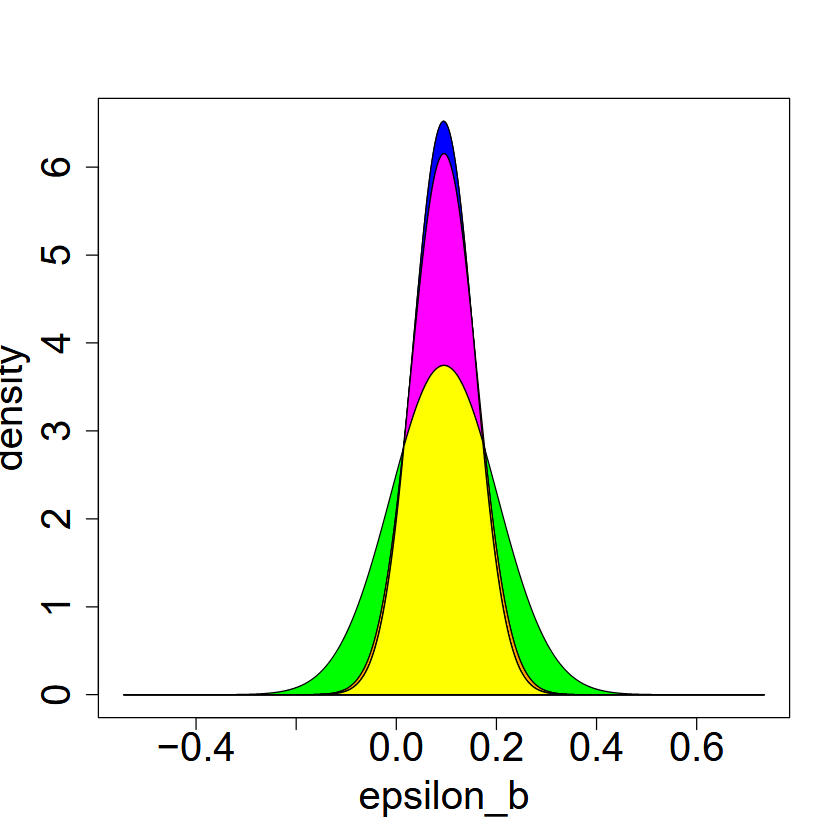}
	 	\caption{$\epsilon$}
	 \end{subfigure}
	\caption{Metaparameter posterior distributions $\left(\alpha_\tau,\kappa_\tau,c_\tau,\alpha_\omega,\kappa_\omega,c_\omega\right)$, and parameter posterior distribution $(\nu_\omega)$ comparing single-species tagged (green), and untagged (red), model fits to the Lotka-Volterra model  (blue). Areas of intersection for two-species models are given by cyan (tagged), magenta (untagged), yellow (tagged and untagged). The very small orange area in h signifies  where the tagged and untagged distributions overlap but not the two-species distribution.}
	\label{fig:meta-pop-art-app-LV}
\end{figure}
\begin{table}
\centering
\begin{tabular}{l|llll}
             & Untagged single         & Tagged single           & Two-species & Overlap (\%)\\ \hline
$\alpha_\tau$ &                         & 0.731 ($\pm 0.0144 $)   & 0.755 ($\pm 0.0196 $)    &17.2\\
$\kappa_\tau$ &                         & 1.06 ($\pm 0.0281 $)    & 1.03 ($\pm 0.0188 $)     &21.7\\
$c_\tau$    &                         & 0.0534 ($\pm 0.00232 $) & 0.0441 ($\pm 0.00175 $)  &0.0\\
$\alpha_\omega$ & 0.915 ($\pm 0.0599 $)   &                         & 0.883 ($\pm 0.0775 $)    &63.2\\
$\kappa_\omega$ & 1.12 ($\pm 0.0242 $)    &                         & 1.13 ($\pm 0.00348 $)    &24.2\\
$c_\omega$    & 0.0272 ($\pm 0.00608 $) &                         & 0.0365 ($\pm 0.0195 $)   &34.3\\
$\epsilon$ & 0.0952 ($\pm 0.13 $)    & 0.0953 ($\pm 0.213 $)   & 0.0944 ($\pm 0.122 $)    &73.8*\\
$\delta$ &                         &                         & 268 ($\pm 0.0334 $)      &n/a\\
$\beta_{\omega\tau}$ &                         &                         & 1.02 ($\pm 0.037 $)      &n/a\\
$\beta_{\tau\omega}$ &                         &                         & 1.04 ($\pm 0.0179 $)     &n/a\\
$\rho_\omega$     &                         &                         & 223 ($\pm 3.30 $)     &n/a\\
$\sigma$   & 0.0124 ($\pm 0.00109$)      & 0.0136 ($\pm 0.00116$)  & 0.0100 ($\pm 0.000345$)    &  n/a
\end{tabular}
\caption{Comparison of the mean($\pm2$s.d.) of the single fit parameters of the logistic model and the two species parameters from the Lotka-Volterra model. For hierarchical parameters, the standard deviation is the mean of the standard deviation parameter across all chains. * overlap refers to the overlap of all three fits.}
\label{LV Compar}
\end{table}
\FloatBarrier

\subsection{Ram \textit{et al.} model}
The Ram model mostly converged to a single distribution (figure~\ref{fig:Ram Traces}). However, one chain was unable to escape the fitness well in which it was initialised, and a second chain despite initially converging, seems to have gotten stuck at about 6500. As such, we disregard these chains (chains 4 and 5), and calculate results from the other chains instead. 


It is worth noting the large uncertainties on $\kappa$-parameters for the Ram \textit{et al.} model as compared to single species. In reality, the MCMC in all chains, including those we rejected, fit unique $\kappa$ values to each initial condition. Thus, we perhaps do not have a single fit to the Ram \textit{et al.} model but three. However, As this is the best result we have been able to achieve with this model, and it has converged to the target distribution, we still present the results for it. 

\begin{figure}
	\centering
	\begin{subfigure}[t]{0.3\textwidth}
		\centering
		\includegraphics[width=\linewidth]{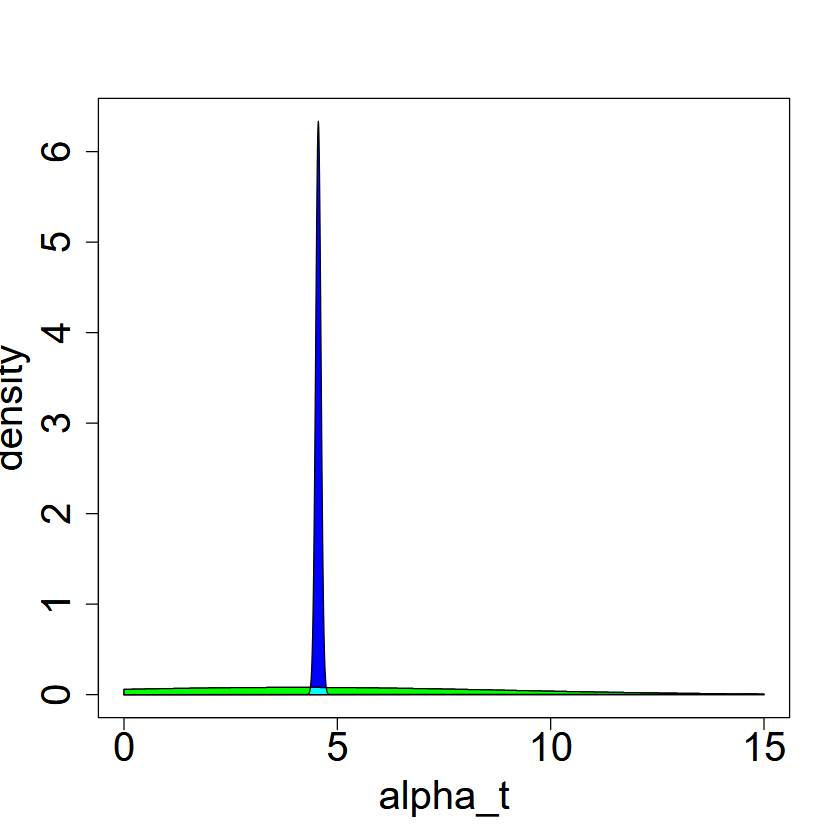}
		\caption{$\alpha_\tau$}
	\end{subfigure}~
		\begin{subfigure}[t]{0.3\textwidth}
		\centering
		\includegraphics[width=\linewidth]{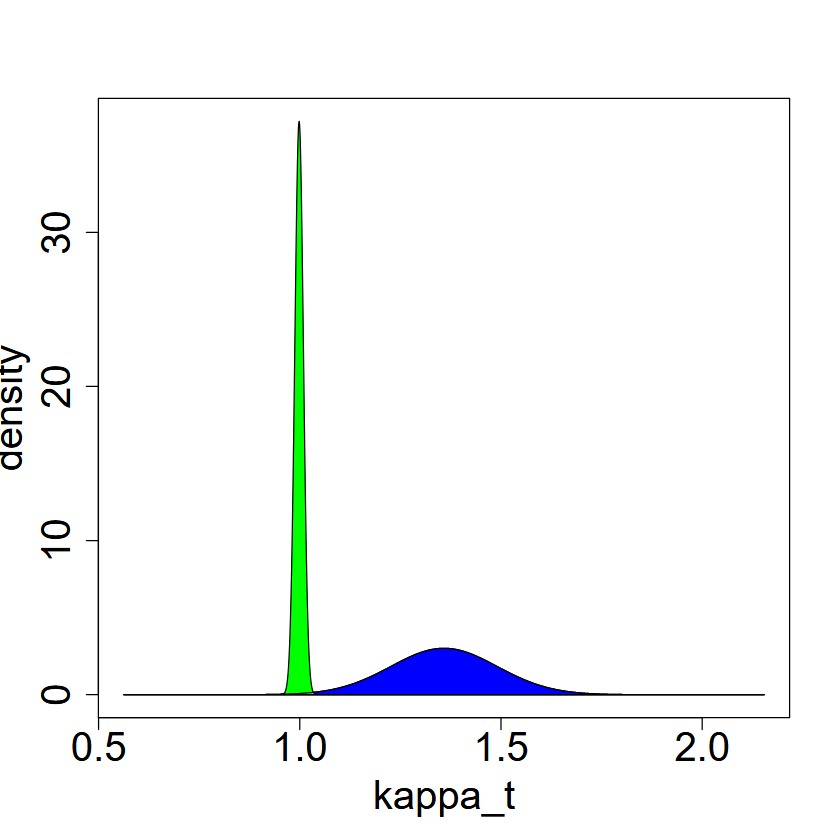}
		\caption{$\kappa_\tau$}
	\end{subfigure}~
	\begin{subfigure}[t]{0.3\textwidth}
		\centering
		\includegraphics[width=\linewidth]{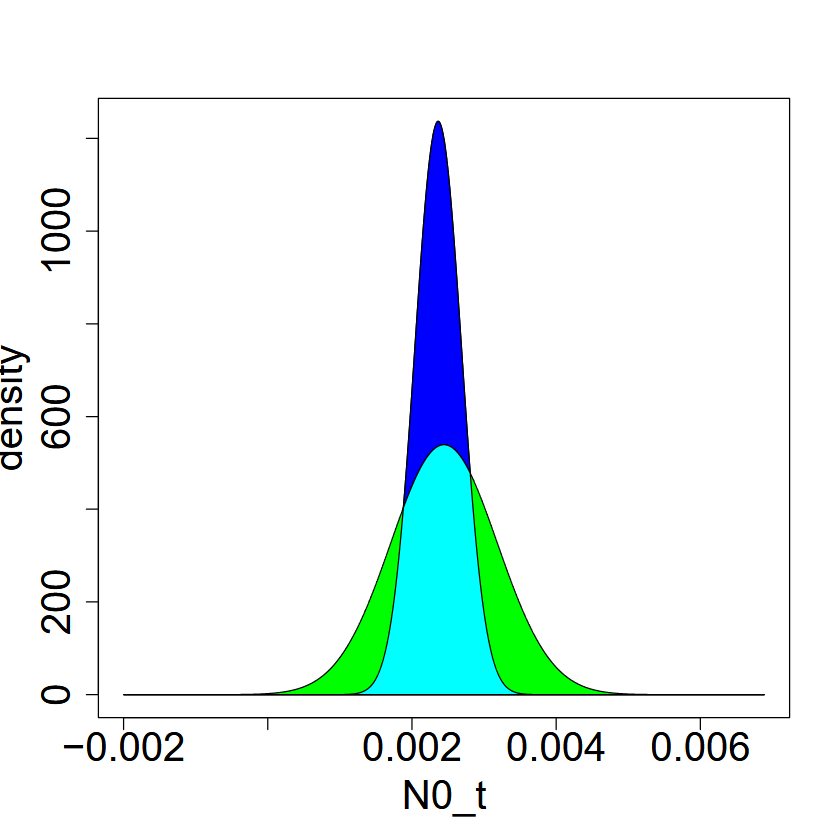}
		\caption{$c_\tau$}
	\end{subfigure} \\
	\begin{subfigure}[t]{0.3\textwidth}
		\centering
		\includegraphics[width=\linewidth]{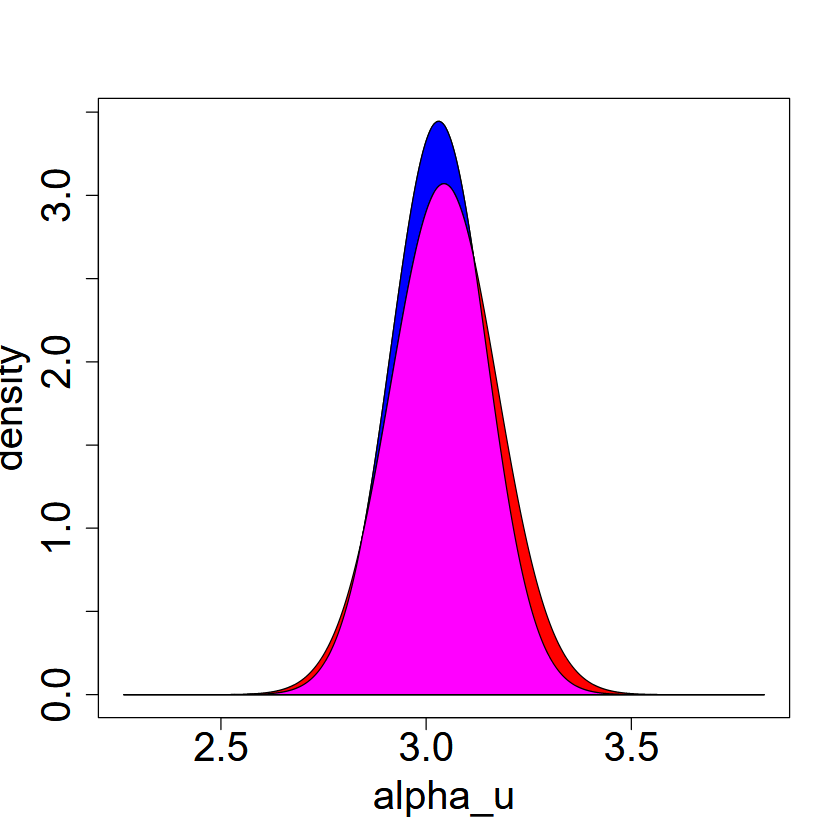}
		\caption{$\alpha_\omega$}
	\end{subfigure}~
	\begin{subfigure}[t]{0.3\textwidth}
		\centering
		\includegraphics[width=\linewidth]{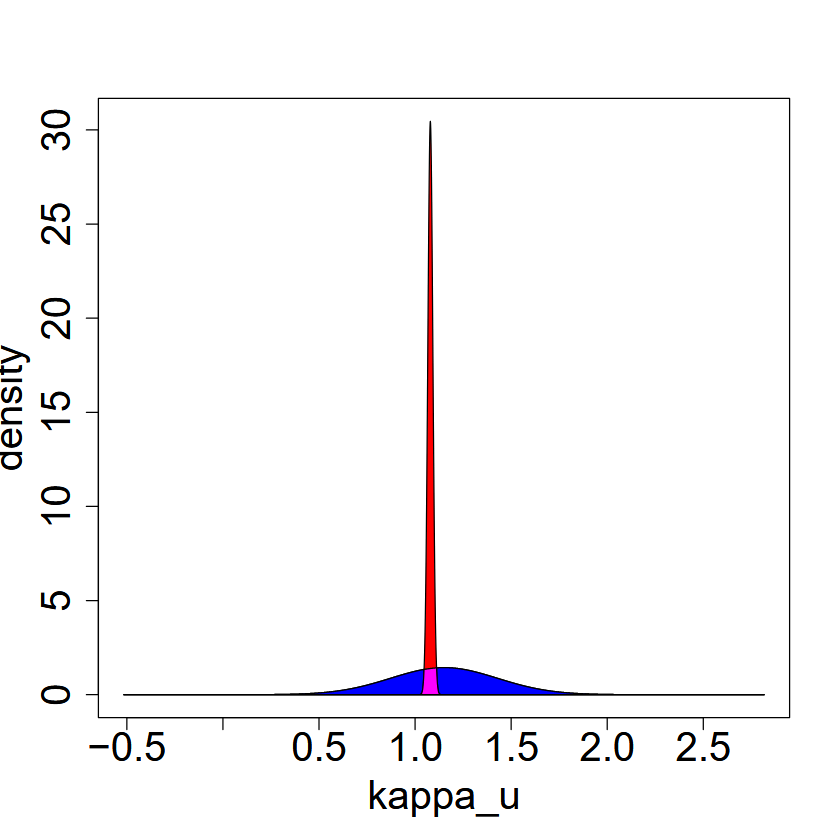}
		\caption{$\kappa_\omega$}
	\end{subfigure}~
	\begin{subfigure}[t]{0.3\textwidth}
		\centering
		\includegraphics[width=\linewidth]{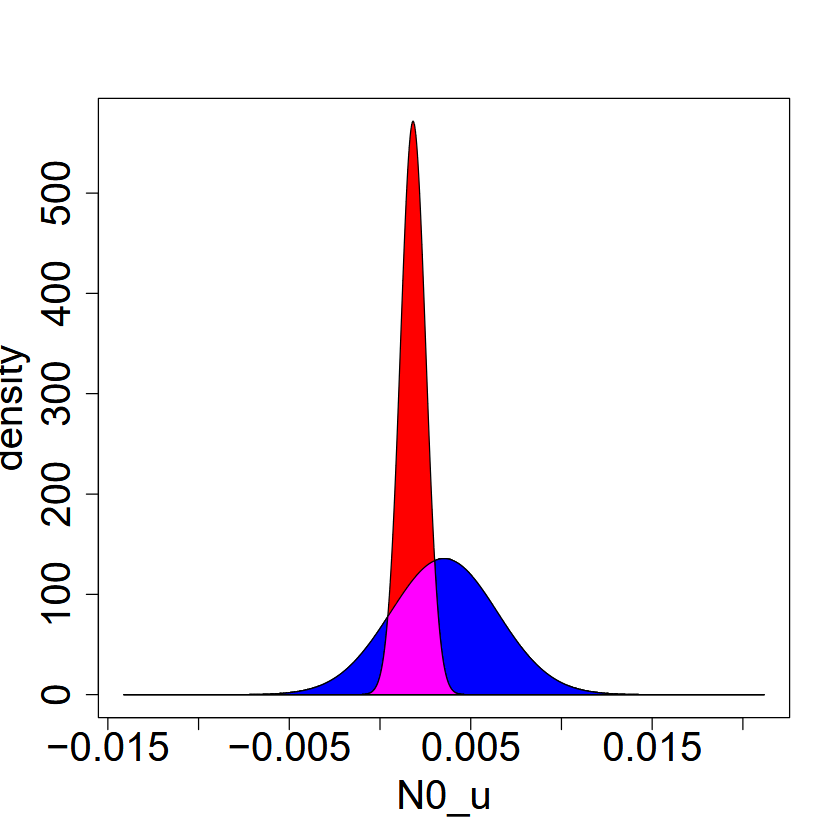}
		\caption{$c_\omega$ }
	\end{subfigure} \\
	\begin{subfigure}[t]{0.3\textwidth}
		\centering
		\includegraphics[width=\linewidth]{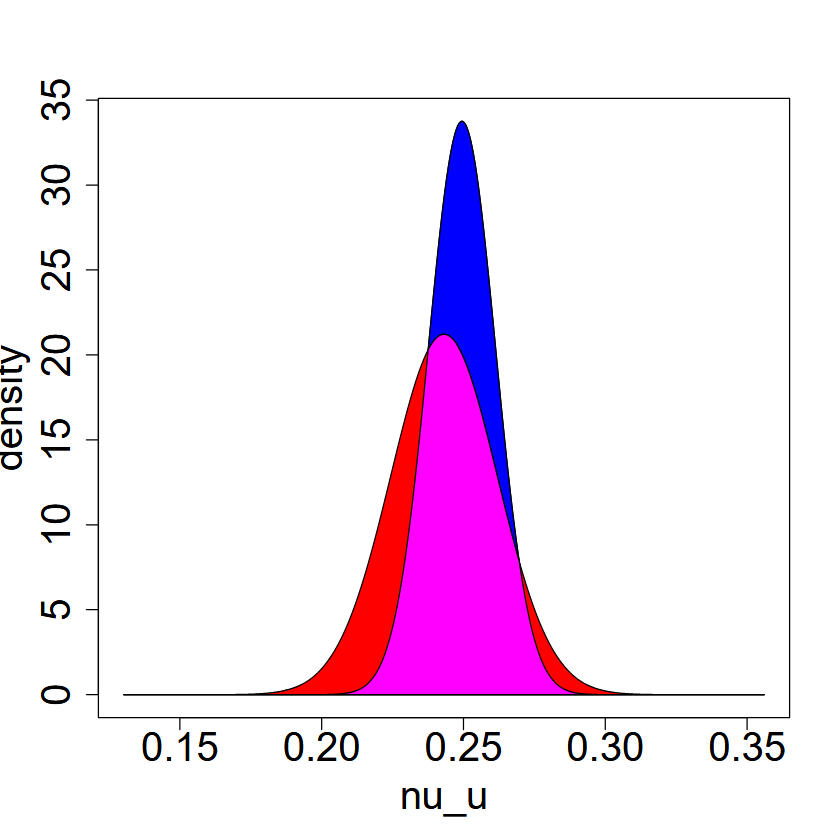}
		\caption{$\nu_\omega$ }
	\end{subfigure}~
    	\begin{subfigure}[t]{0.3\textwidth}
		\centering
		\includegraphics[width=\linewidth]{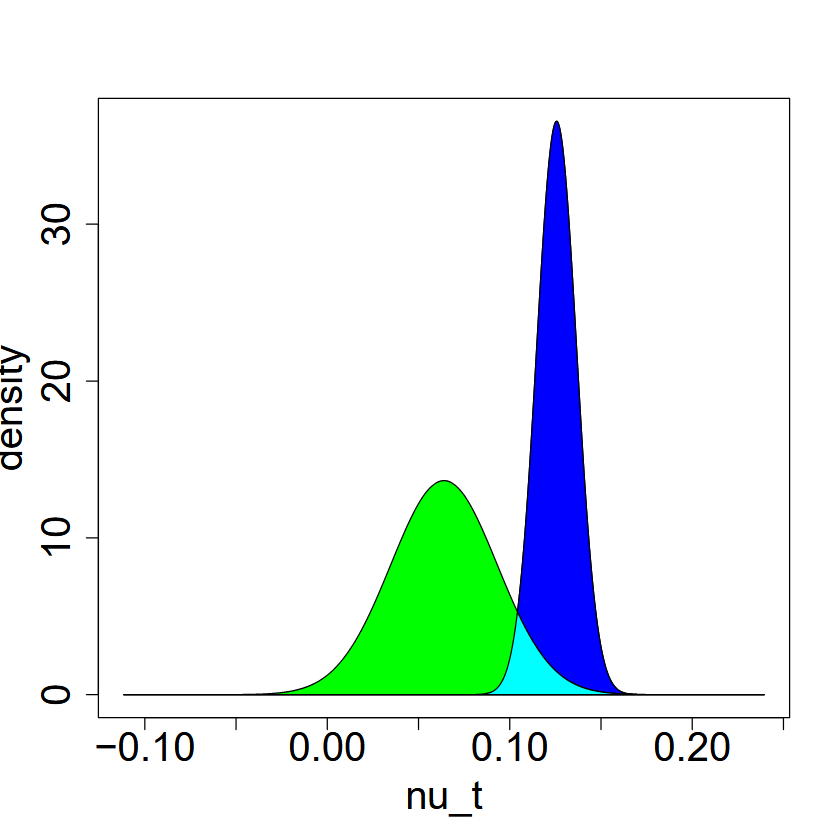}
		\caption{$\nu_\tau$ }
	\end{subfigure}~
	 \begin{subfigure}[t]{0.3\textwidth}
	 	\centering
	 	\includegraphics[width=\linewidth]{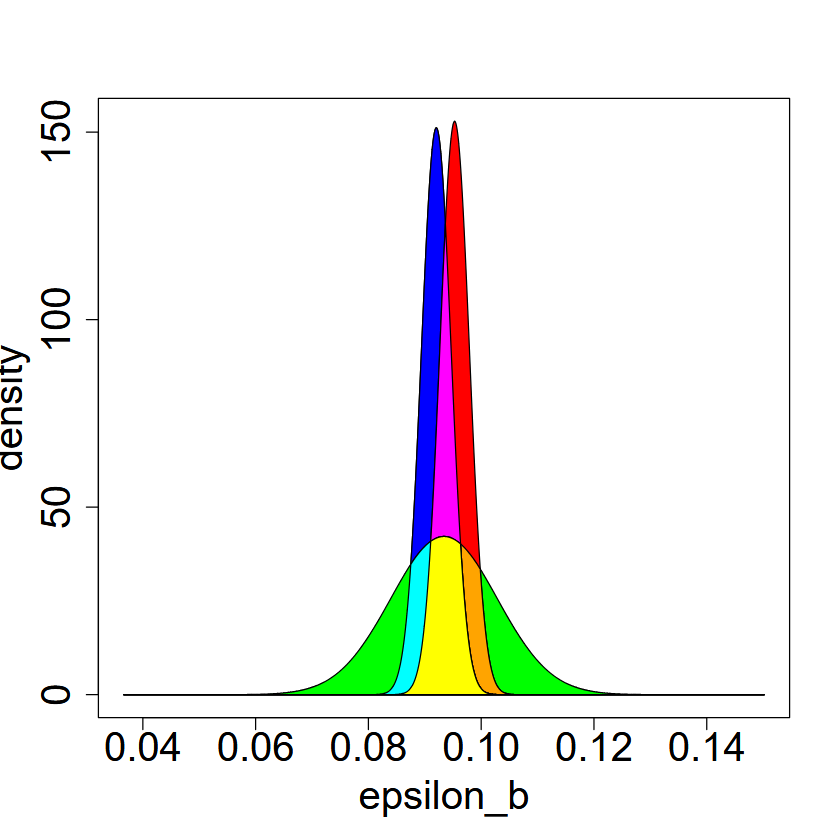}
	 	\caption{$\epsilon$}
	 \end{subfigure}
	\caption{Meta-parameter posterior distributions $\left(\alpha_\tau,\kappa_\tau,c_\tau,\alpha_\omega,\kappa_\omega,c_\omega\right)$, and parameter posterior distribution $(\nu_\omega)$ comparing single-species tagged (green), and untagged (red), model fits to the Ram \textit{et al.} model (blue). Areas of intersection for two-species models are given by cyan (tagged), magenta (untagged), yellow (tagged and untagged). Orange signifies areas where the tagged and untagged distributions overlap without the two-species distribution.}
	\label{fig:meta-pop-art-app-Ram}
\end{figure}
\begin{table}
\centering
\begin{tabular}{l|llll}
             & Untagged single          & Tagged single             & Two-species & Overlap (\%) \\\hline
$\alpha_\tau$ &                          & 3.97 ($\pm 9.98 $)        & 4.55 ($\pm 0.126 $)       & 3.3\\
$\kappa_\tau$ &                          & 0.998 ($\pm 0.0214 $)     & 1.36 ($\pm 0.265 $)       & 0.6\\
$c_\tau$    &                          & 0.00244 ($\pm 0.00148 $)  & 0.00236 ($\pm 0.000645 $)   &61.7\\
$\nu_\tau$    &                          & 0.064 ($\pm 0.0585 $)     & 0.126 ($\pm 0.0218 $)      &10.9\\
$\alpha_{\omega}$ & 3.04 ($\pm 0.26 $)       &                           & 3.03 ($\pm 0.232 $)       &93.3\\
$\kappa_{\omega}$ & 1.08 ($\pm 0.0262 $)     &                           & 1.15 ($\pm 0.555 $)       &10.3\\
$c_\omega$    & 0.00182 ($\pm 0.0014 $)  &                           & 0.00353 ($\pm 0.00588 $)  &35.2\\
$\nu_\omega$    & 0.243 ($\pm 0.0376 $)    &                           & 0.249 ($\pm 0.0236 $)      &73.8\\
$\epsilon$ & 0.0953 ($\pm 0.00522 $)  & 0.0934 ($\pm 0.0189 $)    & 0.0920 ($\pm 0.00528 $)   &32.4*\\
$\delta$ &                          &                           & 306 ($\pm 2.72 $)         &n/a\\
$\beta_{\omega\tau}$ &                          &                           & 0.115 ($\pm 0.0383 $)     &n/a\\
$\beta_{\tau\omega}$ &                          &                           & 0.358 ($\pm 0.0428 $)     &n/a\\
$\rho_\omega$     &                          &                           & 197 ($\pm 4.07 $)         &n/a\\
$\sigma$   & 0.00698 ($\pm 0.000590$)      & 0.00716 ($\pm 0.000767$)  & 0.00579 ($\pm 0.000206$)    &  n/a\\
\end{tabular}
\caption{Comparison of the mean($\pm2$s.d.) of the single fit parameters of the Richards model and the two species parameters from the model by Ram~\textit{et al.}. For hierarchical parameters, the standard deviation is the mean of the standard deviation parameter across all chains. * overlap refers to the overlap of all three fits.}
\label{Ram Compar}
\end{table}
\FloatBarrier
\subsection{Gilpin-Ayala model}

The Gilpin-Ayala model failed to achieve a stable converged fit to data within a reasonable parameter range. Figure~\ref{fig:Ayala Traces}(j) shows the hyper-parameter mean of $\epsilon_b$ interacting with the bound we placed on it at $0.088$. We have performed model fits without this bound in place, but found that the Gilpin-Ayala model would often reduce $\epsilon_b$ to near $0$, as well as giving posterior distributions of $\beta$-values which were near $0$ too, and ultimately not converging to a single distribution. 
Since we have not been able to obtain any convergence for the Gilpin-Ayala model in the region near to the parameterisation of single-species fits, we do not report any results here for this model.

\section{Two-species model fits and predictions}
\begin{figure}
    \centering
    \begin{subfigure}[t]{0.35\textwidth}
        \centering
        \includegraphics[width=\linewidth]{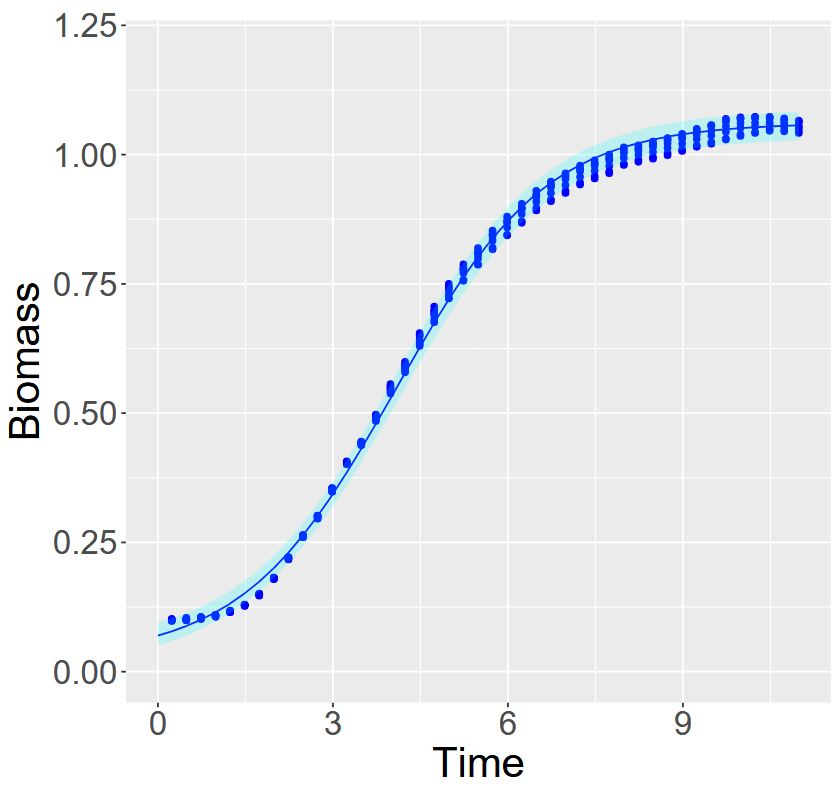}
        \caption{Biomass 90:10}
    \end{subfigure}
    ~
    \begin{subfigure}[t]{0.35\textwidth}
        \centering
        \includegraphics[width=\linewidth]{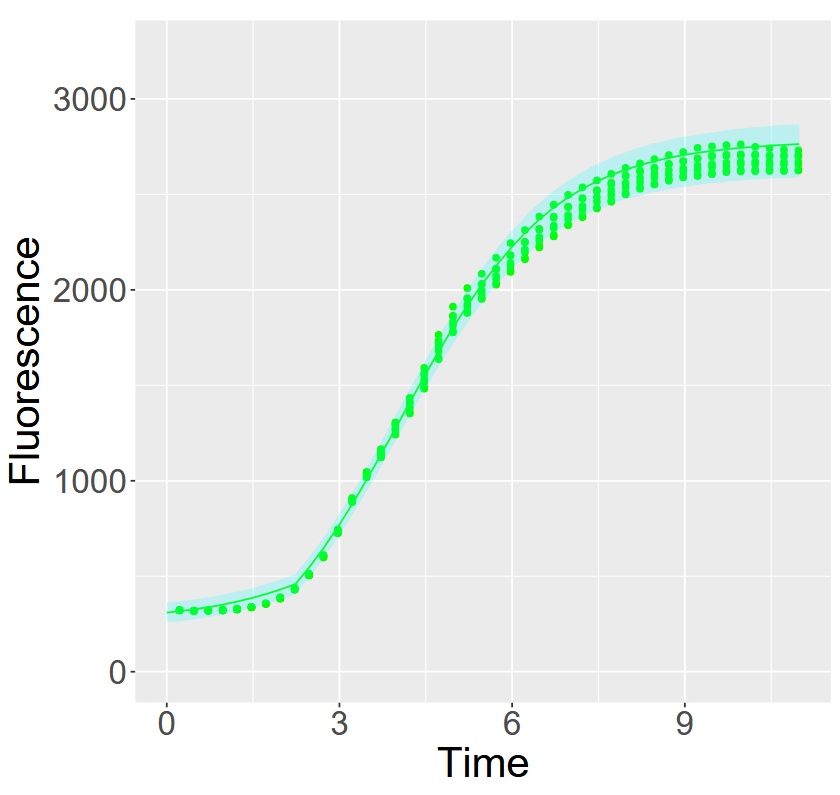}
        \caption{Fluorescence 90:10}
    \end{subfigure}
    \\
    \begin{subfigure}[t]{0.35\textwidth}
        \centering
        \includegraphics[width=\linewidth]{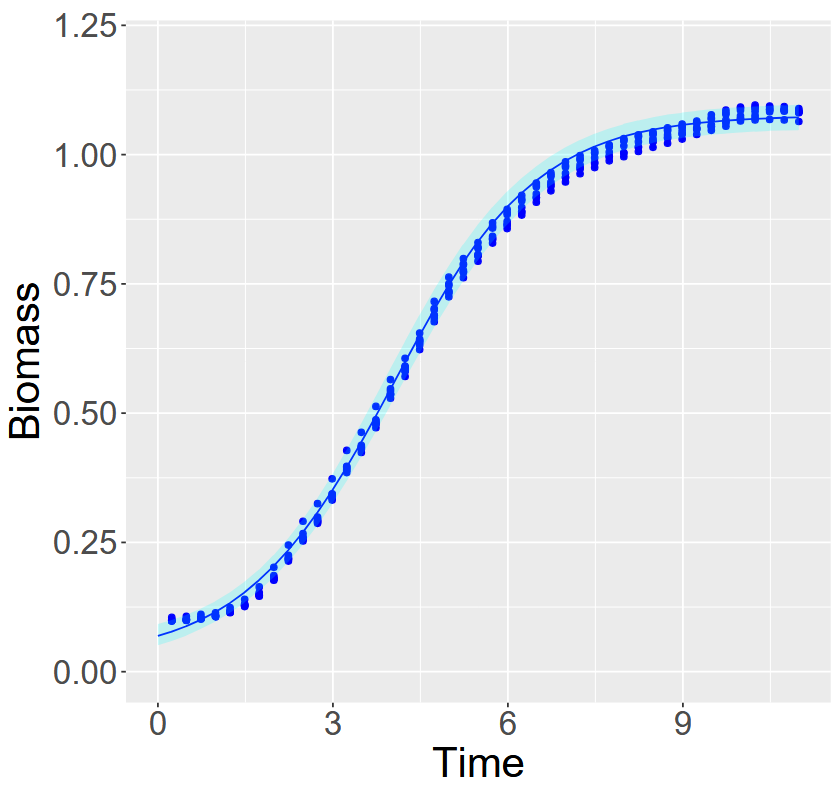}
        \caption{Biomass 70:30}
    \end{subfigure}
    ~
    \begin{subfigure}[t]{0.35\textwidth}
        \centering
        \includegraphics[width=\linewidth]{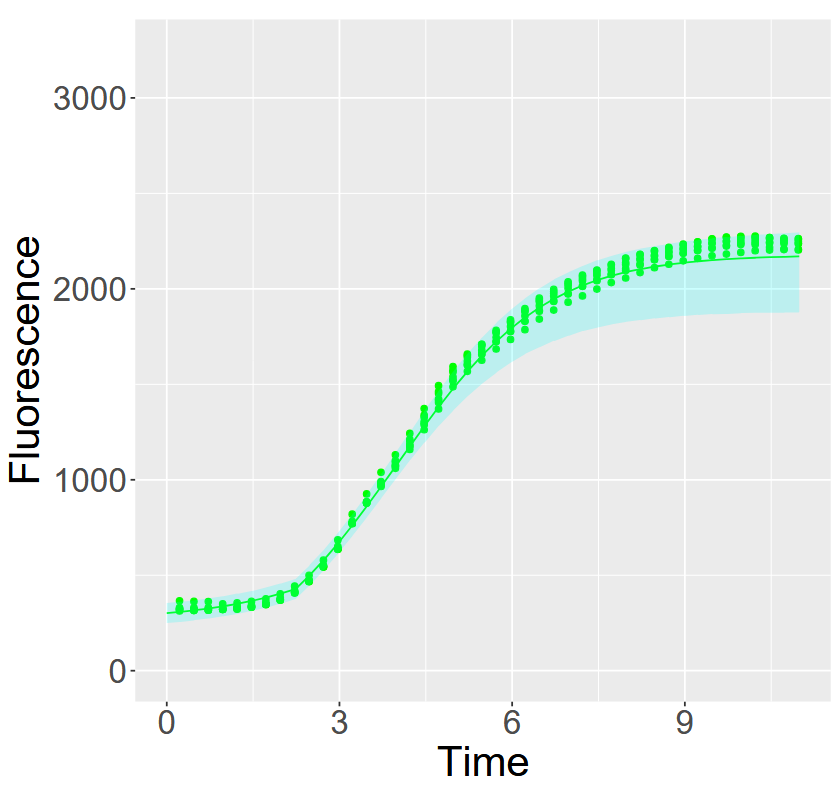}
        \caption{Fluorescence 70:30}
    \end{subfigure}
    \\
    \begin{subfigure}[t]{0.35\textwidth}
        \centering
        \includegraphics[width=\linewidth]{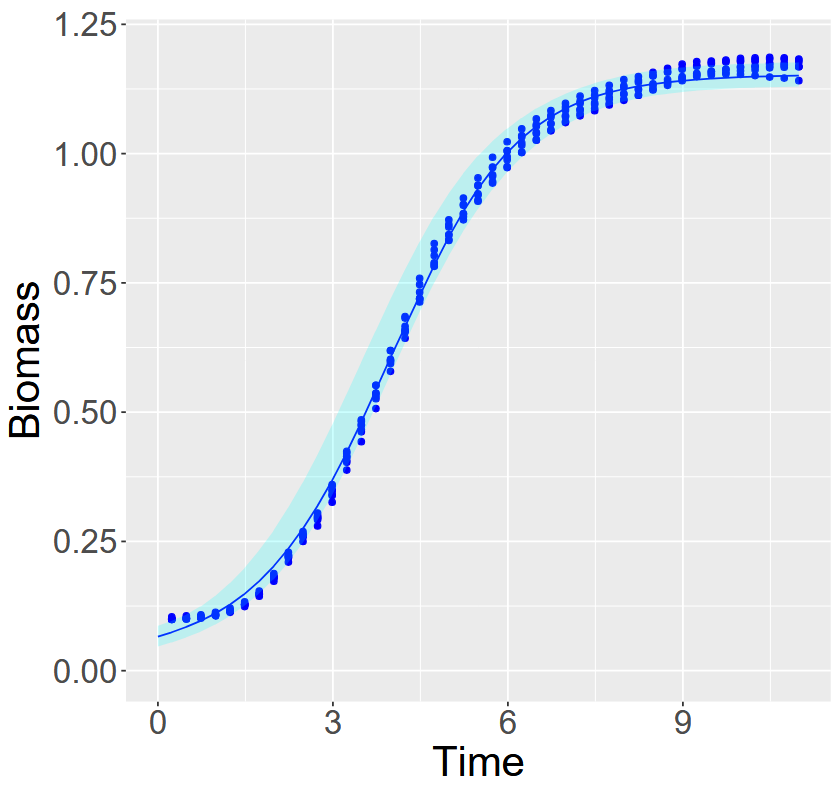}
        \caption{Biomass 0:100}
    \end{subfigure}
    ~
        \begin{subfigure}[t]{0.35\textwidth}
        \centering
        \includegraphics[width=\linewidth]{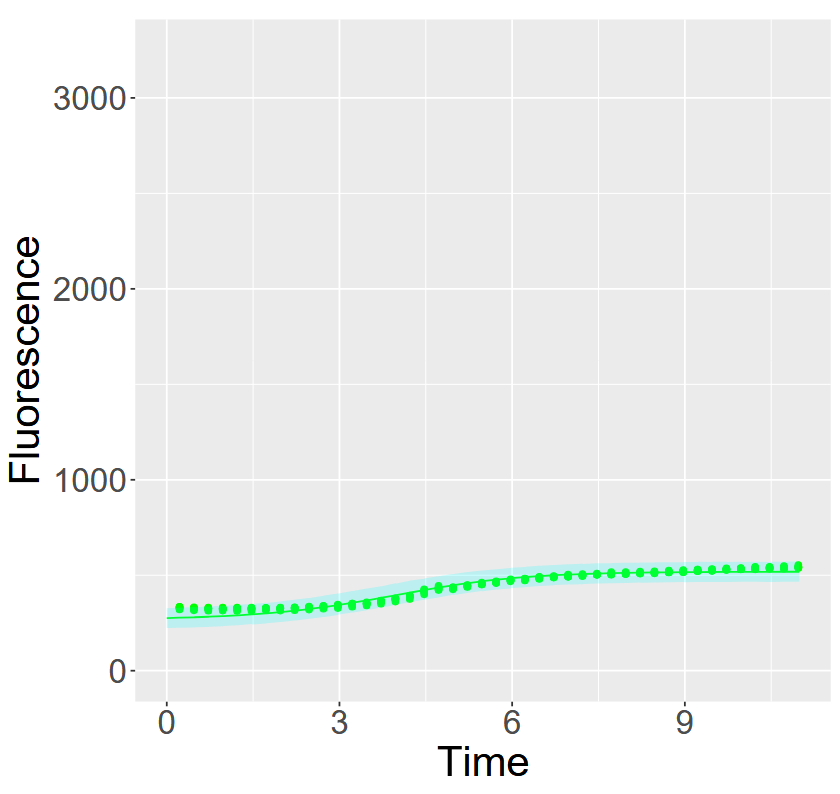}
        \caption{Fluorescence 0:100}
    \end{subfigure}
    \caption{Simultaneous fit of the two-strain Lotka-Volterra model (equation~3)  to growth curves for three different initial conditions. The measured data (dots) is shown for biomass (a,c,e) and fluorescence (b,d,f) for seven replicates. Fits are shown for initial tagged:untagged populations in the ratios 90:10 (a,b), 70:30 (c,d), and 0:100 (e,f). The median and 95\% credible interval are shown (see methods).}
    \label{LV fit}
\end{figure}

\begin{figure}
    \centering
        \begin{subfigure}[t]{0.35\textwidth}
        \centering
        \includegraphics[width=\linewidth]{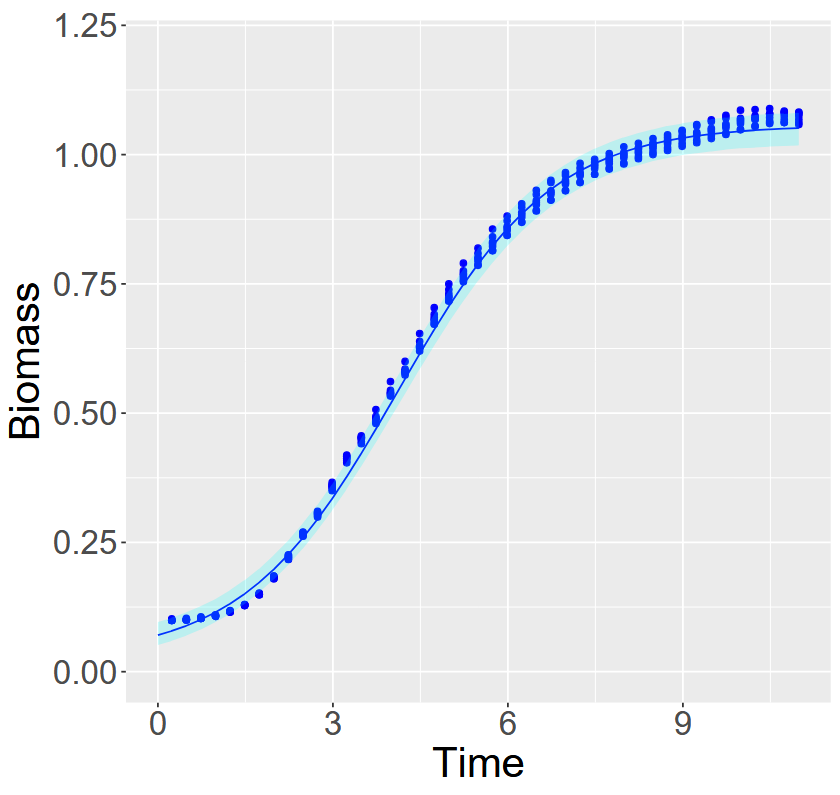}
        \caption{Biomass prediction 100:0}
    \end{subfigure}
    ~
    \begin{subfigure}[t]{0.35\textwidth}
        \centering
        \includegraphics[width=\linewidth]{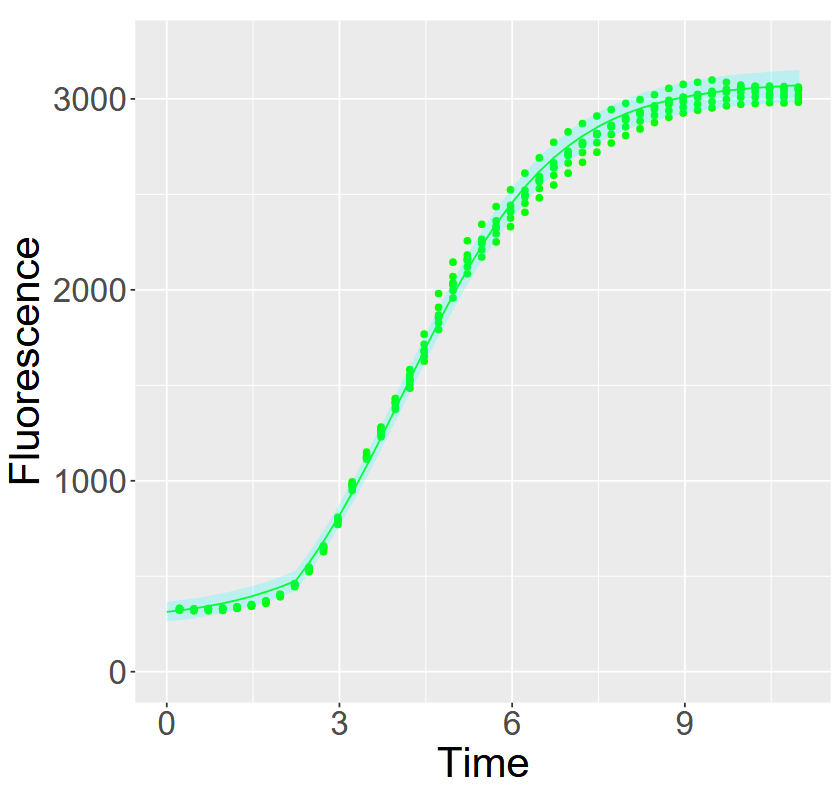}
        \caption{Fluorescence prediction 100:0}
    \end{subfigure}    
    \\
    \begin{subfigure}[t]{0.35\textwidth}
        \centering
        \includegraphics[width=\linewidth]{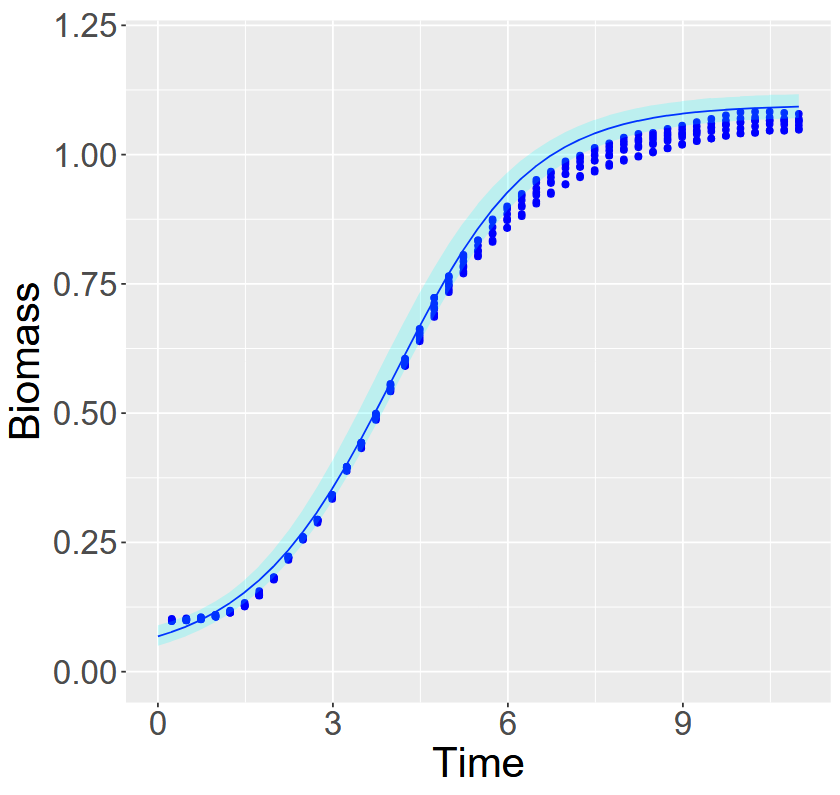}
        \caption{Biomass prediction 50:50}
    \end{subfigure}
    ~
    \begin{subfigure}[t]{0.35\textwidth}
        \centering
        \includegraphics[width=\linewidth]{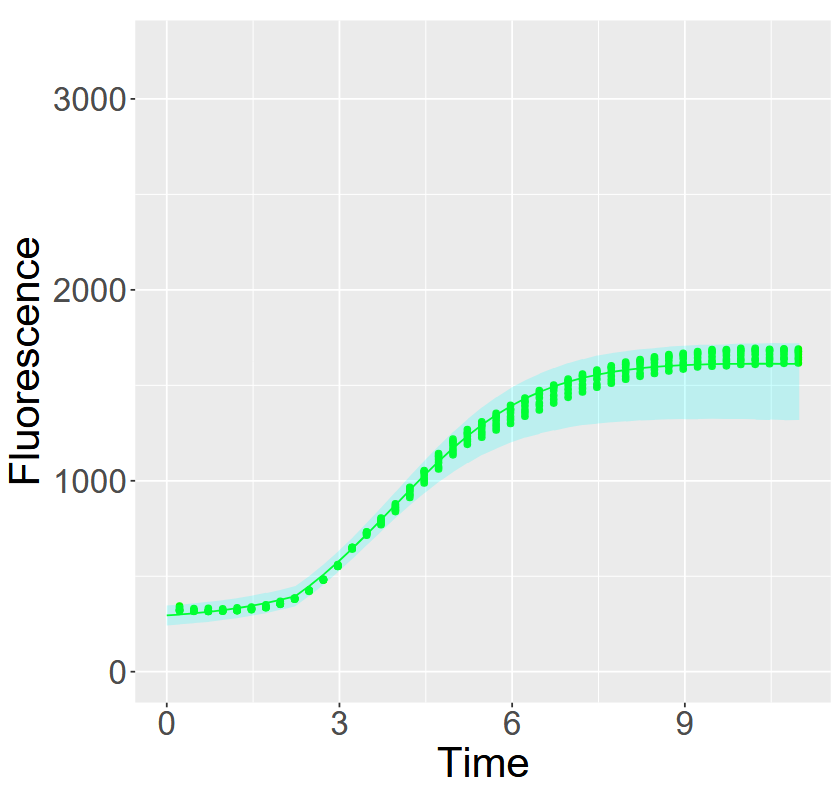}
        \caption{Fluorescence prediction 50:50}
    \end{subfigure}
    \\
    \begin{subfigure}[t]{0.35\textwidth}
        \centering
        \includegraphics[width=\linewidth]{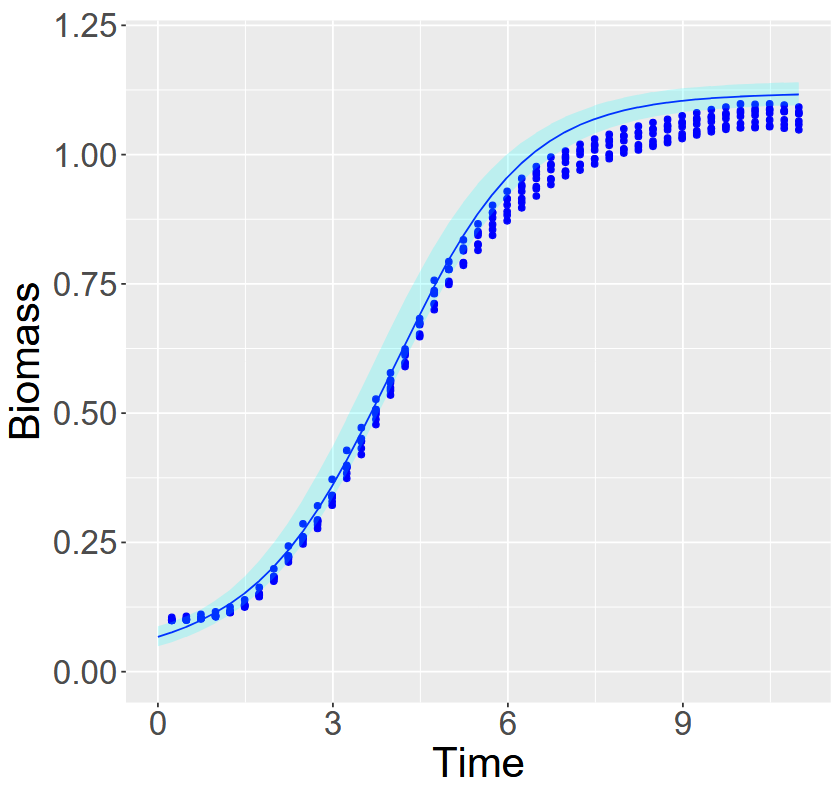}
        \caption{Biomass prediction 30:70}
    \end{subfigure}
    ~
    \begin{subfigure}[t]{0.35\textwidth}
        \centering
        \includegraphics[width=\linewidth]{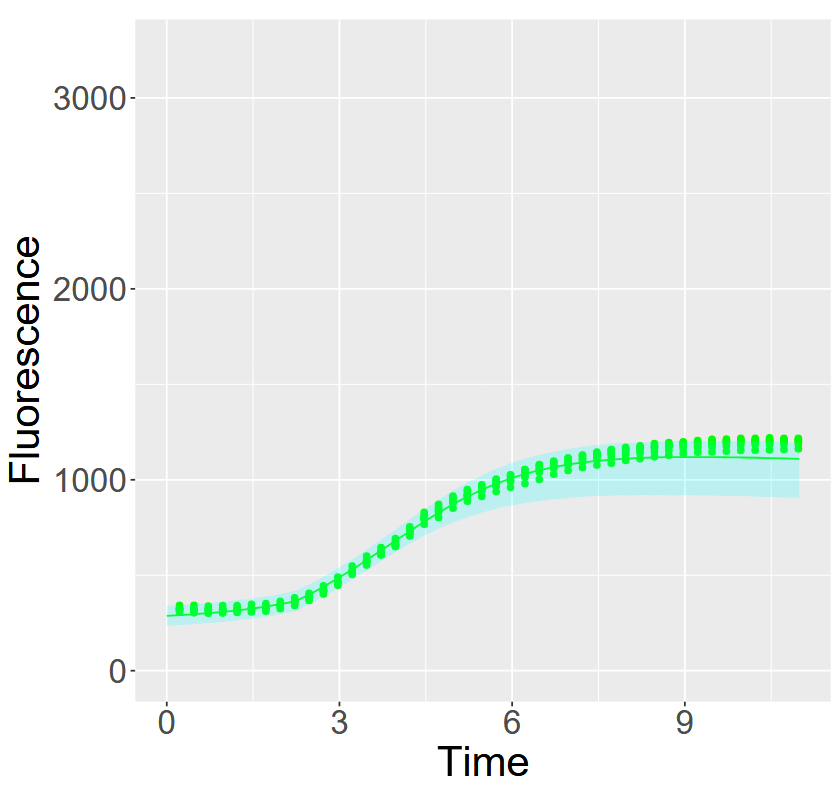}
        \caption{Fluorescence prediction 30:70}
    \end{subfigure}
    \caption{Predictions from the two-species Lotka-Volterra model using fitted parameters from the two-species fit (figures~\ref{LV fit},~\ref{fig:meta-pop-art-app-LV}) and table~\ref{LV Compar}). Biomass and fluorescence predictions are shown against experimental data from seven replicates (dots). Predictions are shown for initial tagged:untagged populations in the ratios 100:0 (a,b), 50:50 (c,d) and 30:70 (e,f). The median and 95\% credible interval are shown (see methods).}
    \label{LV predict}
\end{figure}

\begin{figure}
    \centering
    \begin{subfigure}[t]{0.35\textwidth}
        \centering
        \includegraphics[width=\linewidth]{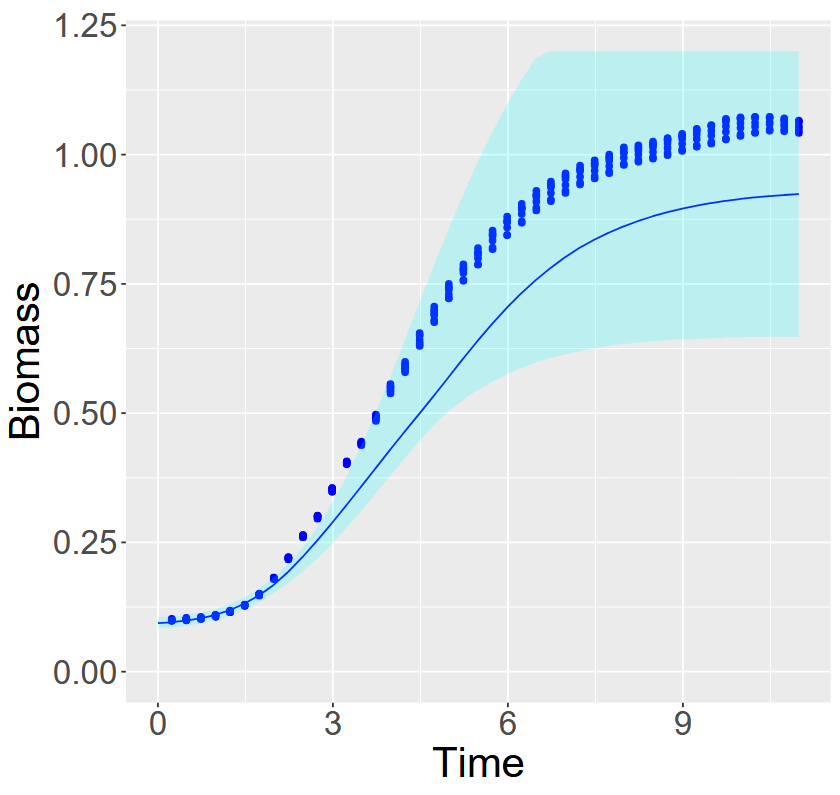}
        \caption{Biomass 90:10}
    \end{subfigure}
    ~
    \begin{subfigure}[t]{0.35\textwidth}
        \centering
        \includegraphics[width=\linewidth]{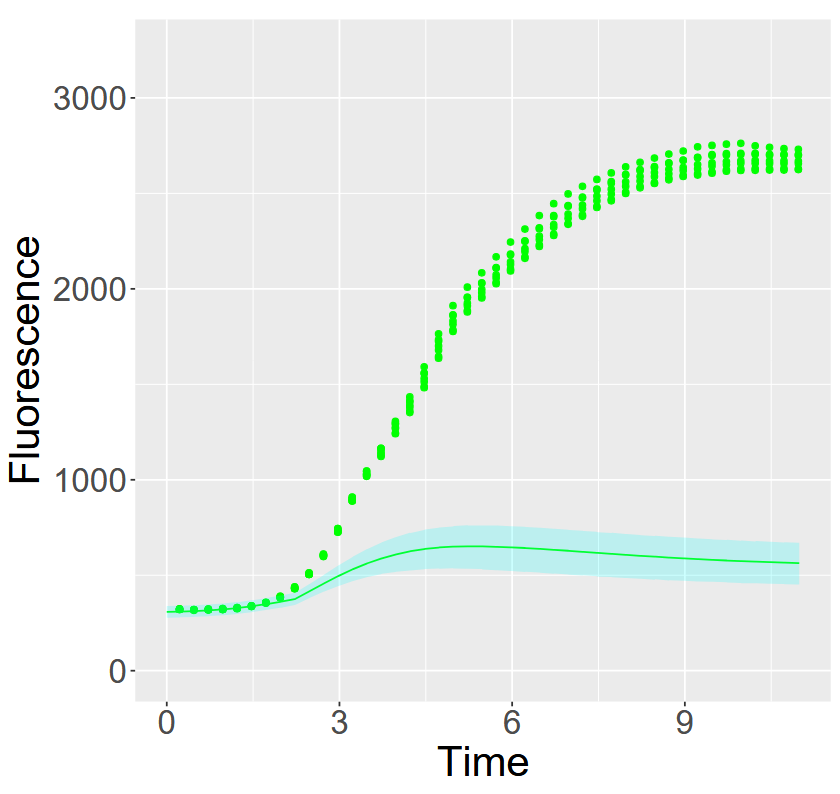}
        \caption{Fluorescence 90:10}
    \end{subfigure}
    \\
    \begin{subfigure}[t]{0.35\textwidth}
        \centering
        \includegraphics[width=\linewidth]{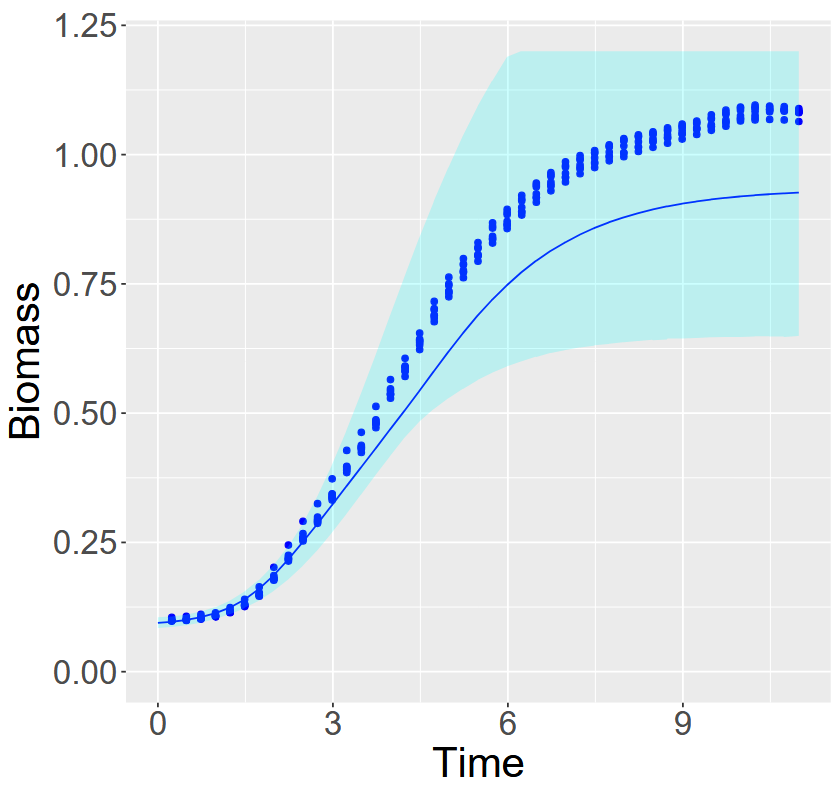}
        \caption{Biomass 70:30}
    \end{subfigure}
    ~
    \begin{subfigure}[t]{0.35\textwidth}
        \centering
        \includegraphics[width=\linewidth]{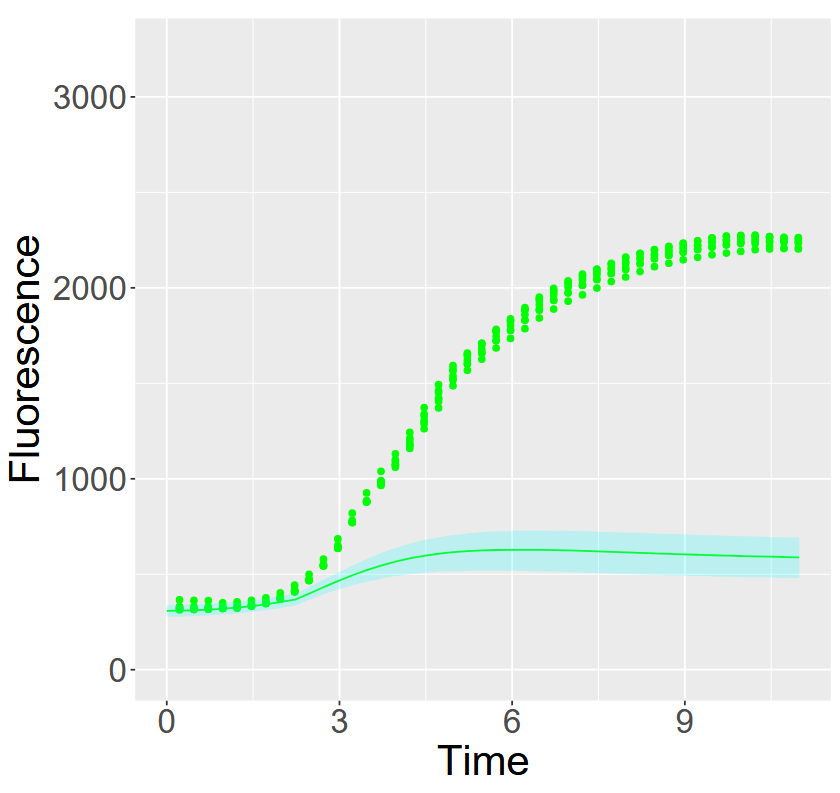}
        \caption{Fluorescence 70:30}
    \end{subfigure}
    \\
    \begin{subfigure}[t]{0.35\textwidth}
        \centering
        \includegraphics[width=\linewidth]{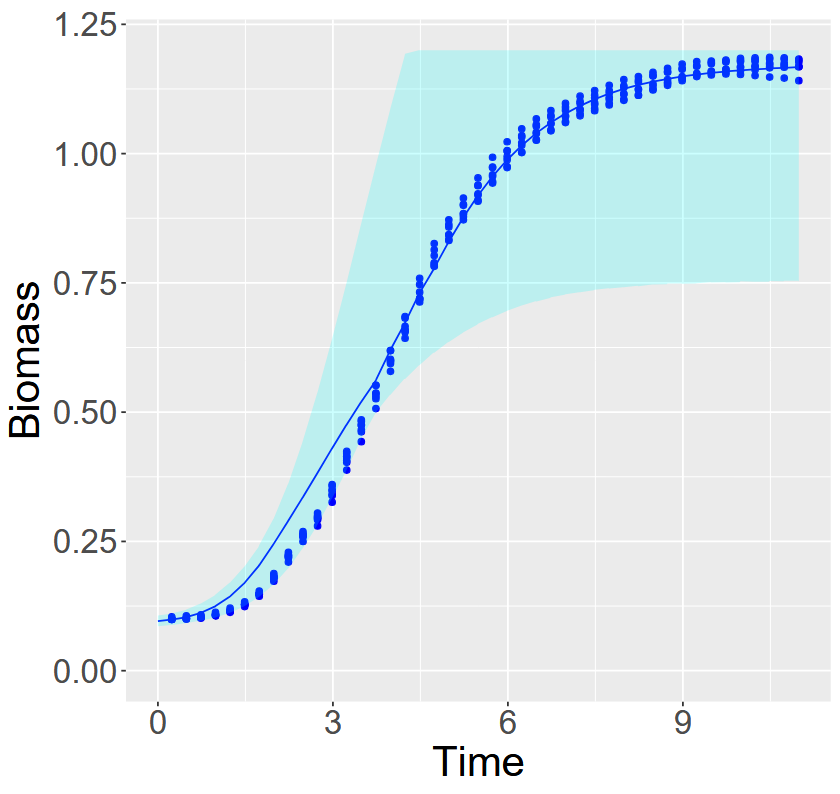}
        \caption{Biomass 0:100}
    \end{subfigure}
    ~
        \begin{subfigure}[t]{0.35\textwidth}
        \centering
        \includegraphics[width=\linewidth]{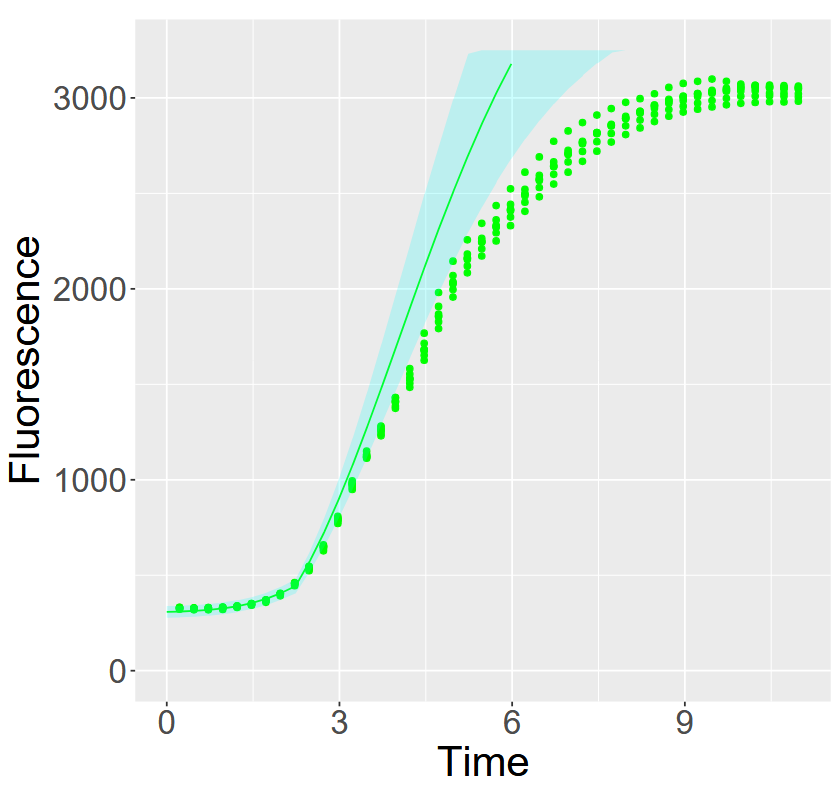}
        \caption{Fluorescence 0:100}
    \end{subfigure}
    \caption{Simultaneous fit of the two-strain model by Ram \it et al.\rm (equation~\ref{Rametal}) to growth curves for three different initial conditions. The measured data (dots) is shown for biomass (a,c,e) and fluorescence (b,d,f) for seven replicates. Fits are shown for initial tagged:untagged populations in the ratios 90:10 (a,b), 70:30 (c,d), and 0:100 (e,f). The median and 95\% credible interval are shown (see methods).}
    \label{Ram fit}
\end{figure}

\begin{figure}
    \centering
     \begin{subfigure}[t]{0.35\textwidth}
        \centering
        \includegraphics[width=\linewidth]{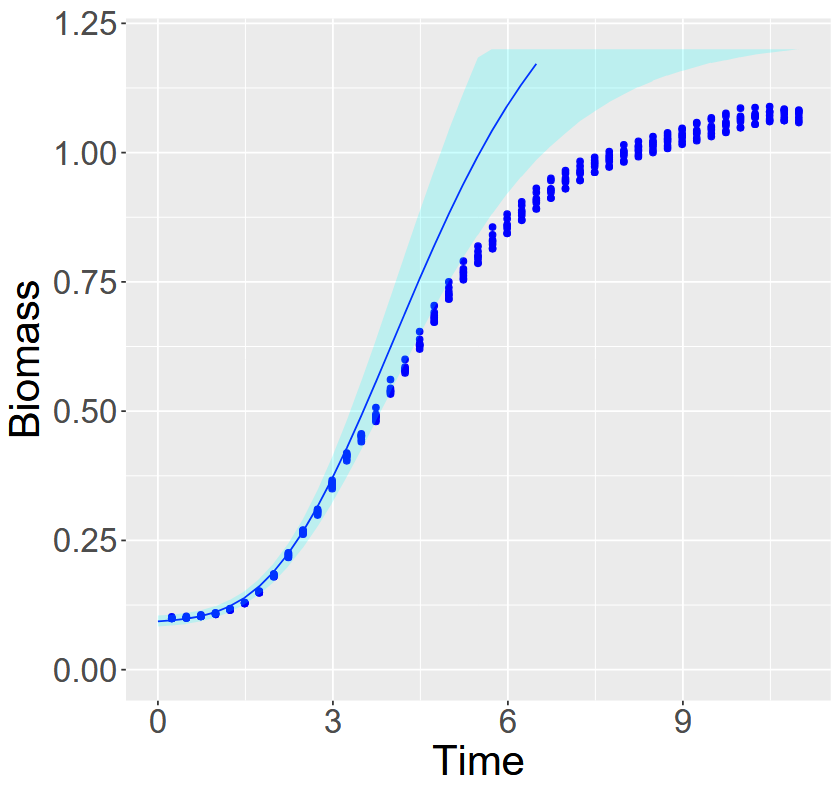}
        \caption{Biomass prediction 100:0}
    \end{subfigure}
    ~
    \begin{subfigure}[t]{0.35\textwidth}
        \centering
        \includegraphics[width=\linewidth]{Paper_Images/Fig_double_curves/Ram/R_1000F.png}
        \caption{Fluorescence prediction 100:0}
    \end{subfigure}    
    \\
    \begin{subfigure}[t]{0.35\textwidth}
        \centering
        \includegraphics[width=\linewidth]{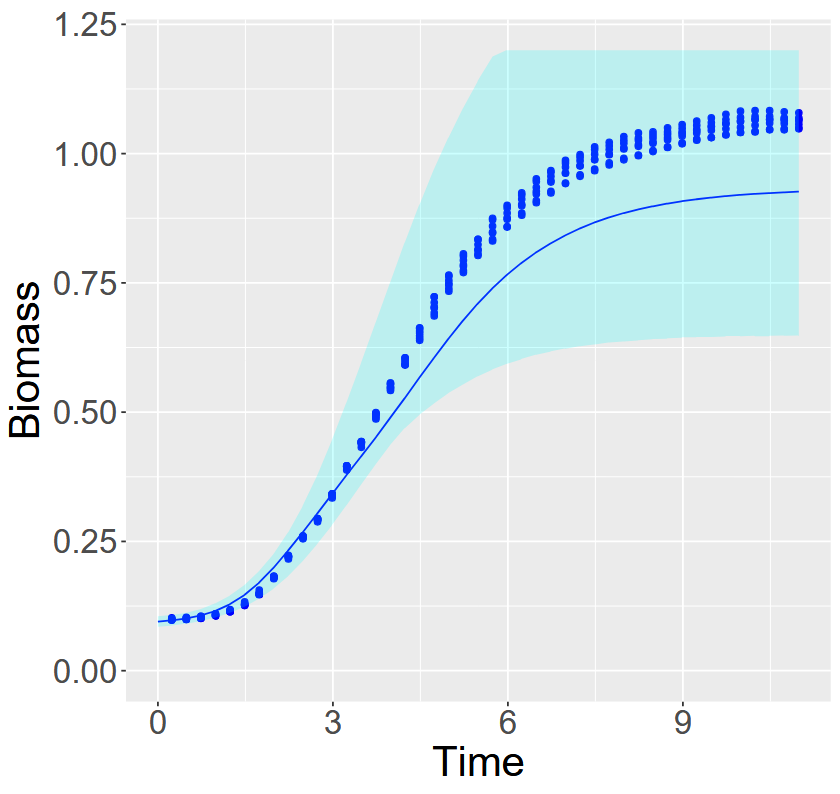}
        \caption{Biomass prediction 50:50}
    \end{subfigure}
    ~
    \begin{subfigure}[t]{0.35\textwidth}
        \centering
        \includegraphics[width=\linewidth]{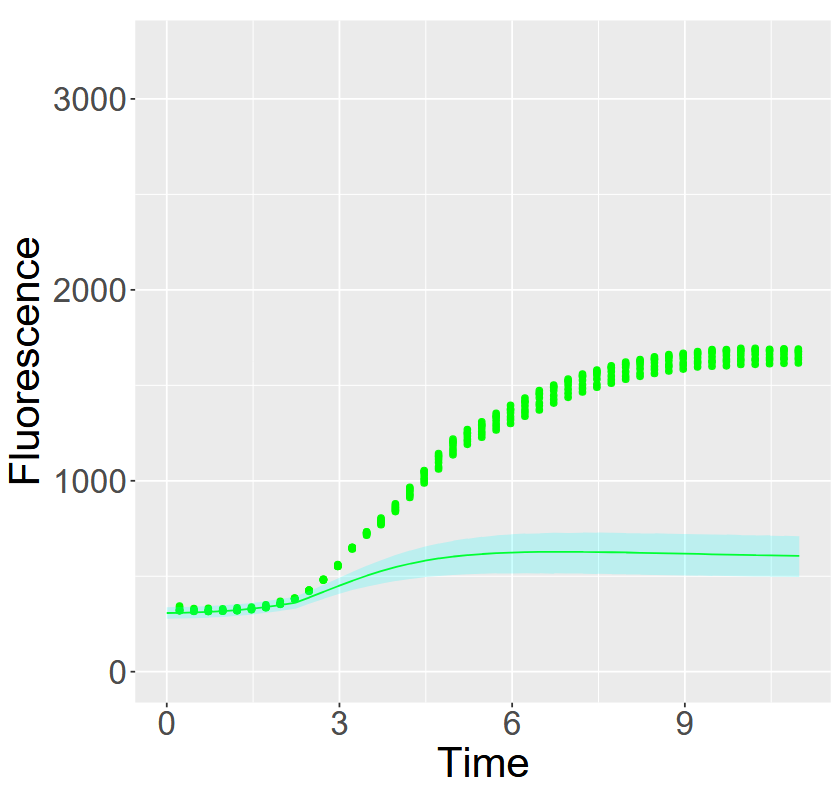}
        \caption{Fluorescence prediction 50:50}
    \end{subfigure}
    \\
       \begin{subfigure}[t]{0.35\textwidth}
        \centering
        \includegraphics[width=\linewidth]{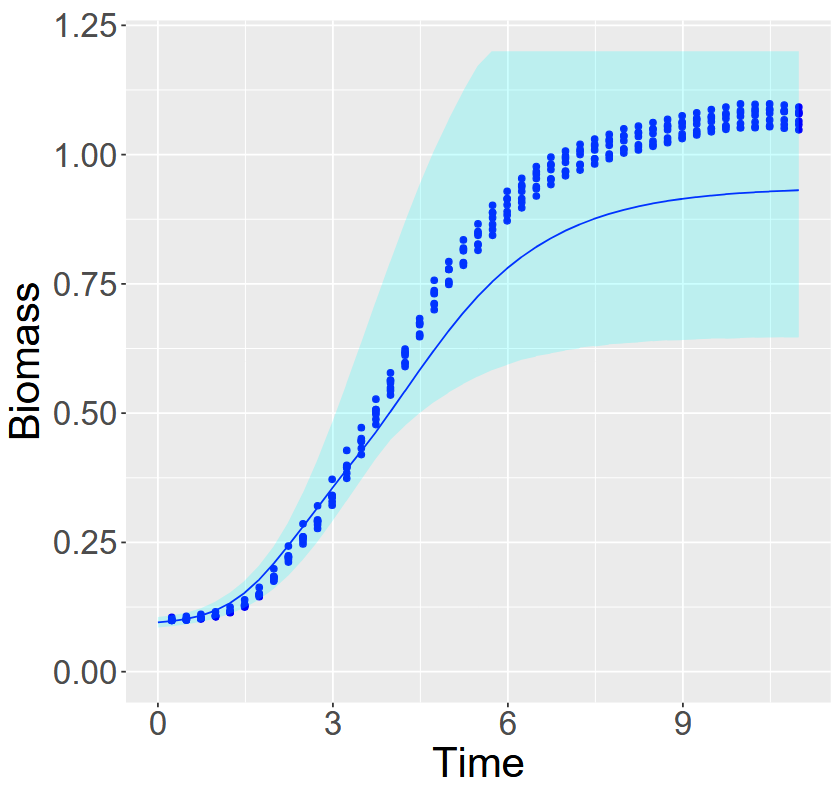}
        \caption{Biomass prediction 30:70}
    \end{subfigure}
    ~
    \begin{subfigure}[t]{0.35\textwidth}
        \centering
        \includegraphics[width=\linewidth]{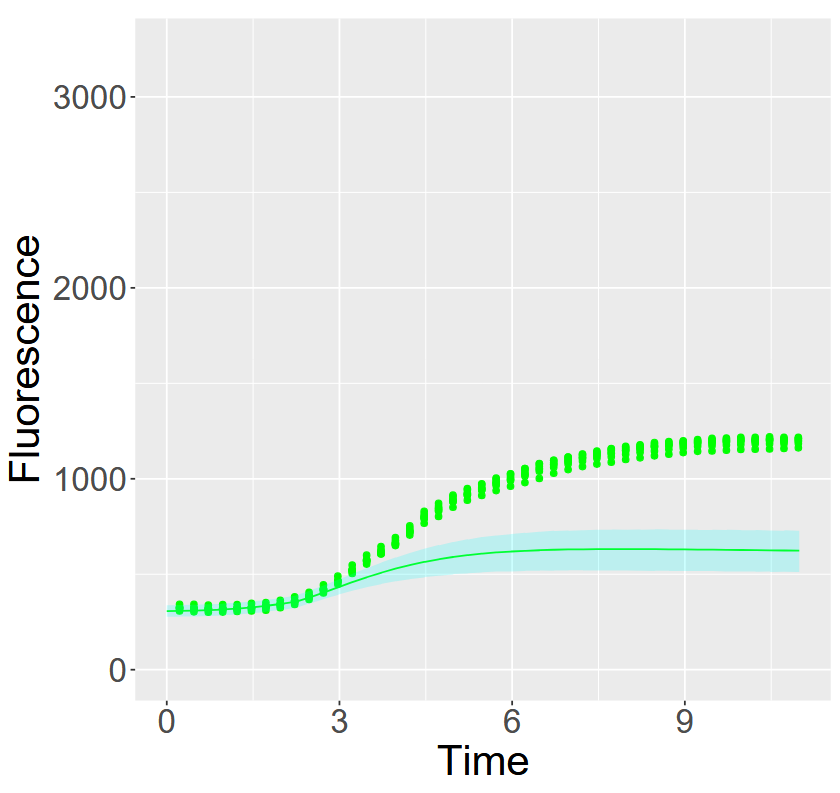}
        \caption{Fluorescence prediction 30:70}
    \end{subfigure}
    \caption{Predictions from the two-species model by Ram \it et al.\rm using fitted parameters from the two-species fit (figures~\ref{Ram fit},~\ref{fig:meta-pop-art-app-Ram}) and table~\ref{Ram Compar}). Biomass and fluorescence predictions are shown against experimental data from seven replicates (dots). Predictions are shown for initial tagged:untagged populations in the ratios 100:0 (a,b), 50:50 (c,d) and 30:70 (e,f). The median and 95\% credible interval are shown (see methods).}
    \label{Ram predict}
\end{figure}

Analogous to figures~2 and~4 for our hybrid model, we give the model fits and predictions for Lotka Volterra (figures~\ref{LV fit} and~\ref{LV predict}), and the model by Ram \it et al.\rm (figures~\ref{Ram fit} and~\ref{Ram predict}).

\FloatBarrier

\section{Relationship between biomass and fluorescence}

\begin{figure}
    \centering
    \includegraphics[width=0.7\linewidth]{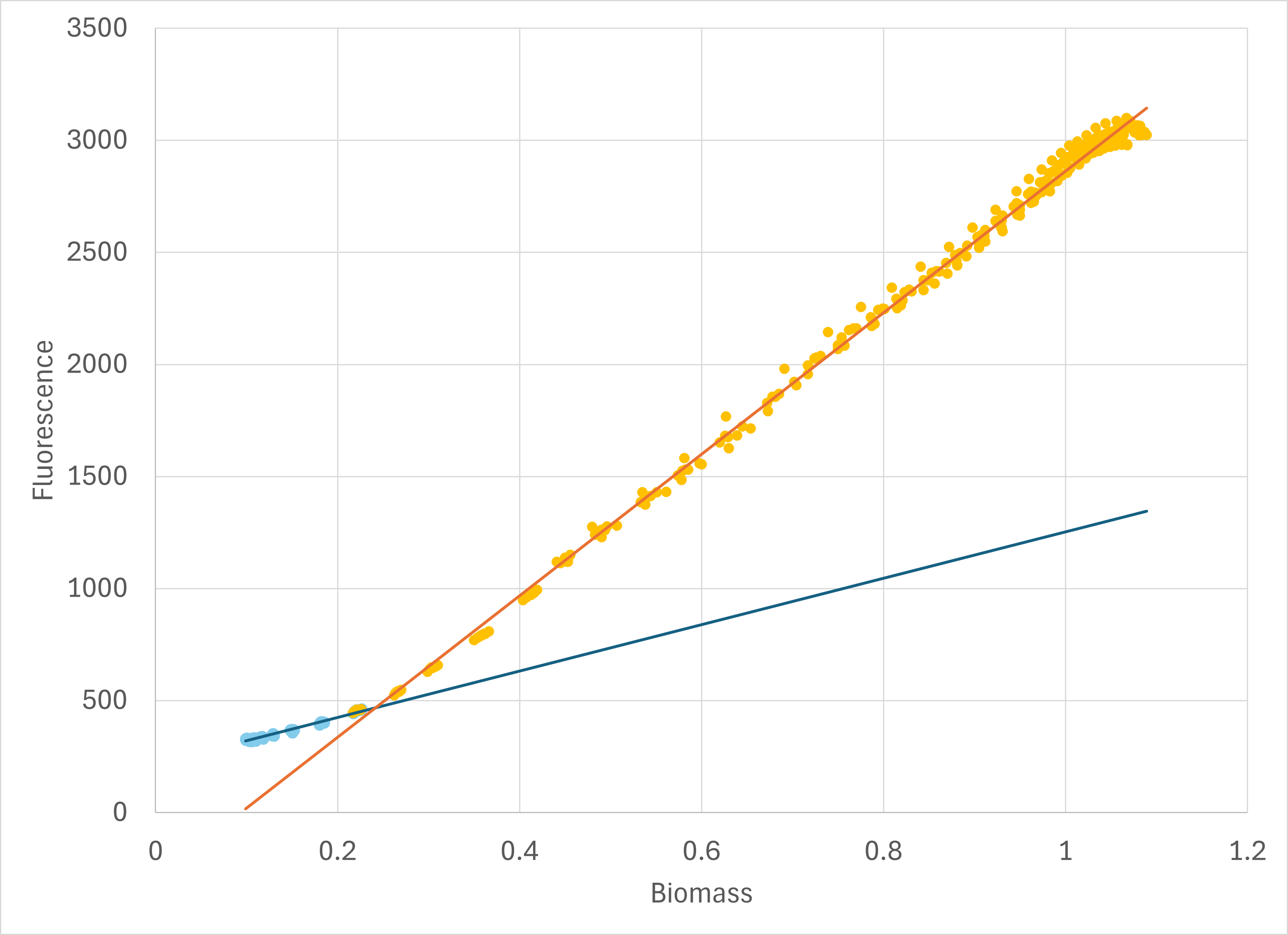}
    \caption{Piecewise linear fit to fluorescence against biomass for the tagged strain. The initial lag phase, fitted to all points left of the intersection of the two trend lines. The standard growth phase is fitted to all orange points (orange).  The orange points to the left of the intersection were fitted to both phases.}
    \label{biomass-florescence}
\end{figure}

Fluorescence is used as a determinant of biomass in the tagged strain. For the single-species growth experiments, we also determined fluorescence for the tagged strain. A plot of fluorescence against biomass for the tagged strain is shown in figure~\ref{biomass-florescence}. This curve is well-characterised phenomenologically by a piecewise linear fit with an initial `lag phase' (blue dots) and a standard growth phase (oragne dots). The lag phase has a slope $\rho_1=1035$ standard phase has a slope $\rho_2=3159$.  

We interpret the initial lower slope as due to the bacteria adapting to their new environment during the early growth phase, resulting in less fluorescence being produced as biomass increases. After the bacteria has completed its adaptation, fluorescence is produced by the bacteria at the standard rate. 


Our model for the behaviour in figure~\ref{biomass-florescence} gives the following relationship for the time variation of the y-axis against the time variation of the x-axis:
\begin{equation}
\label{Equ:biomass-fluoresence}
    \frac{dy}{dt} = \begin{cases}
        \rho_1\frac{dx}{dt} & t<t^* \\
        \rho_2\frac{dx}{dt} & t>t^*
    \end{cases}
\end{equation}
where $t^*=135$ minutes represents the time at which the bacterial adaptation has completed and is determined from the time of the orange points to the left of the intersection in figure~\ref{biomass-florescence}.

Integrating this gives
\begin{equation}
    y=  \begin{cases}
        \rho_1 x(t) + c & t\leq t^* \\
        \rho_2\left(x(t)-x(t^*)\right)+\rho_1x(t^*)+c & t > t^*
    \end{cases}.
\end{equation}
where constant of integration $c$ is the background fluorescence in an empty well. This is the function $G$ in equation~12. 

\begin{figure}
    \centering
    \includegraphics[width=0.7\linewidth]{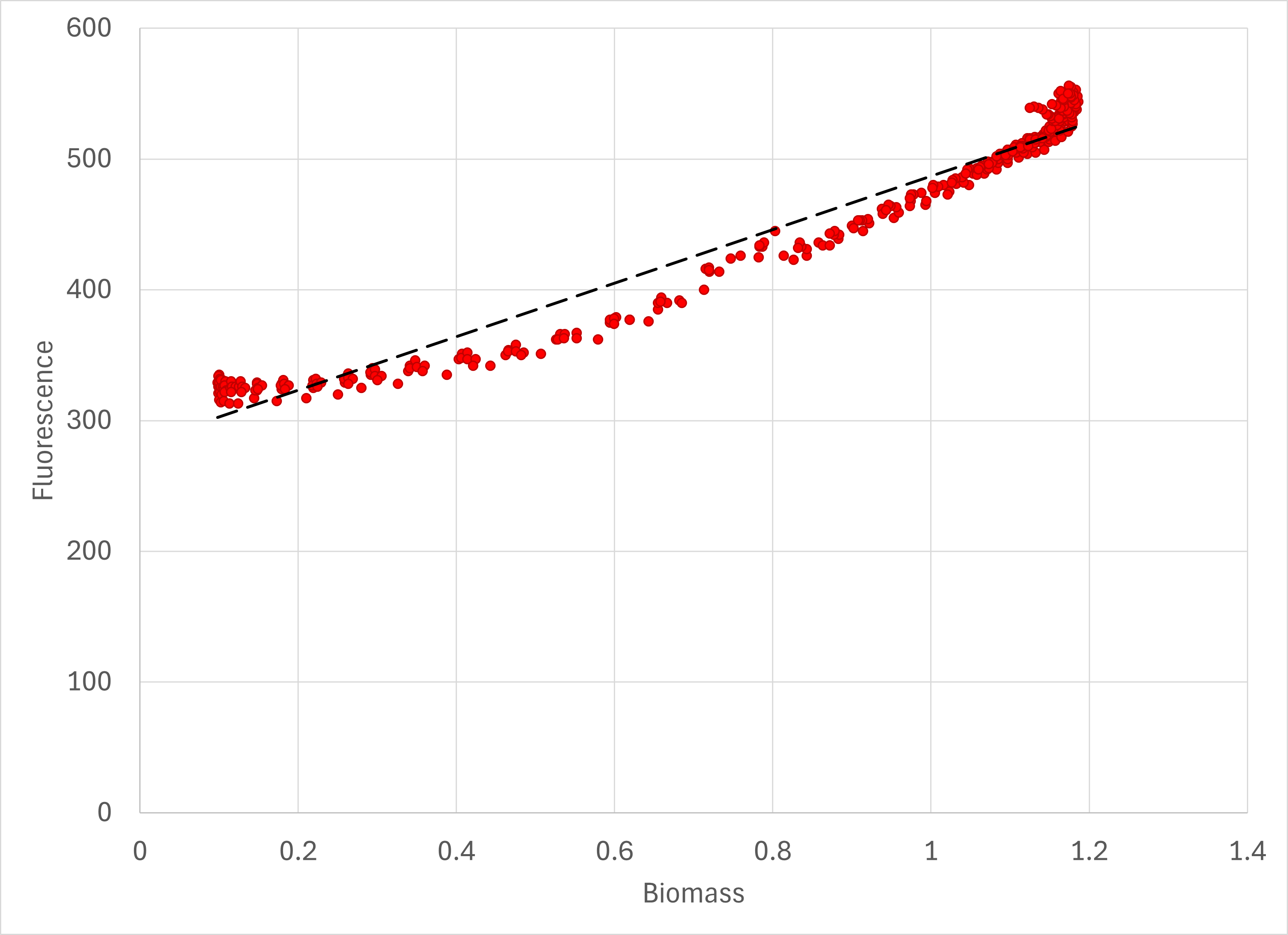}
    \caption{Linear fit to fluorescence against biomass for the untagged strain. }
    \label{biomass-autoflorescence}
\end{figure}

The untagged strain also produces autofluorescence across its entire growth, although to a much lesser extent (see figure~2f). Figure~\ref{biomass-autoflorescence} shows the fluorescence of the untagged strain (figure~2f) plotted against the recorded biomass during its growth (figure~2e). The variation in fluorescence is approximately  $\Delta f \approx200$ which is an order of magnitude less than the tagged experiment variation, but still significant. We account for this this with a parameter $\rho_w$ representing linear dependency. Although there is some convexity in the data, we chose a linear model to reduce complexity and reflect the small amount of fluorescence that this describes. 

We choose to allow $\rho_w$ to be a parameter to be determined within the MCMC fitting rather than defining it by the linear fit to allow for some variability due to the linear model being a relatively crude description of the data. The slope of the fit in figure~\ref{biomass-autoflorescence} is 204 which is comparable to its value in the tables in section~\ref{D} given the relatively crude linear representation of the process.

\section{Model parameter priors}
\label{priors}

\subsection{Background biomass and background fluorescence priors}
\label{background priors}
\begin{figure}[H]
    \centering
    \begin{subfigure}[t]{0.45\textwidth}
        \centering
        \includegraphics[width=\linewidth]{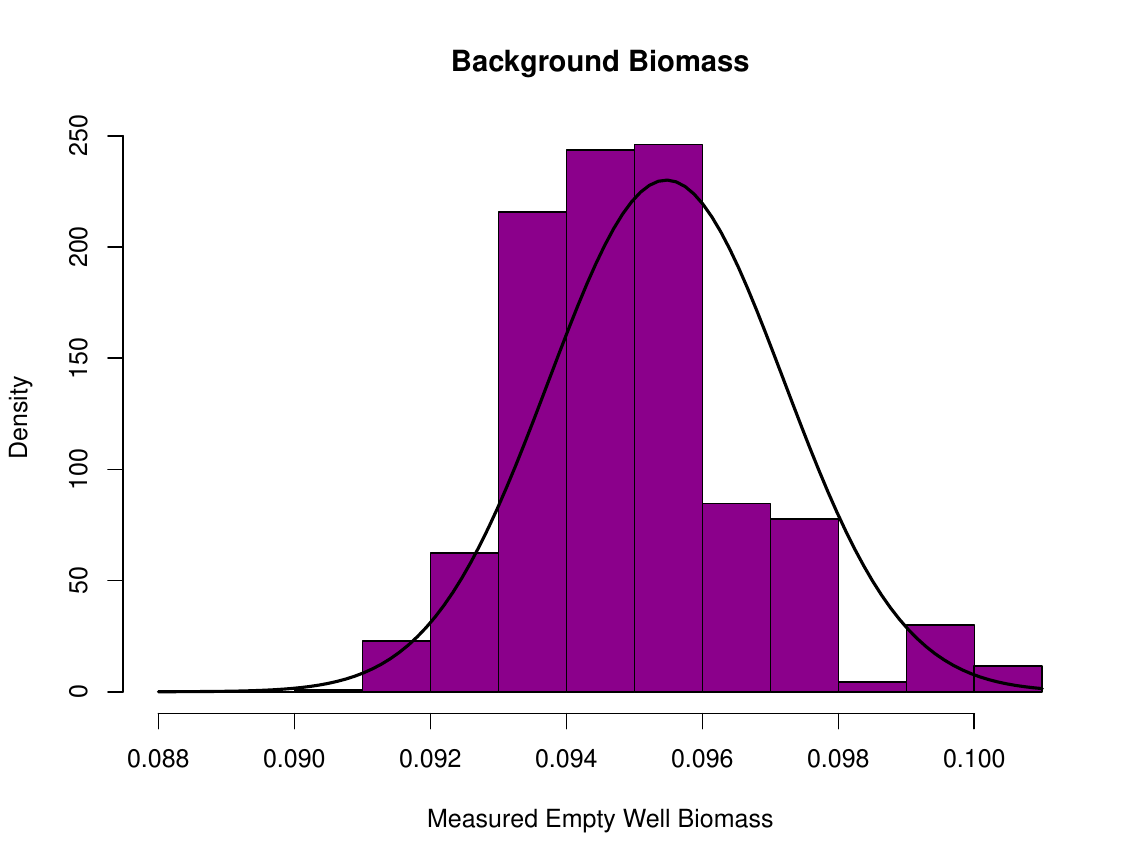}
        \caption{}
    \end{subfigure}~
    \begin{subfigure}[t]{0.45\textwidth}
        \centering
        \includegraphics[width=\linewidth]{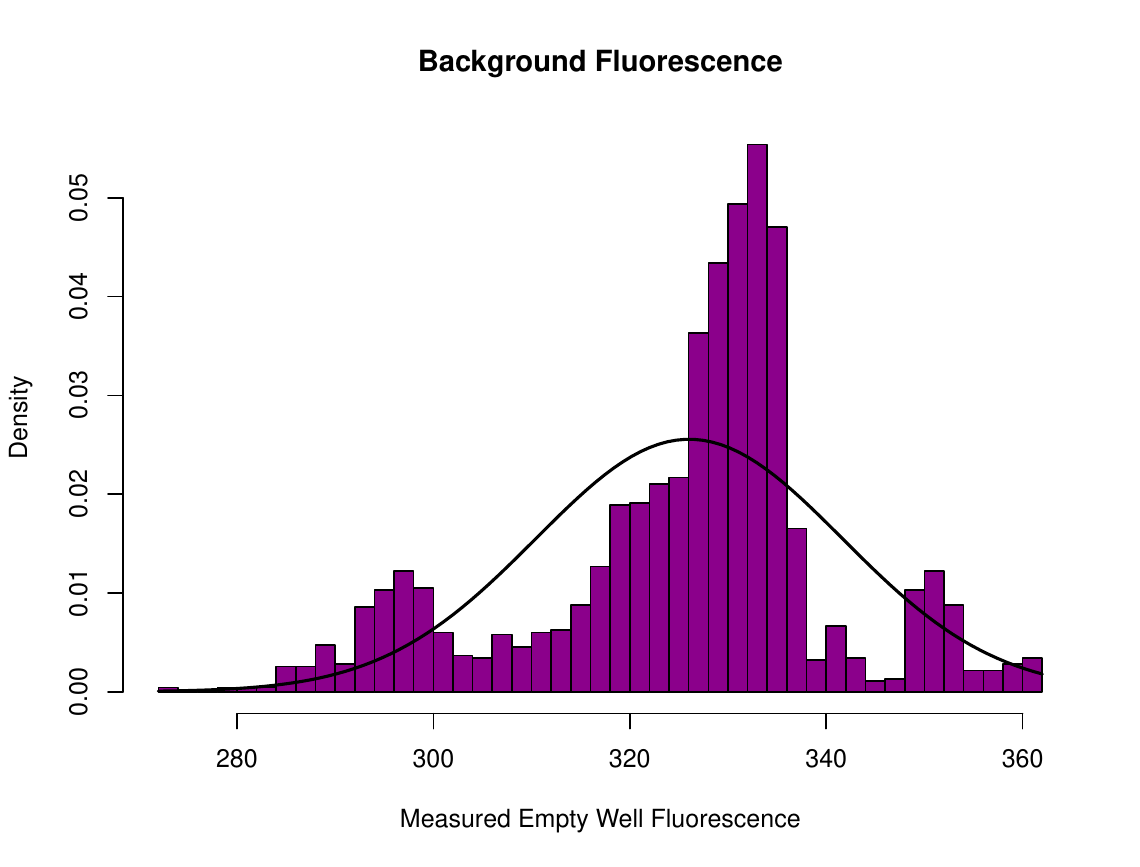}
        \caption{}
    \end{subfigure}
    \caption{Histograms of (a) measured biomass and (b) measured fluorescence of 24 empty wells over all time points in the experiments. Normal distributions are fitted to these data (solid black line).}
    \label{fig:Background Params}
\end{figure}

Figure~\ref{fig:Background Params} shows the biomass and fluorescence measurements from 24 empty wells over 1455 minutes. This represents a total of 2328 readings for biomass and the same for fluorescence. This highlights that even empty wells exhibit a significant amount of biomass and fluorescence which we add into our models with parameters $\epsilon$ for biomass and $\delta$ for fluorescence (see methods). Priors on these parameters are given by the normal fits to the histograms shown in figure~\ref{fig:Background Params}.
\FloatBarrier
\subsection{Single-species}

All parameters, other than $\nu$, $\sigma$ and $\rho_\omega$, are hierarchical parameters, with distributions for the parameters in each well given by a normal distribution. The priors on tagged and untagged parameters are identical and were chosen to be very broad and consistent with the observed growth data. 
\begin{table}
\centering
\begin{tabular}{l|ll}
Parameter            & Hyperprior mean distribution  & Hyperprior s.d. distribution\\ \hline
$\alpha,\;\;\alpha^g$             & $N(1,1)$                 & $Exp(1)$ \\
$\kappa             $& $N(1,1)$                 & $Exp(1)$\\
$c$              & $N(0.01,0.01)$           & $Exp(50)$  \\
$\epsilon         $& $N(0.09555,0.001723)$    & $Exp(1)$\\
\end{tabular}
\caption{Hyperprior distributions of the mean and standard deviation (s.d.) of the hierarchical parameters used in the single-species MCMC fits.}
\end{table}

\begin{table}
\centering
\begin{tabular}{l|ll}
Parameter    & Prior distribution \\ \hline
$\nu                  $& $N(1,1)$  \\
$\sigma               $& $Exp(100)$ \\
\end{tabular}
\caption{Prior distributions of the non-hierarchical parameters used in the single-species MCMC fits.}
\end{table}
\FloatBarrier
\subsection{Updates to priors distributions for two-species fits.}
\label{G3}
While it was relatively straightforward to optimise the fits for the single-species fits, for two species, some modifications were required for two reasons. Firstly, in the complex landscape of the likelihood function, we wanted to find fits in the parameter regime which were consistent with the single species fits since this consistency is what we want to check. Secondly, some refinement is needed to steer the algorithm away from getting stuck in local minima. These modifications are detailed below.

\begin{itemize}
\item\bf$\kappa$ parameters\rm\newline\noindent
Using the same initial conditions as for the single species, the two-species models typically reduced the interaction parameter $\beta$ to be close to $0$ and then set the values of $\kappa$ for each initial condition within the hierarchical distribution. To prevent this shallow local and non-biological maximum of the log-likelihood function, we tightened the hyperparameter standard deviation for the $\kappa$ parameters.

We also updated the mean distribution of the hyperparameter for $\kappa$ at the same time. The new means were selected from the mean of the single species posterior distributions but with a widened standard deviation, to ensure that the models have enough ability to explore the nearby parameter space. 

\item \bf $\alpha$ parameters\rm\newline\noindent
As with $\kappa$, to avoid the shallow local maximum, we tightened the hyperparameter standard deviation of the $\alpha$ parameters. Due to greater uncertainty for $\alpha_\tau$ (figure~\ref{S3}a) than $\alpha_\omega$ (figure~\ref{S3}d), we broadened the standard deviation of the hyperprior for $\alpha_\tau$ with respect to $\alpha_\omega$.

The hyperparameter means had their hyperprior mean doubled, in line with the posterior distributions of the Richards models showing that $\alpha>1$, but for the Lotka-Volterra model, we reduced the prior distribution mean to be 0.8, which is approximately halfway between the mean of the single-species posterior distributions for $\alpha$.

\item\bf$c$ parameters\rm\newline\noindent
In line with single-species posteriors, we reduced the hyperparameter mean distributions for $c$ by an order of magnitude. 

\item\bf$\nu$ parameters\rm\newline\noindent
Both single-species Richards model fits clearly showed that $\nu<1$. To account for this, we changed the prior on $\nu$ from a normal to a $\beta$ distribution. This bounded the possible values in the interval $[0,1]$. We chose $\beta(1,4)$ because it has a mean of $0.2$ which is sufficiently close to the mean of the posterior distributions for $\nu_\tau$ and $\nu_\omega$ (figure~\ref{S3}).

\item\bf$\sigma$\rm\newline\noindent
We found that decreasing the mean $\sigma$ value was required in most two-species fits to maximise the liklihood in a reasonable timeframe. The the mean value of the prior for $\sigma$ was therefore reduced by an order of magnitude. 

\item \bf$\rho_\omega$\rm\newline\noindent
The $\rho_\omega$ prior was inspired by exploratory fits to biomass and fluorescence in single-species models. These fits had a posterior mean of about 185. The slope in figure~\ref{biomass-autoflorescence} suggests a value of 204. We chose a relatively large standard deviation on the prior of 10 to account for uncertainty in the slope and underlying model. 
\end{itemize}

The priors used to obtain the model fits are given below. Table~\ref{two species heirachical priors} provides the priors for the hierarchical parameters in our hybrid model and for the fits to the model by Ram \it et al.\rm. Table~\ref{two species nonheirachical priors} gives the priors for the non-heirachical parameters. Modifications to some priors are required for Lotka-Volterra and for the Gilpin-Ayala models. The modifications are detailed in tables~\ref{LV_heir}-\ref{Gilpin Ayala_heir}.
\begin{itemize}
\item\bf Two-species Gompertz/Richards hybrid model and Ram \textit{et al.}\rm\newline
\begin{table}[H]
\centering
\begin{tabular}{l|ll}
Parameter              & Hyperprior mean distribution  & Hyperprior s.d. distribution\\ \hline
$\alpha_\omega            $& $N(2,1)$                 & $Exp(50)$ \\
$\alpha_\tau\;\;\alpha^g_\tau             $& $N(2,1)$                 & $Exp(30)$ \\
$\kappa_\omega             $& $N(1.083,0.1)$           & $Exp(100)$\\
$\kappa_\tau             $& $N(0.985,0.1)$           & $Exp(100)$\\
$c_\omega              $& $N(0.001,0.001)$         & $Exp(50)$  \\
$c_\tau              $& $N(0.001,0.001)$         & $Exp(50)$  \\
$\epsilon         $& $N(0.09555,0.001723)$    & $Exp(1)$\\
$\delta         $& $N(331.16,12.94)$        & $Exp(1)$\\
\end{tabular}
\caption{Hyperprior distributions of the mean and standard deviation (s.d.) of the hierarchical parameters in the two-species hybrid model and the Ram \textit{et al.} model MCMC fits.}
\label{two species heirachical priors}
\end{table}

\begin{table}[H]
\centering
\begin{tabular}{l|ll}
Parameter    & Prior distribution \\ \hline
$\nu_\omega                $& $\beta(1,4)$  \\
$\nu_\tau                $& $\beta(1,4)$  \\
$\sigma               $& $Exp(1000)$ \\
$\beta_{\omega\tau}           $& $N(1,0.05)$ \\
$\beta_{\tau\omega}           $& $N(1,0.05)$ \\
$\rho_\omega             $& $N(185,10)$
\end{tabular}
\caption{Prior distributions of non-hierarchical parameters in the two-species Richards and Ram \textit{et al.} MCMC fits. Note that $\nu_\tau$ is not used for our two-species hybrid model.}
\label{two species nonheirachical priors}\end{table}

\item\bf Lotka-Volterra\rm\newline
The Priors used to obtain the Lotka-Volterra model fit were modified according to tables~\ref{LV_heir} and~\ref{LV_nonheir}.
\begin{table}[H]
\centering
\begin{tabular}{l|ll}
Parameter              & Hyperprior mean distribution  & Hyperprior s.d. distribution\\ \hline
$\alpha_\omega             $& $N(0.8,1)$               &  \\
$\alpha_\tau            $& $N(0.8,1)$               & \\
$\kappa_\omega           $&           & $Exp(1000)$\\
$\kappa_\tau        $&            & $Exp(1000)$\\
$c_\omega              $& $N(0.01,0.01)$           &   \\
$c_\tau              $& $N(0.01,0.01)$           &   \\
$\epsilon        $&     & $Exp(100)$\\
$\delta         $&         & $Exp(100)$\\
\end{tabular}
\caption{Changes from table~\ref{two species heirachical priors} to the hyperprior distributions of hierarchical parameters in the Lotka-Volterra MCMC fits.}
\label{LV_heir}
\end{table}

The reasons for these changes are:
\begin{itemize}
    \item $\alpha$: To be consistent with single-species logistic posteriors.
    \item $\kappa$: We found that the Lotka-Volterra model was not converging to a single distribution without this change, and instead would fit different $\kappa$-values to each well.
    \item $c$: To be consistent with single-species posteriors.
    \item $\epsilon$: As with $\kappa$, we found that this change was necesary for convergence in a reasonable timeframe.
    \item $\sigma$: Due to adding tighter constraints on the parameters, we relaxed the constraint on $\sigma$ to enable the MCMC to explore the parameter space more. 
\end{itemize}

\begin{table}[H]
\centering
\begin{tabular}{l|ll}
Parameter    & Prior distribution \\ \hline
$\sigma               $& $Exp(100)$
\end{tabular}
\caption{Changes from table~\ref{two species nonheirachical priors} to the prior distributions of non-hierarchical parameters in the Lotka-Volterra MCMC fits.}
\label{LV_nonheir}
\end{table}

\item\bf Gilpin-Ayala\rm\newline
The modifications to the priors in tables~\ref{two species heirachical priors} and~\ref{two species nonheirachical priors} are given in table~\ref{Gilpin Ayala_heir}.
\begin{table}[H]
\centering
\begin{tabular}{l|ll}
Parameter              & Hyperprior mean distribution  & Hyperprior s.d. distribution\\ \hline
$c_\omega              $& $N(0.01,0.01)$           & \\
$c_\tau              $& $N(0.01,0.01)$           & \\
\end{tabular}
\caption{Changes from table~\ref{two species heirachical priors} to the hyperprior distributions of hierarchical parameters in the Gilpin-Ayala MCMC fits.}
\label{Gilpin Ayala_heir}
\end{table}

Because the Gipin-Ayala model is almost a mix between the logistic and Richards models, we decided to use the Lotka-Volterra priors for $N_0$ to give it as much flexibility to find a good fit as possible. 
\end{itemize}
\section{Two-species fit trace plots}
\begin{figure}
    \centering
    \begin{subfigure}{0.25\textwidth}
        \includegraphics[width=\linewidth]{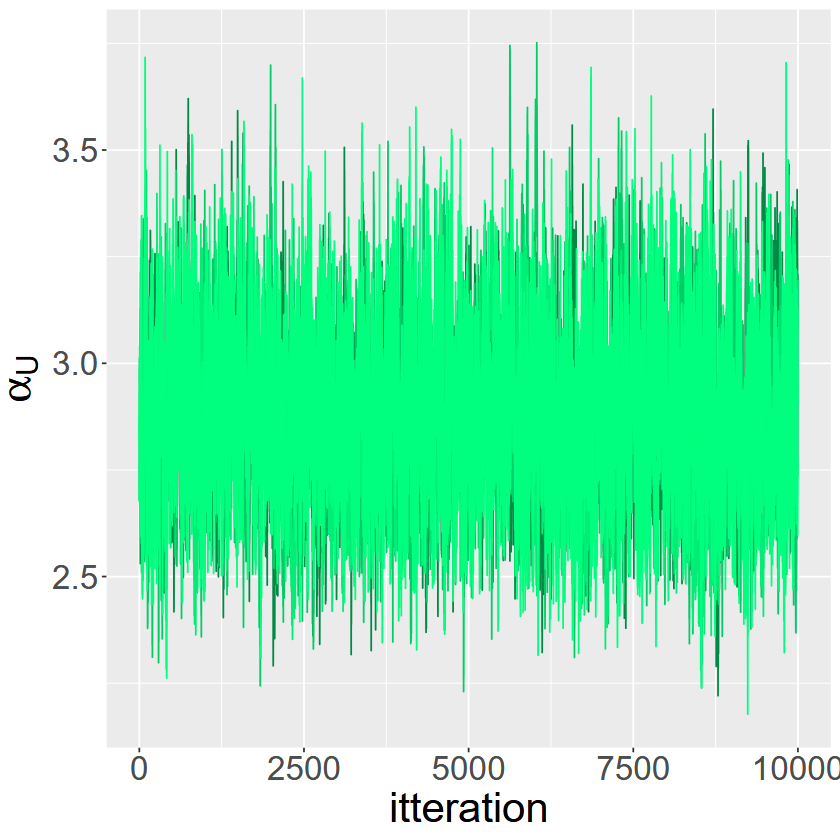}
        \caption{$\alpha_\omega$}
    \end{subfigure}
    ~
    \begin{subfigure}{0.25\textwidth}
        \includegraphics[width=\linewidth]{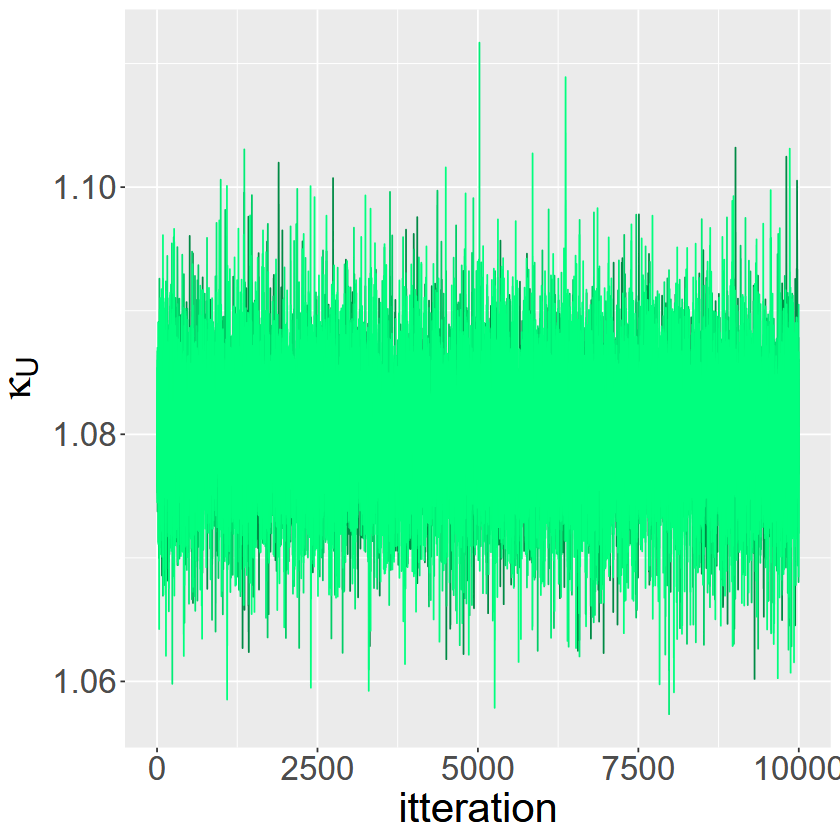}
        \caption{$\kappa_\omega$}
    \end{subfigure}
    ~
    \begin{subfigure}{0.25\textwidth}
        \includegraphics[width=\linewidth]{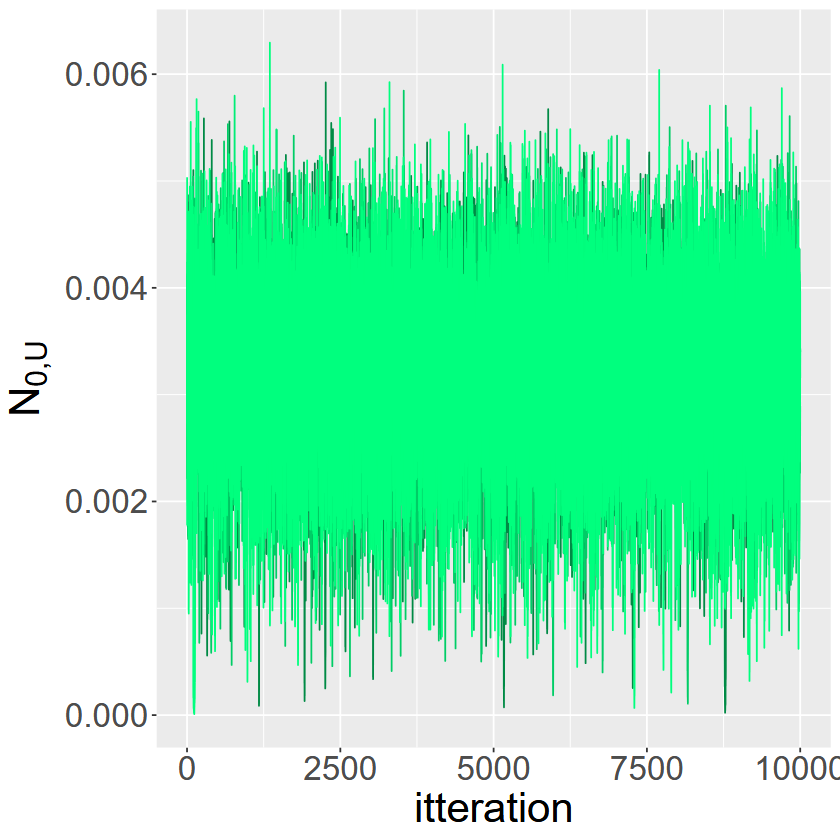}
        \caption{$c_\omega$}
    \end{subfigure} \\
    
    \begin{subfigure}{0.25\textwidth}
        \includegraphics[width=\linewidth]{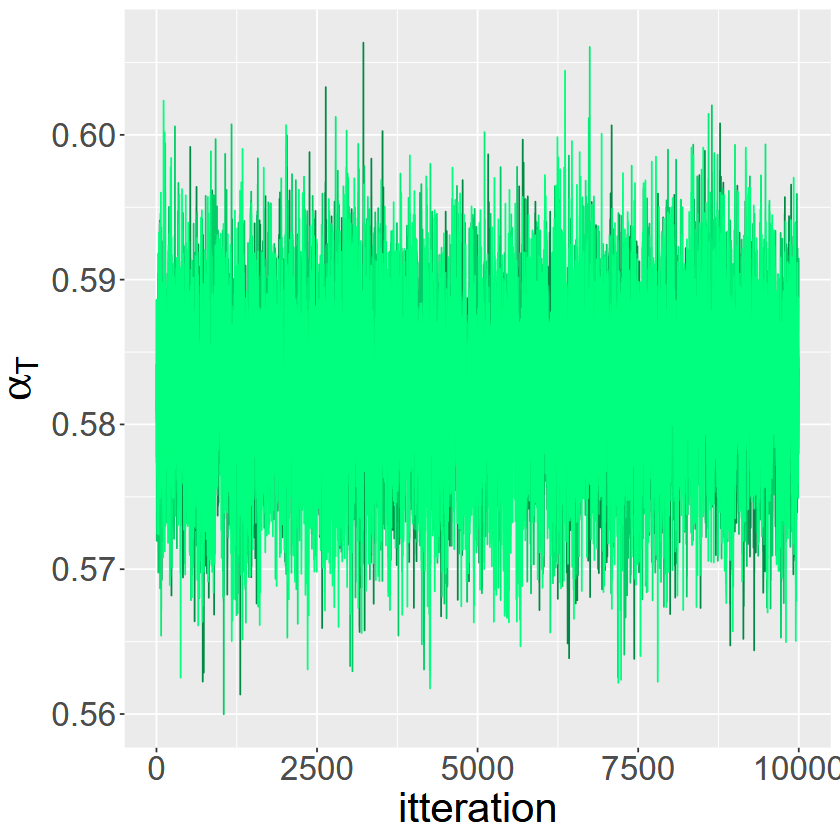}
        \caption{$\alpha^g_\tau$}
    \end{subfigure}
    ~
    \begin{subfigure}{0.25\textwidth}
        \includegraphics[width=\linewidth]{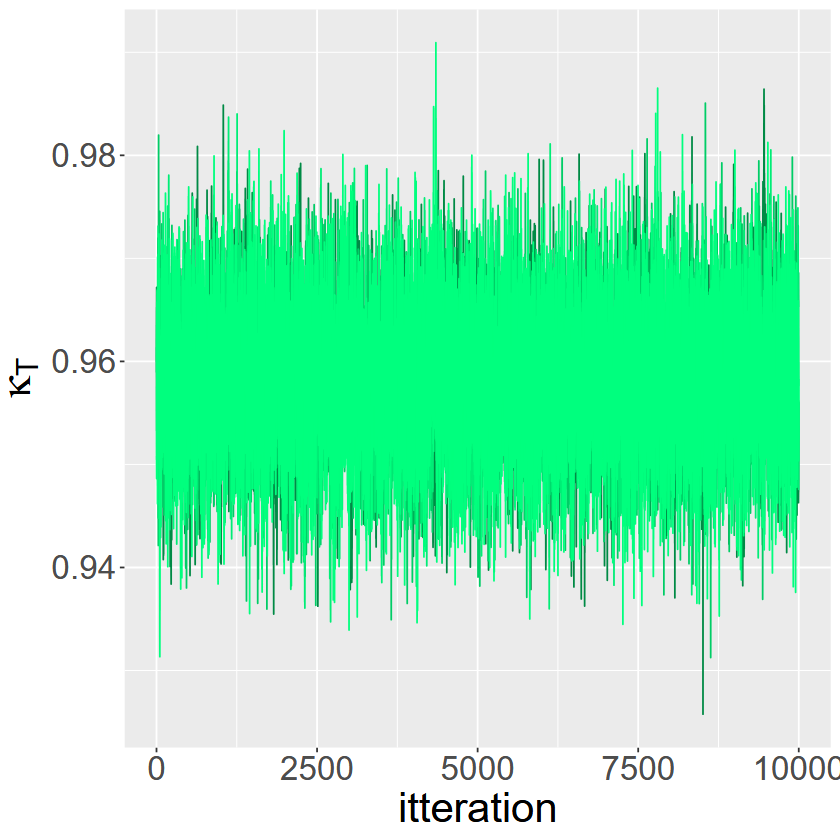}
        \caption{$\kappa_\tau$}
    \end{subfigure}
    ~
    \begin{subfigure}{0.25\textwidth}
        \includegraphics[width=\linewidth]{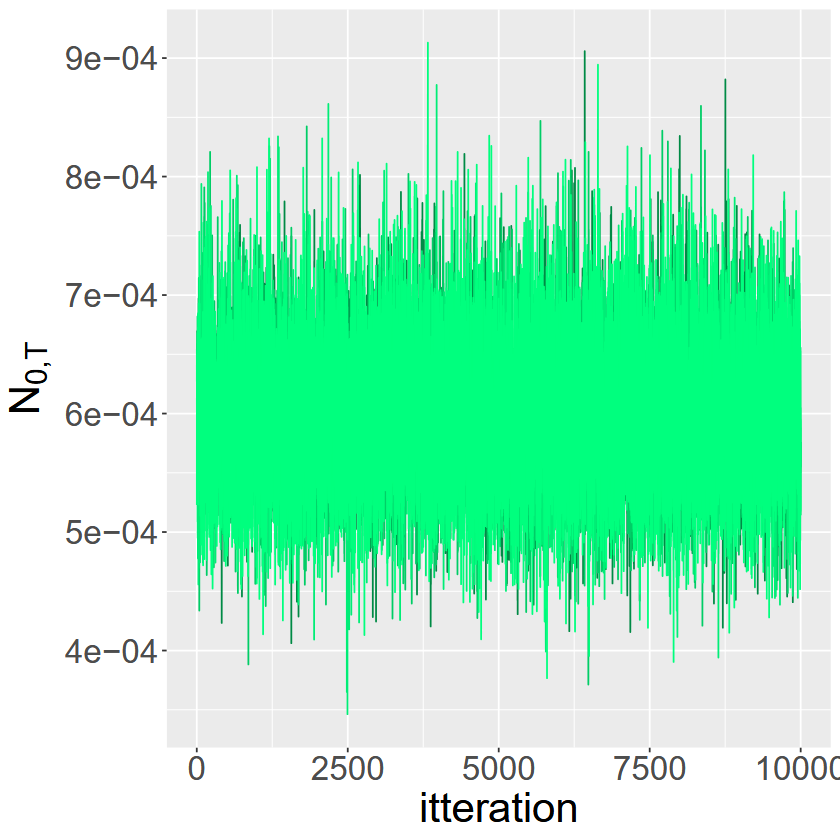}
        \caption{$c_\tau$}
    \end{subfigure} \\
    
    \begin{subfigure}{0.25\textwidth}
        \includegraphics[width=\linewidth]{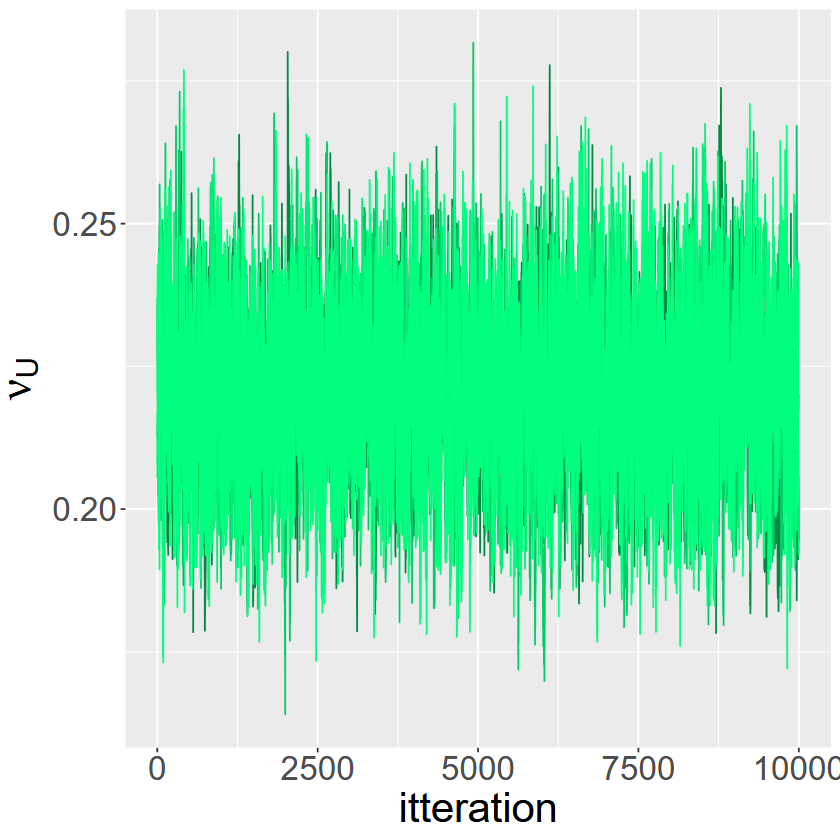}
        \caption{$\nu_\omega$}
    \end{subfigure}
    ~
    \begin{subfigure}{0.25\textwidth}
        \includegraphics[width=\linewidth]{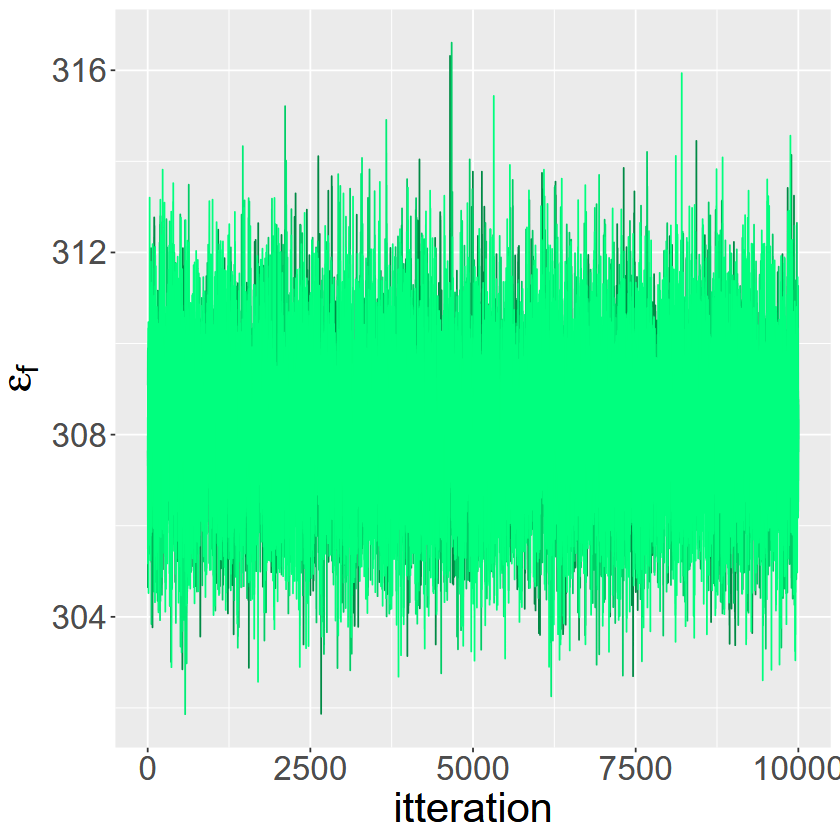}
        \caption{$\delta$}
    \end{subfigure}
    ~
    \begin{subfigure}{0.25\textwidth}
        \includegraphics[width=\linewidth]{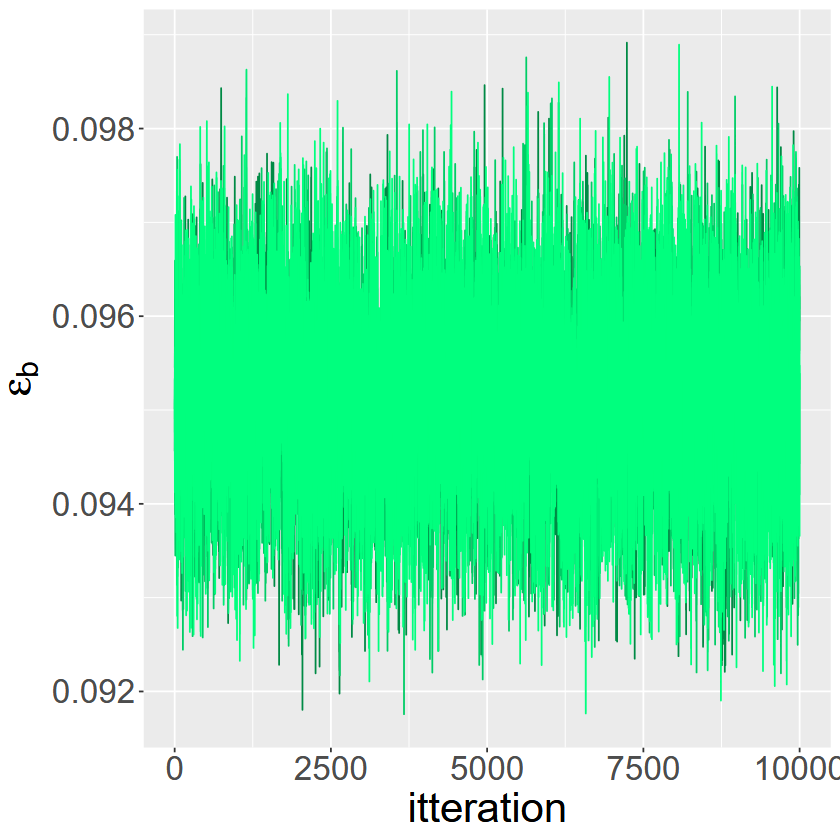}
        \caption{$\epsilon$}
    \end{subfigure} \\
    \begin{subfigure}{0.25\textwidth}
        \includegraphics[width=\linewidth]{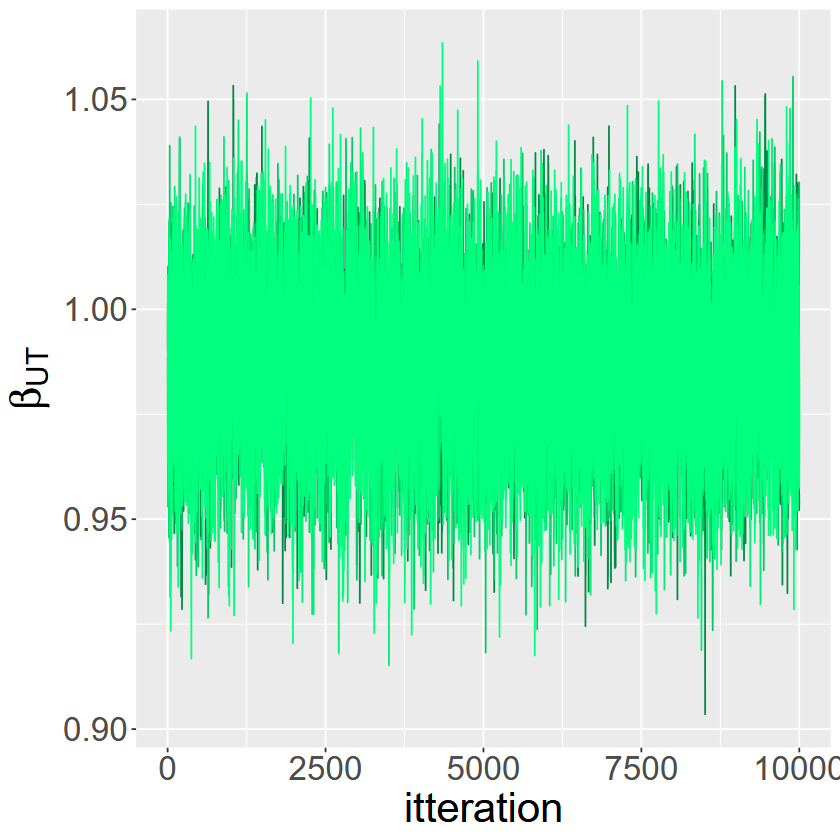}
        \caption{$\beta_{\omega\tau}$}
    \end{subfigure}~
    \begin{subfigure}{0.25\textwidth}
        \includegraphics[width=\linewidth]{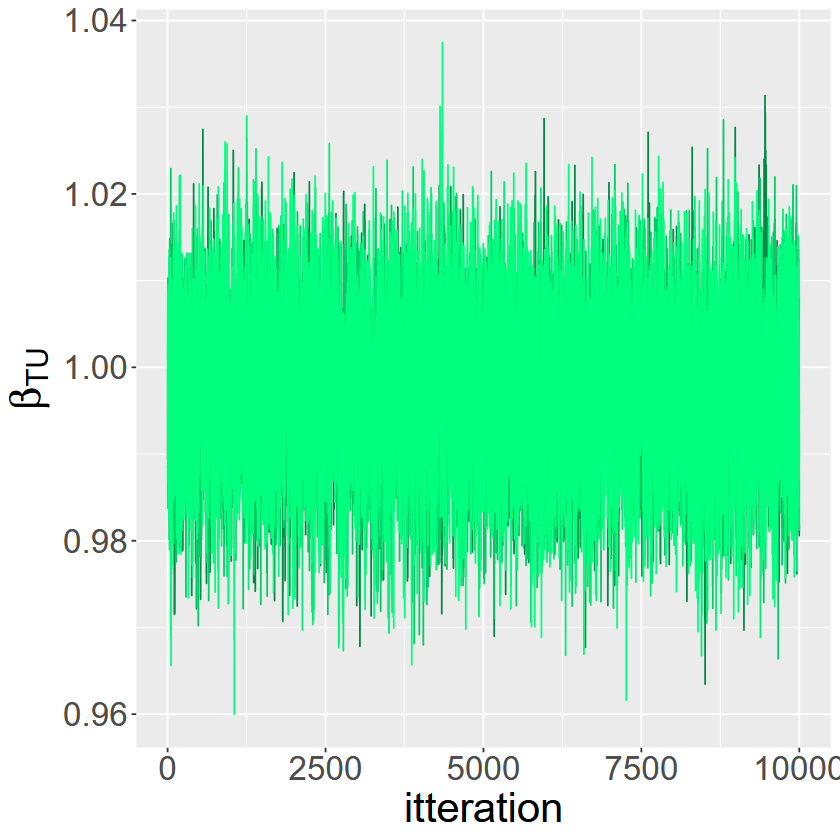}
        \caption{$\beta_{\tau\omega}$}
    \end{subfigure}
    \caption{Trace plots of the five hybrid Gompertz/Richards model fit MCMC chains.}
    \label{fig:Multi-Richards Traces}
\end{figure}

\begin{figure}
    \centering
    \begin{subfigure}{0.25\textwidth}
        \includegraphics[width=\linewidth]{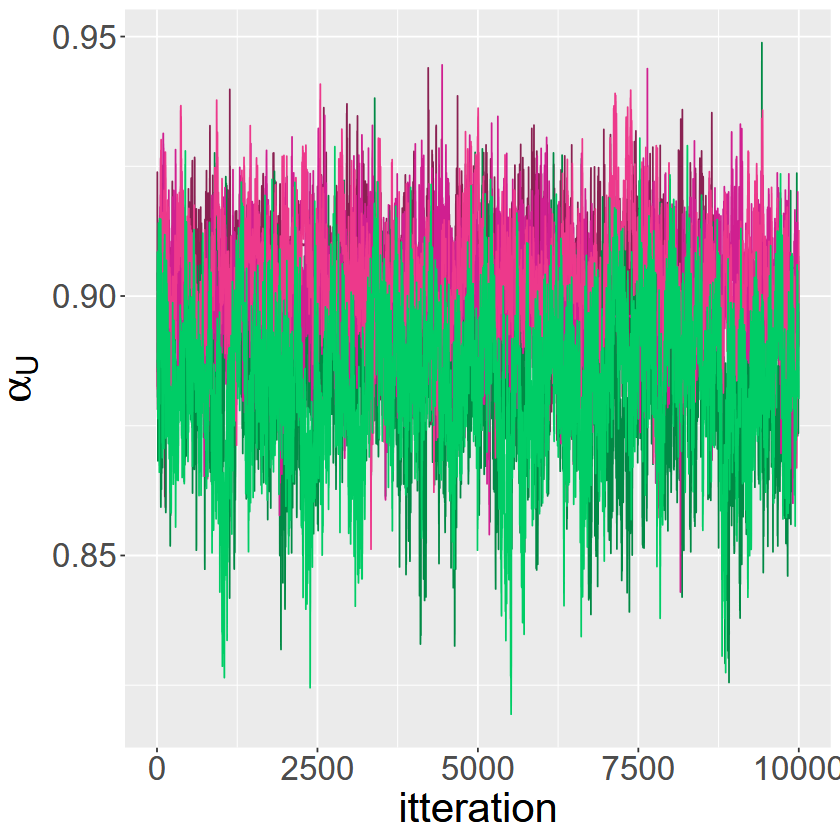}
        \caption{$\alpha_\omega$}
    \end{subfigure}
    ~
    \begin{subfigure}{0.25\textwidth}
        \includegraphics[width=\linewidth]{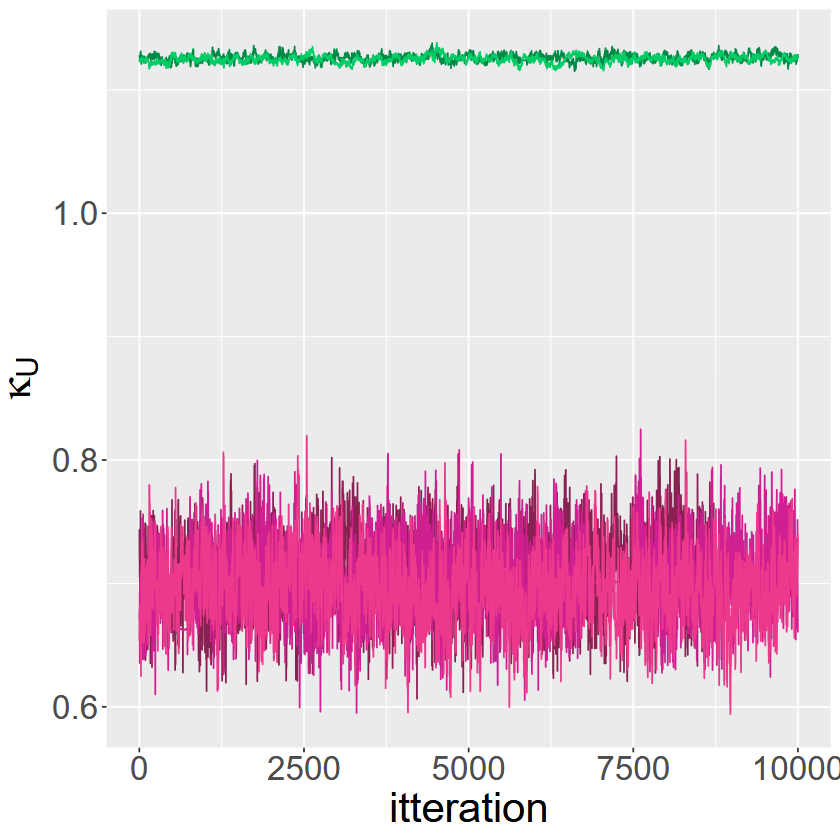}
        \caption{$\kappa_\omega$}
    \end{subfigure}
    ~
    \begin{subfigure}{0.25\textwidth}
        \includegraphics[width=\linewidth]{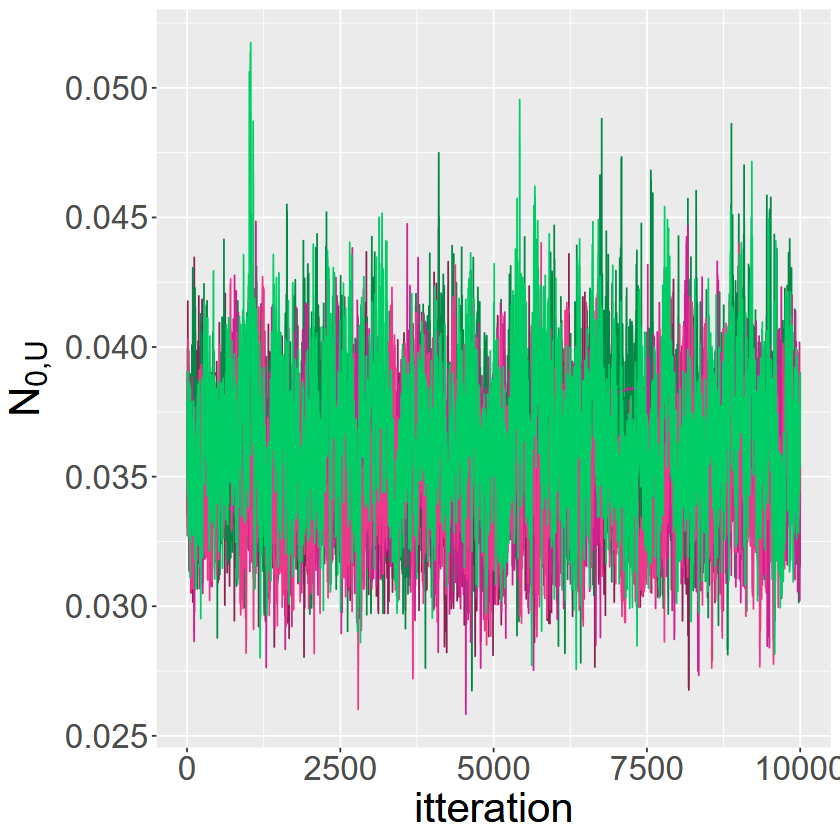}
        \caption{$c_\omega$}
    \end{subfigure} \\
    
    \begin{subfigure}{0.25\textwidth}
        \includegraphics[width=\linewidth]{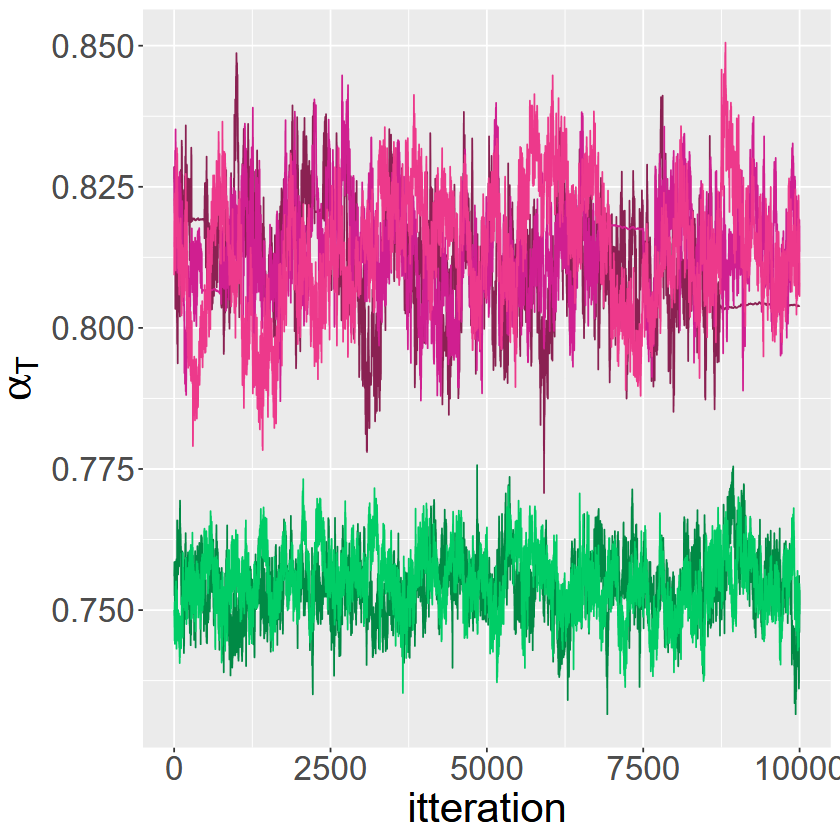}
        \caption{$\alpha_\tau$}
    \end{subfigure}
    ~
    \begin{subfigure}{0.25\textwidth}
        \includegraphics[width=\linewidth]{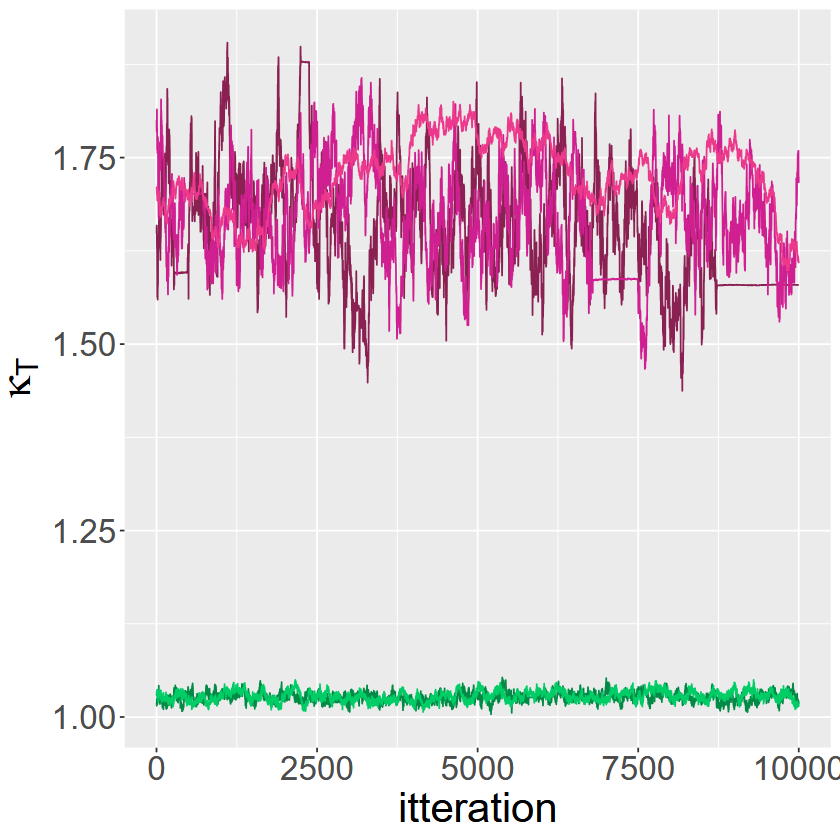}
        \caption{$\kappa_\tau$}
    \end{subfigure}
    ~
    \begin{subfigure}{0.25\textwidth}
        \includegraphics[width=\linewidth]{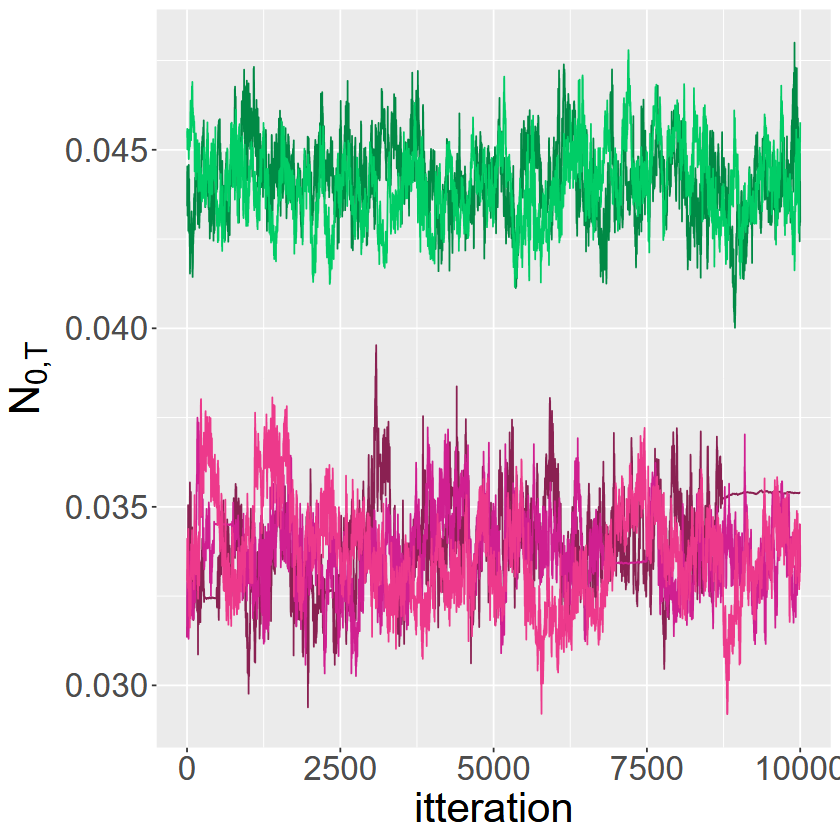}
        \caption{$c_\tau$}
    \end{subfigure} \\
    
    \begin{subfigure}{0.25\textwidth}
        \includegraphics[width=\linewidth]{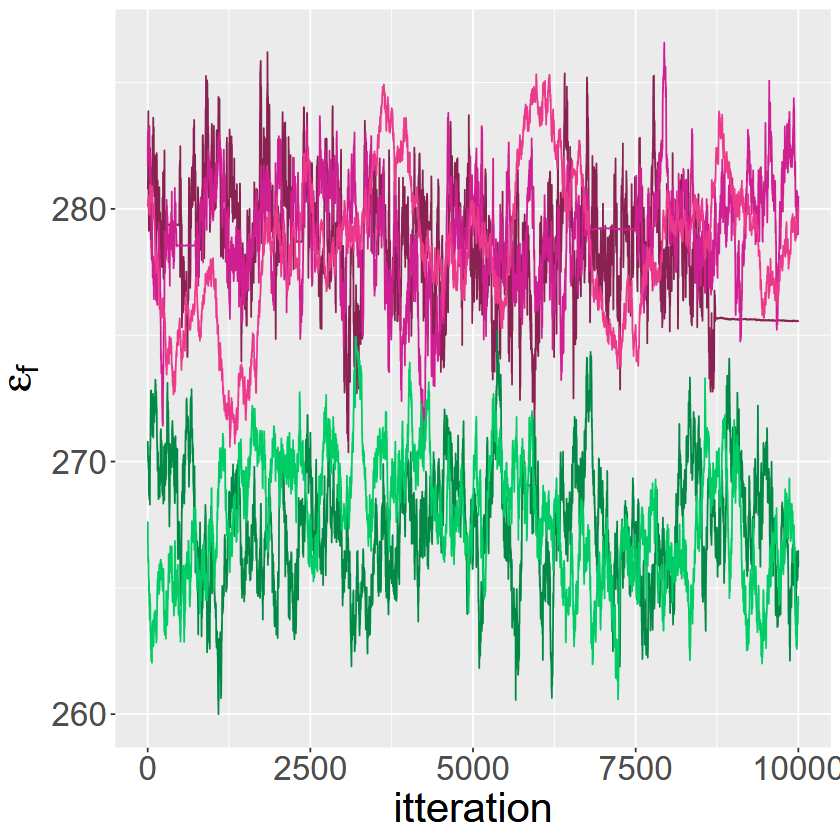}
        \caption{$\delta$}
    \end{subfigure}
    ~
    \begin{subfigure}{0.25\textwidth}
        \includegraphics[width=\linewidth]{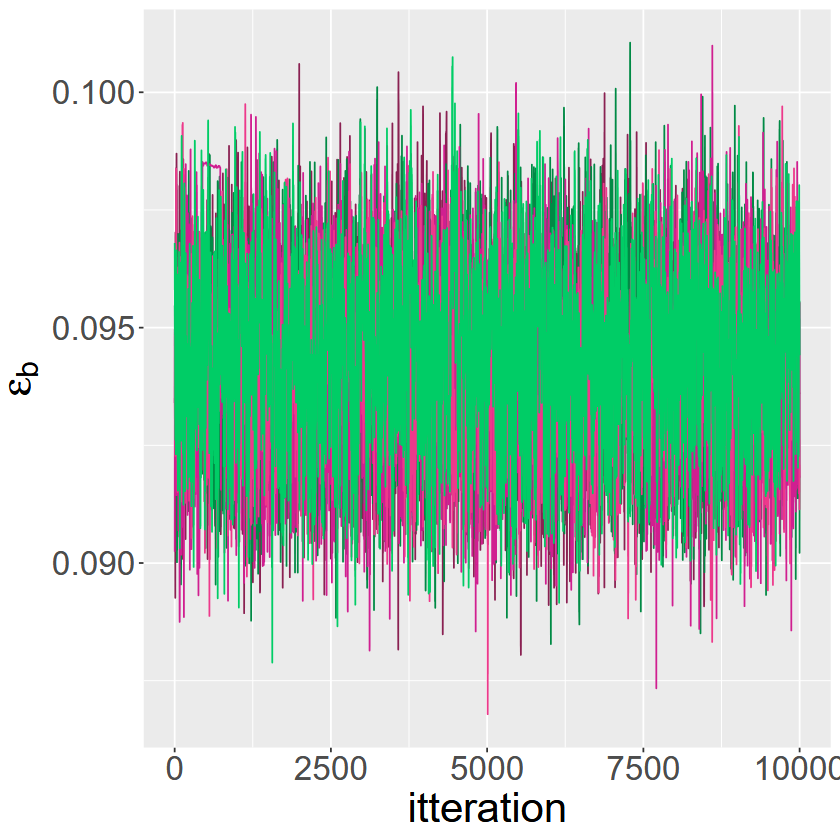}
        \caption{$\epsilon$}
    \end{subfigure} ~    
    \begin{subfigure}{0.25\textwidth}
        \includegraphics[width=\linewidth]{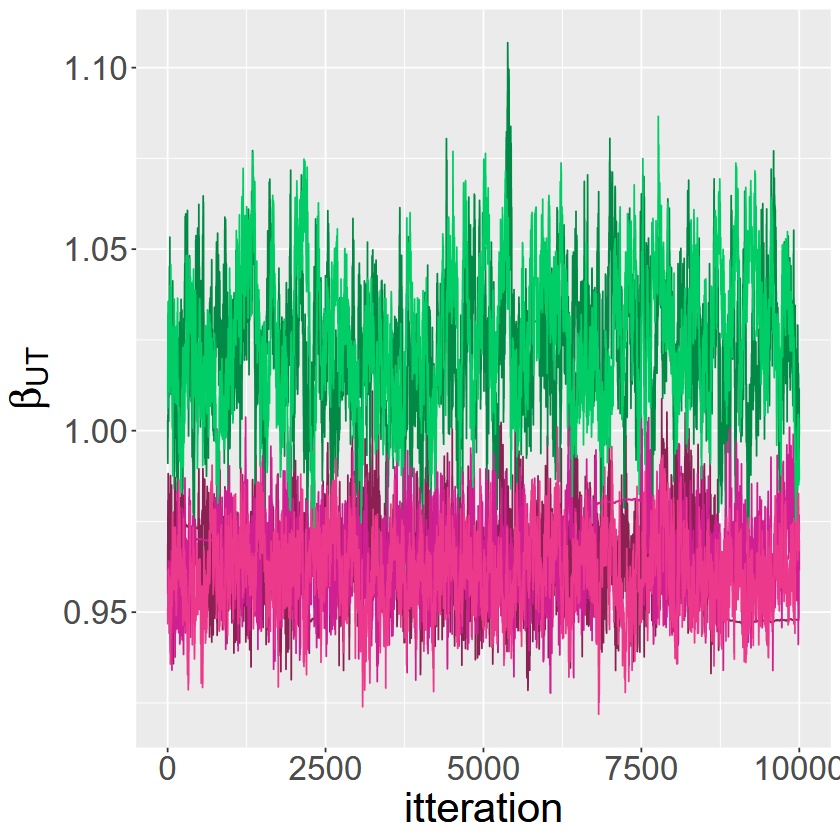}
        \caption{$\beta_{\omega\tau}$}
    \end{subfigure}\\
    \begin{subfigure}{0.25\textwidth}
        \includegraphics[width=\linewidth]{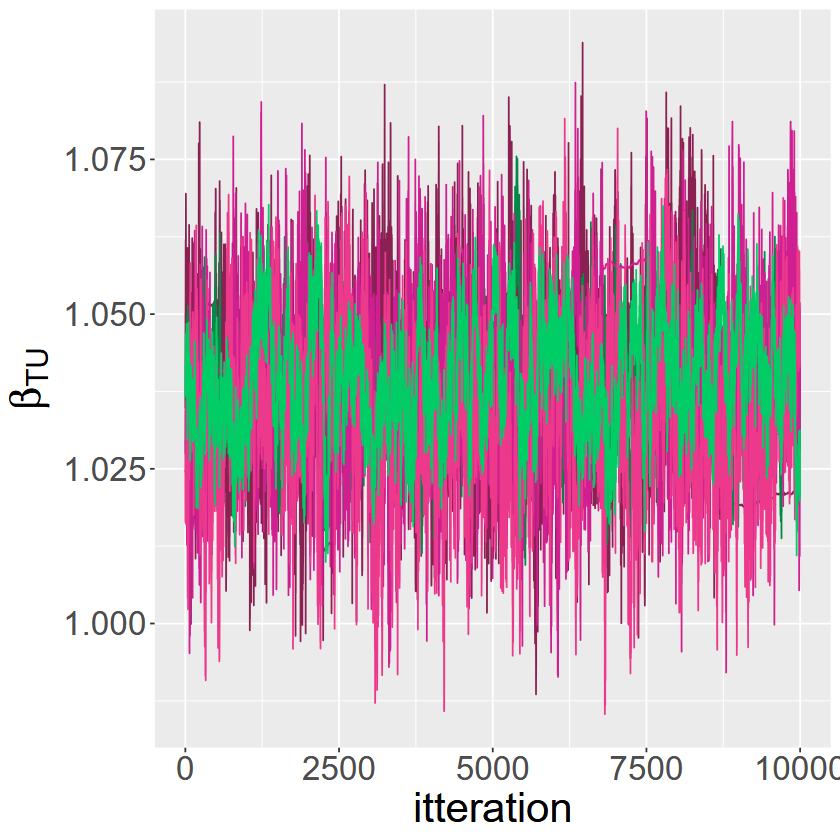}
        \caption{$\beta_{\tau\omega}$}
    \end{subfigure}
    \caption{Trace plots of the five Lotka-Volterra model fit MCMC chains.}
    \label{fig:Multi-LV Traces}
\end{figure}

\begin{figure}
    \centering
    \begin{subfigure}{0.25\textwidth}
        \includegraphics[width=\linewidth]{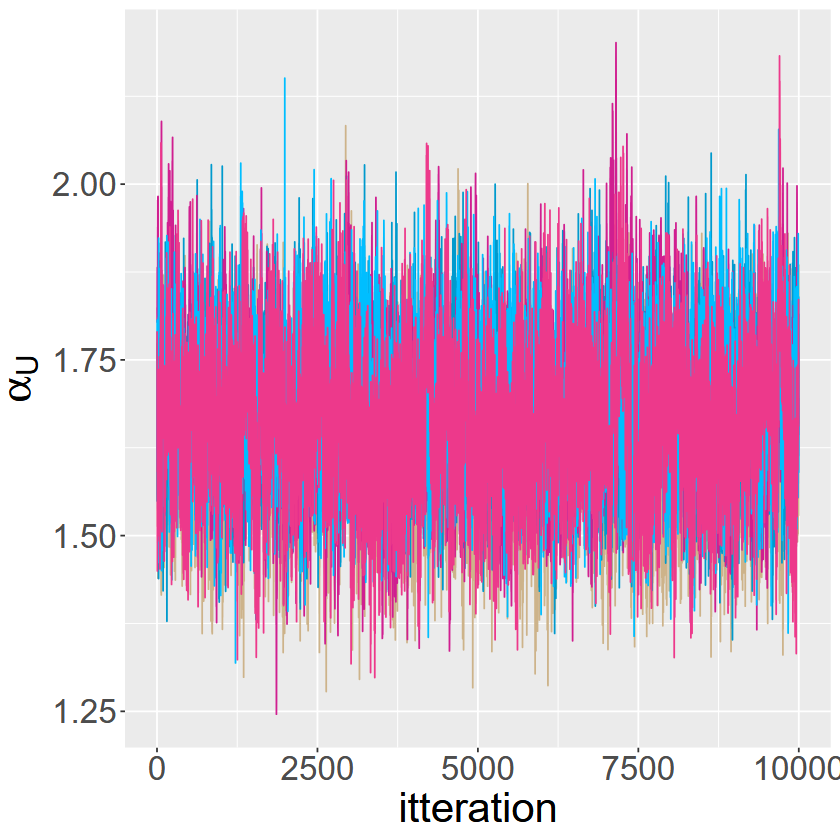}
        \caption{$\alpha_\omega$}
    \end{subfigure}
    ~
    \begin{subfigure}{0.25\textwidth}
        \includegraphics[width=\linewidth]{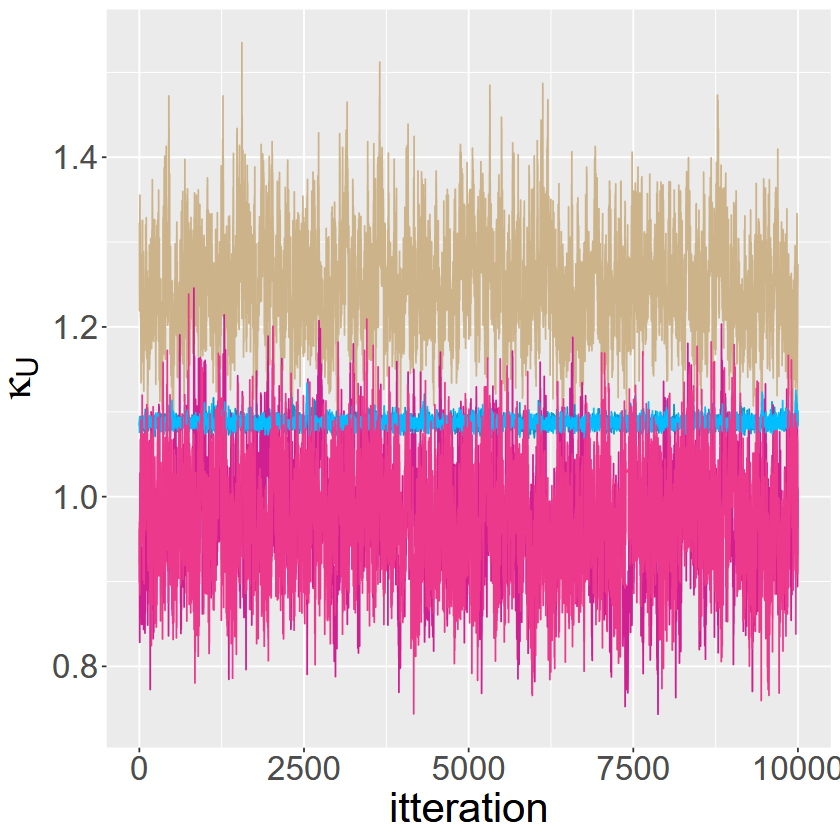}
        \caption{$\kappa_\omega$}
    \end{subfigure}
    ~
    \begin{subfigure}{0.25\textwidth}
        \includegraphics[width=\linewidth]{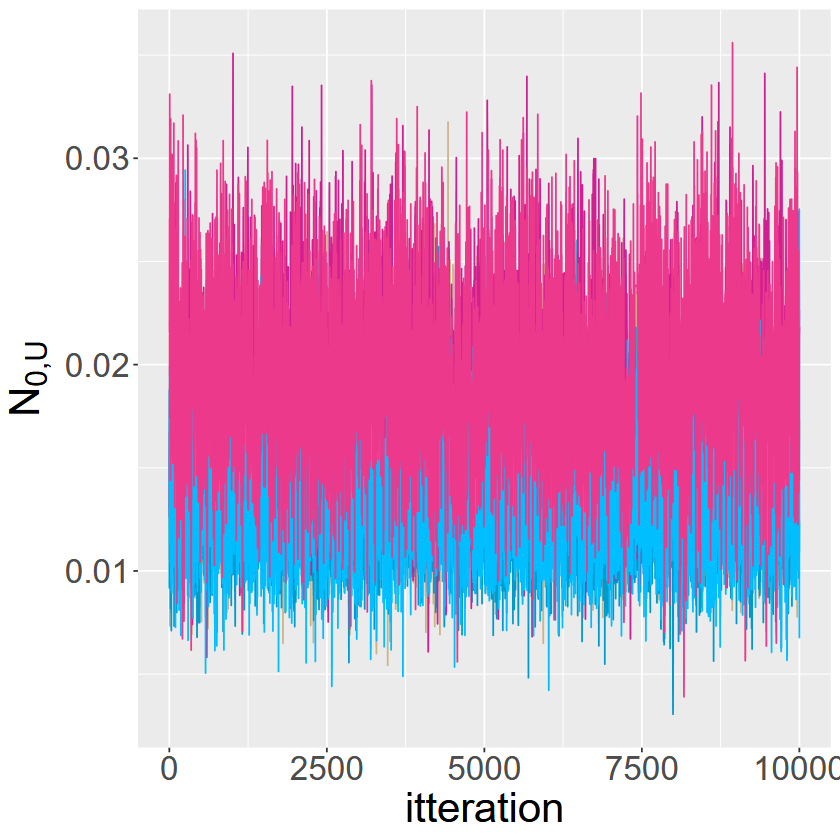}
        \caption{$c_\omega$}
    \end{subfigure} \\
    \begin{subfigure}{0.25\textwidth}
        \includegraphics[width=\linewidth]{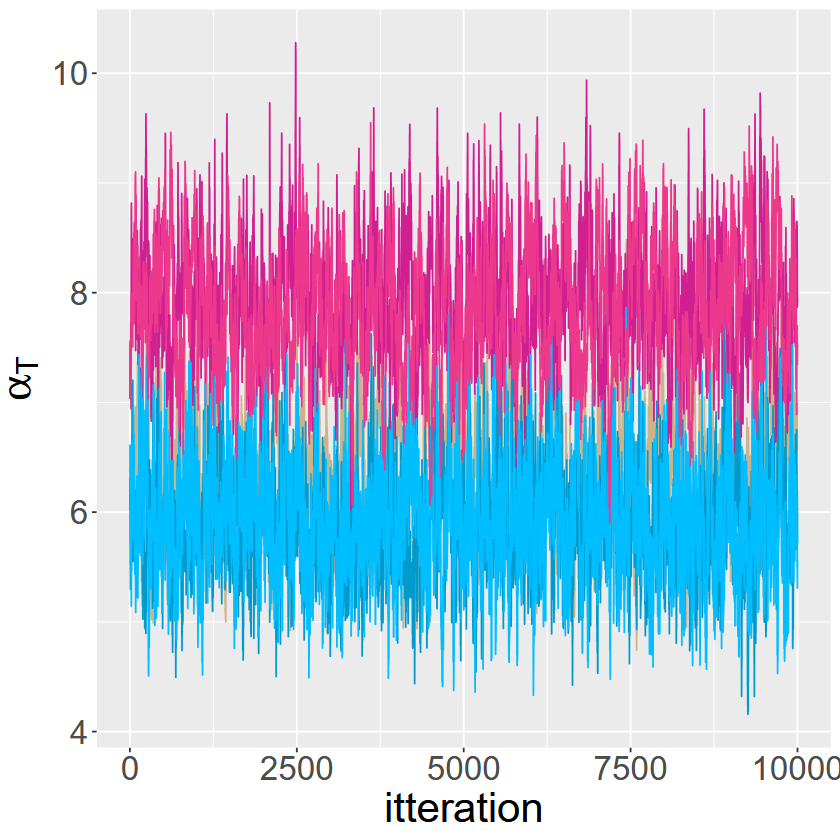}
        \caption{$\alpha_\tau$}
    \end{subfigure}
    ~
    \begin{subfigure}{0.25\textwidth}
        \includegraphics[width=\linewidth]{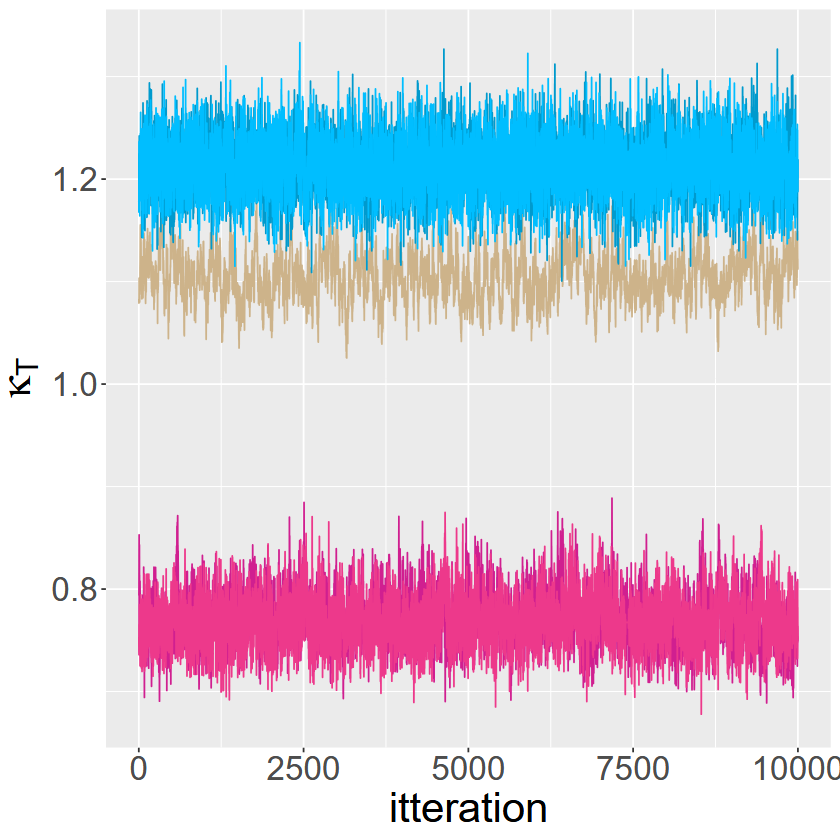}
        \caption{$\kappa_\tau$}
    \end{subfigure}
    ~
    \begin{subfigure}{0.25\textwidth}
        \includegraphics[width=\linewidth]{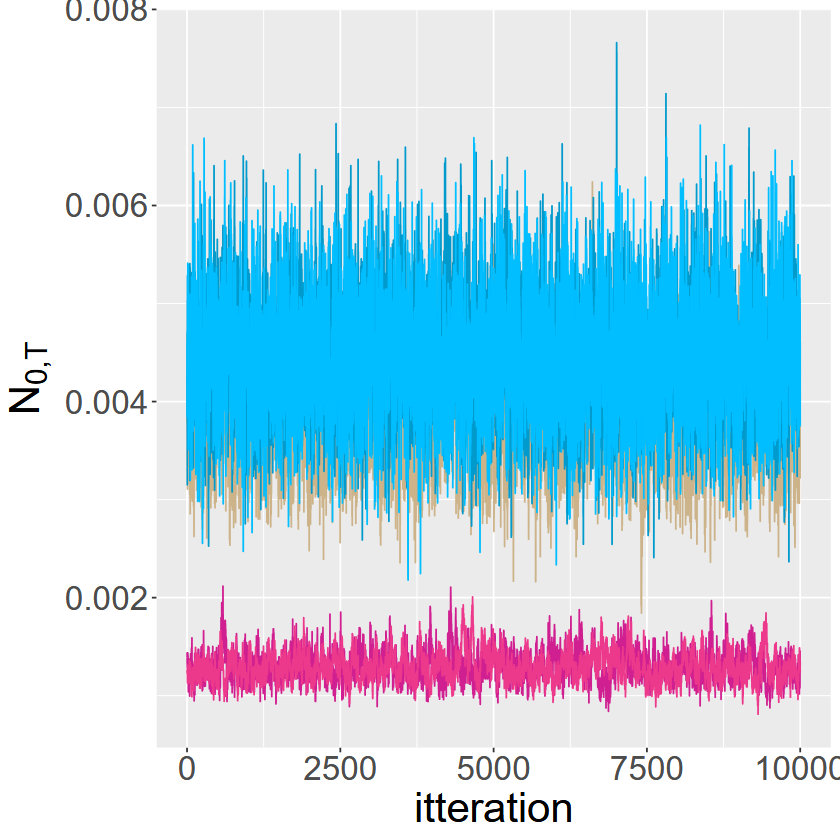}
        \caption{$c_\tau$}
    \end{subfigure} \\
    
    \begin{subfigure}{0.25\textwidth}
        \includegraphics[width=\linewidth]{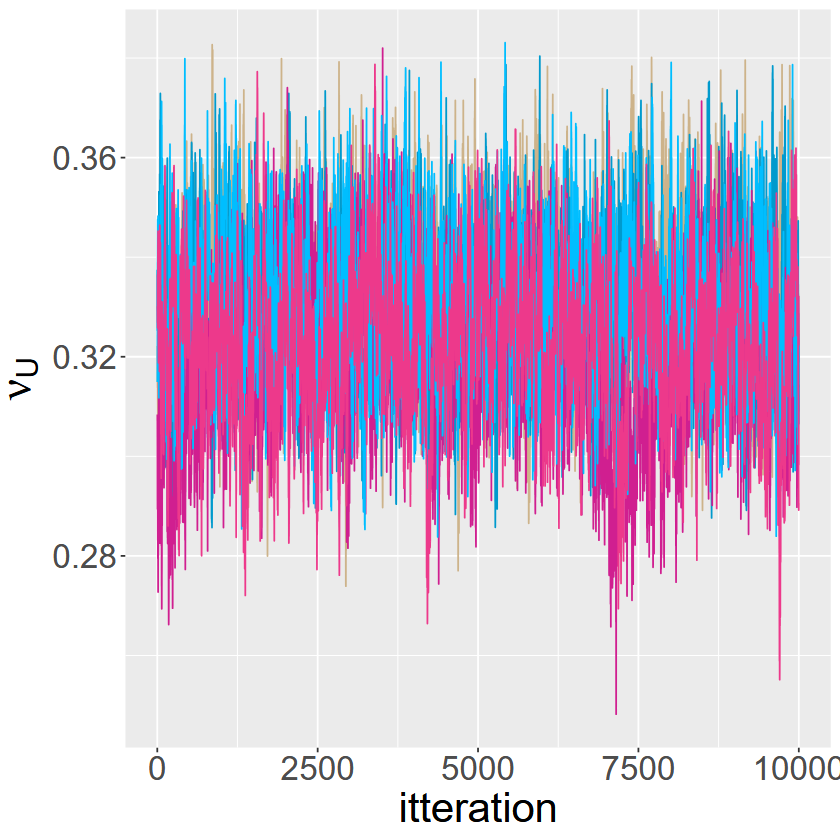}
        \caption{$\nu_\omega$}
    \end{subfigure}
    ~
        \begin{subfigure}{0.25\textwidth}
        \includegraphics[width=\linewidth]{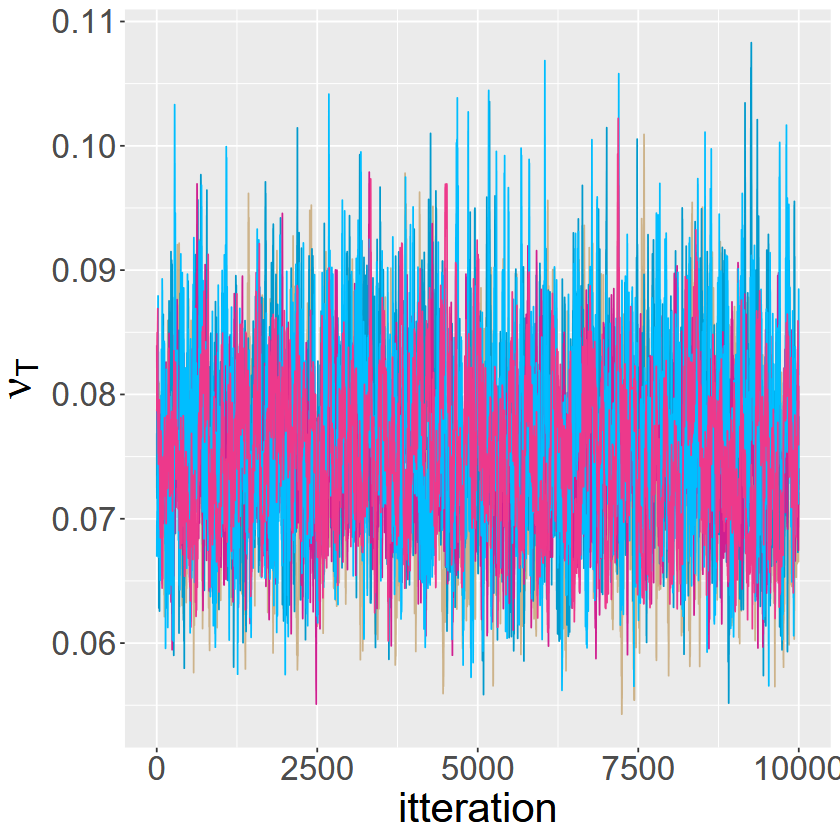}
        \caption{$\nu_\tau$}
    \end{subfigure}
    ~
    \begin{subfigure}{0.25\textwidth}
        \includegraphics[width=\linewidth]{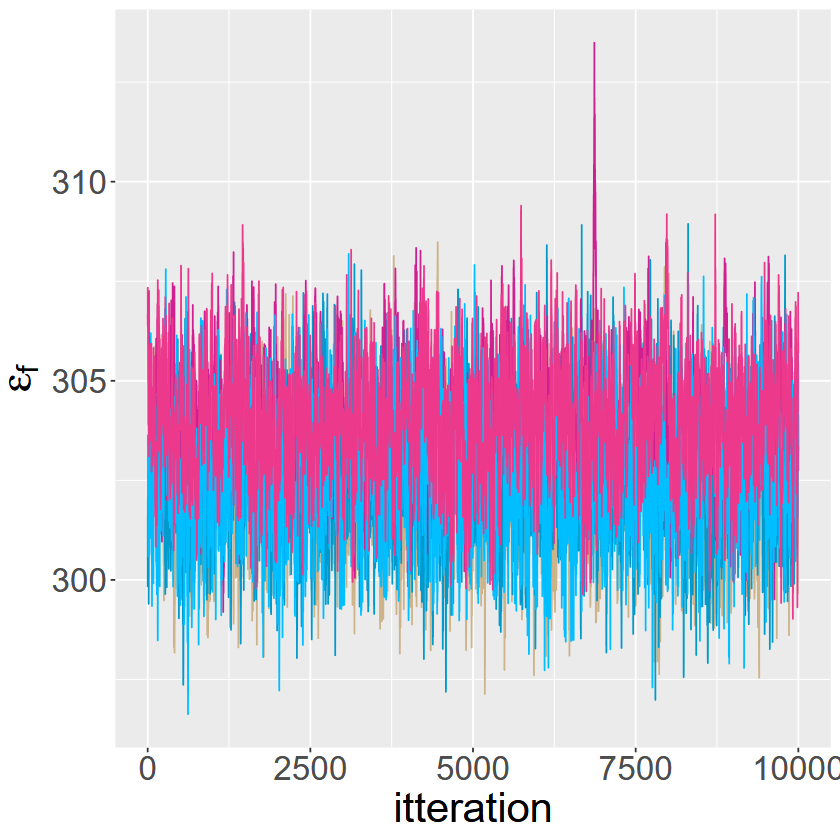}
        \caption{$\delta$}
    \end{subfigure}
    \\
    \begin{subfigure}{0.25\textwidth}
        \includegraphics[width=\linewidth]{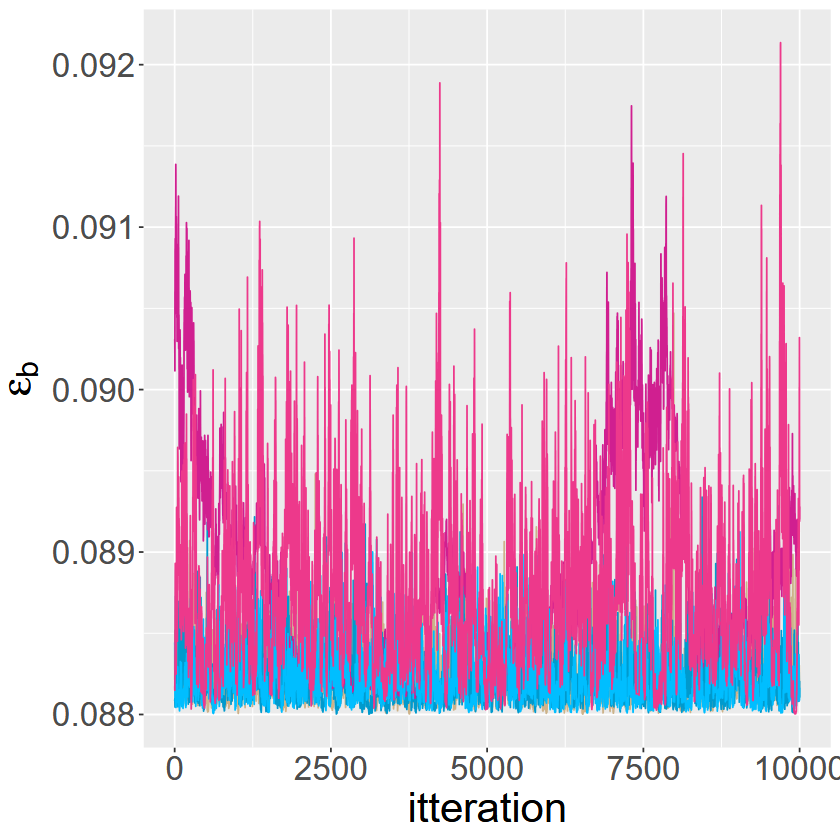}
        \caption{$\epsilon$}
    \end{subfigure}~
    \begin{subfigure}{0.25\textwidth}
        \includegraphics[width=\linewidth]{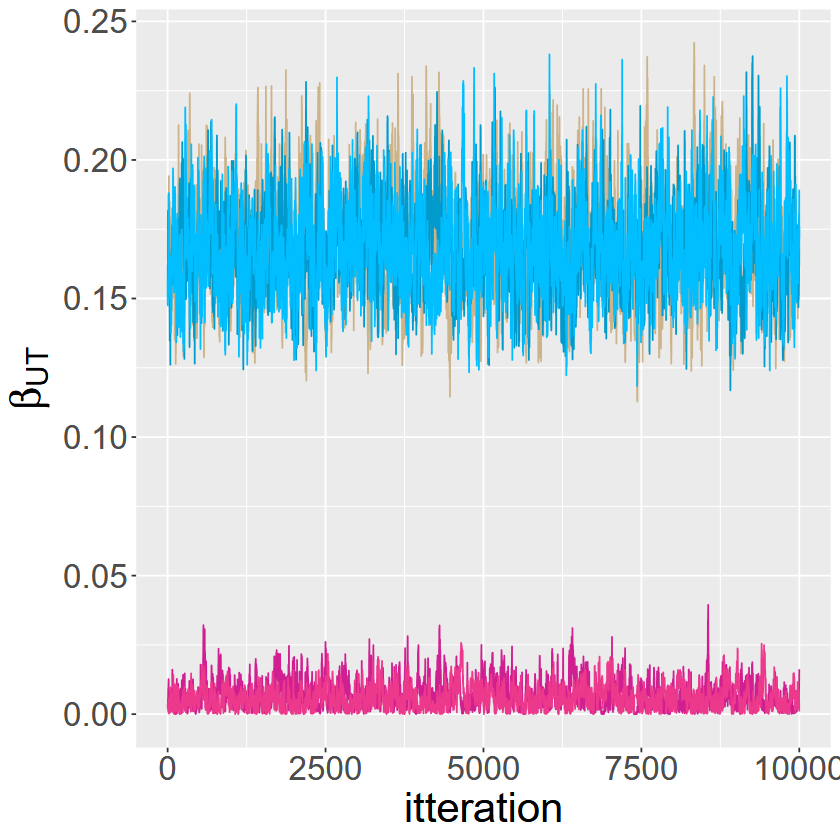}
        \caption{$\beta_{\omega\tau}$}
    \end{subfigure}~
    \begin{subfigure}{0.25\textwidth}
        \includegraphics[width=\linewidth]{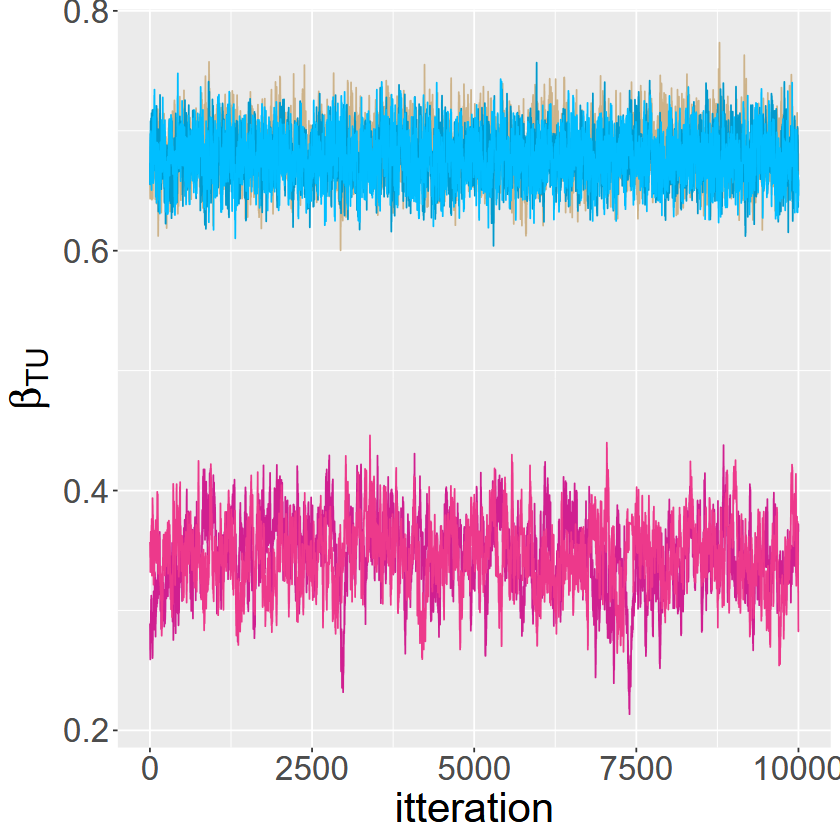}
        \caption{$\beta_{\tau\omega}$}
    \end{subfigure}
    \caption{Trace plots of the five Gilpin-Ayala model fit MCMC chains.}
    \label{fig:Ayala Traces}
\end{figure}

\begin{figure}
    \centering
    \begin{subfigure}{0.25\textwidth}
        \includegraphics[width=\linewidth]{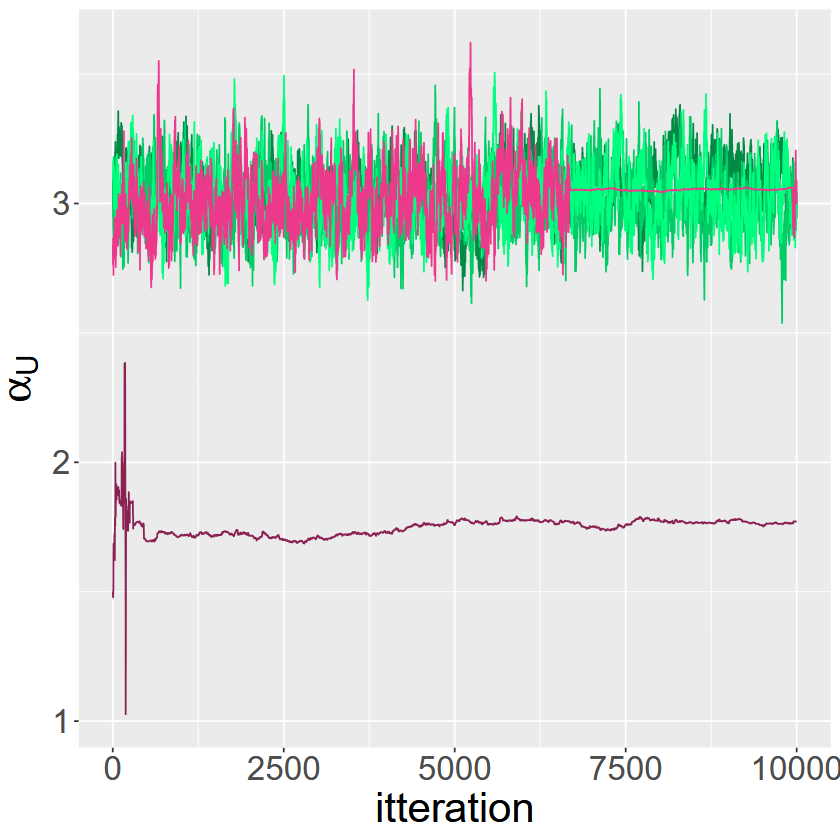}
        \caption{$\alpha_\omega$}
    \end{subfigure}
    ~
    \begin{subfigure}{0.25\textwidth}
        \includegraphics[width=\linewidth]{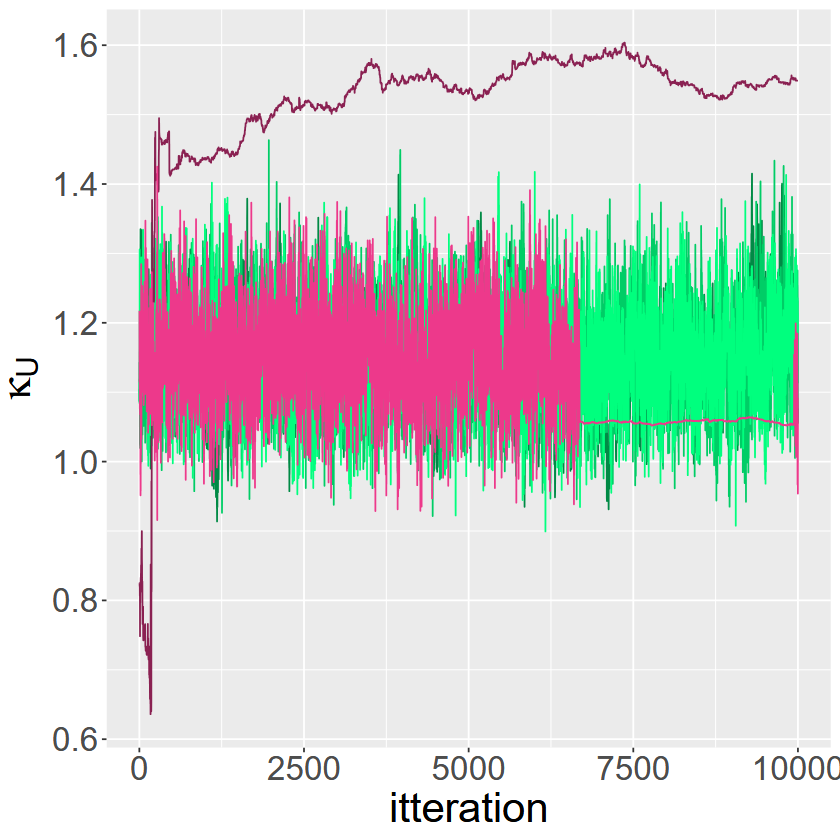}
        \caption{$\kappa_\omega$}
    \end{subfigure}
    ~
    \begin{subfigure}{0.25\textwidth}
        \includegraphics[width=\linewidth]{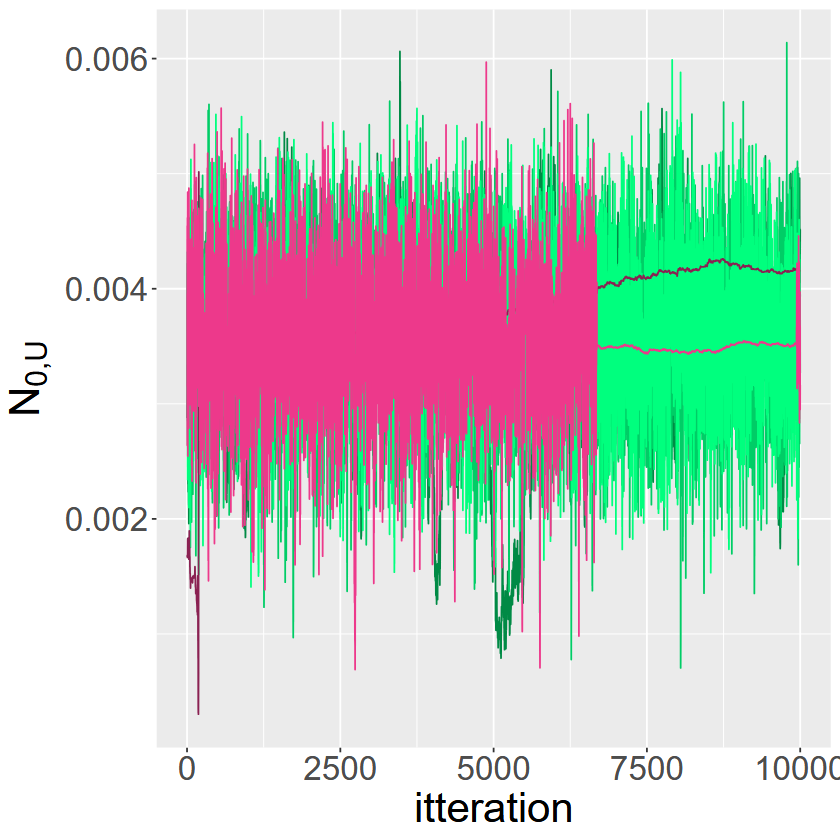}
        \caption{$c_\omega$}
    \end{subfigure} \\
    \begin{subfigure}{0.25\textwidth}
        \includegraphics[width=\linewidth]{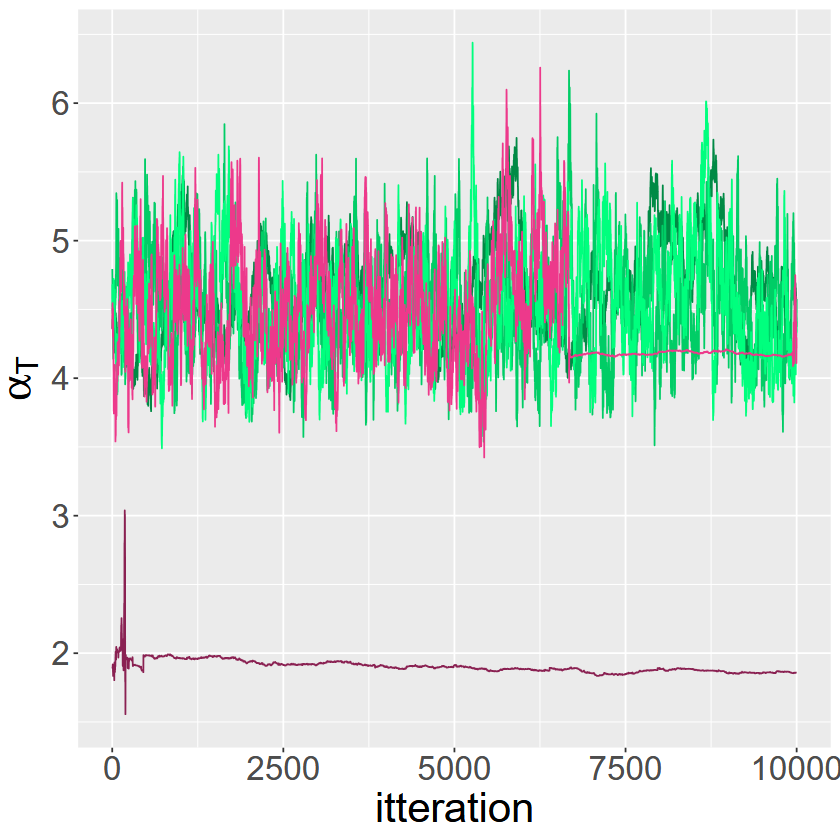}
        \caption{$\alpha_\tau$}
    \end{subfigure}
    ~
    \begin{subfigure}{0.25\textwidth}
        \includegraphics[width=\linewidth]{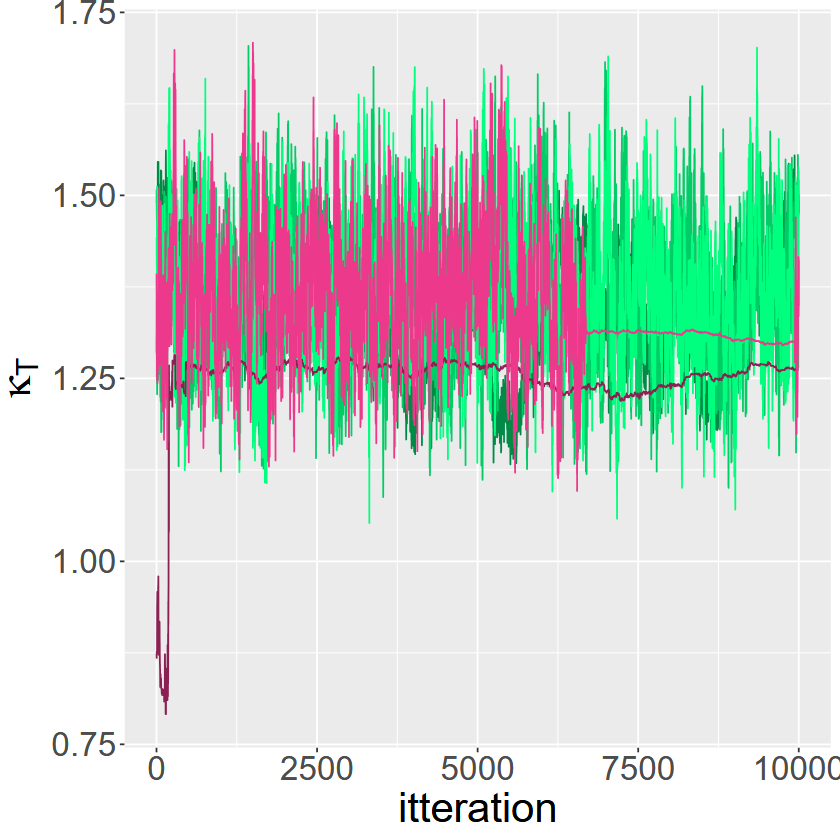}
        \caption{$\kappa_\tau$}
    \end{subfigure}
    ~
    \begin{subfigure}{0.25\textwidth}
        \includegraphics[width=\linewidth]{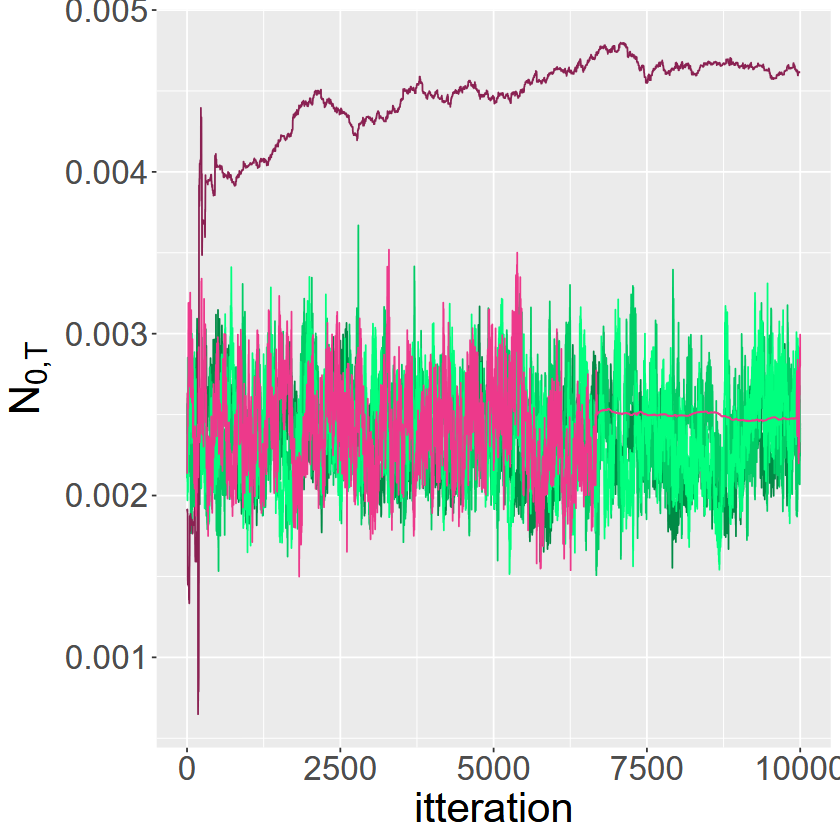}
        \caption{$c_\tau$}
    \end{subfigure} \\
    
    \begin{subfigure}{0.25\textwidth}
        \includegraphics[width=\linewidth]{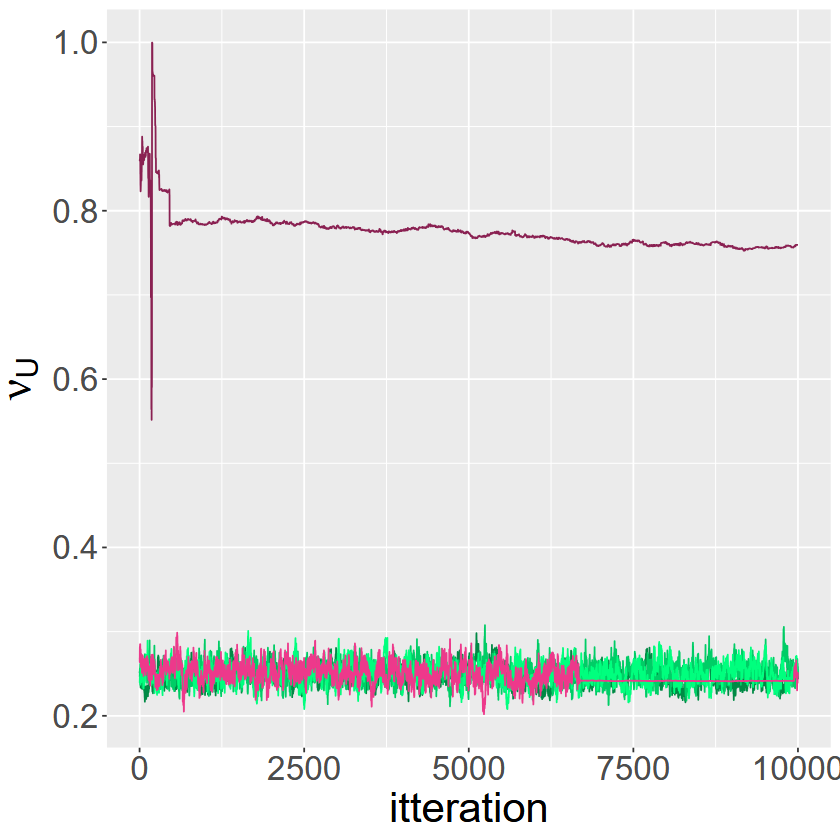}
        \caption{$\nu_\omega$}
    \end{subfigure}
    ~
        \begin{subfigure}{0.25\textwidth}
        \includegraphics[width=\linewidth]{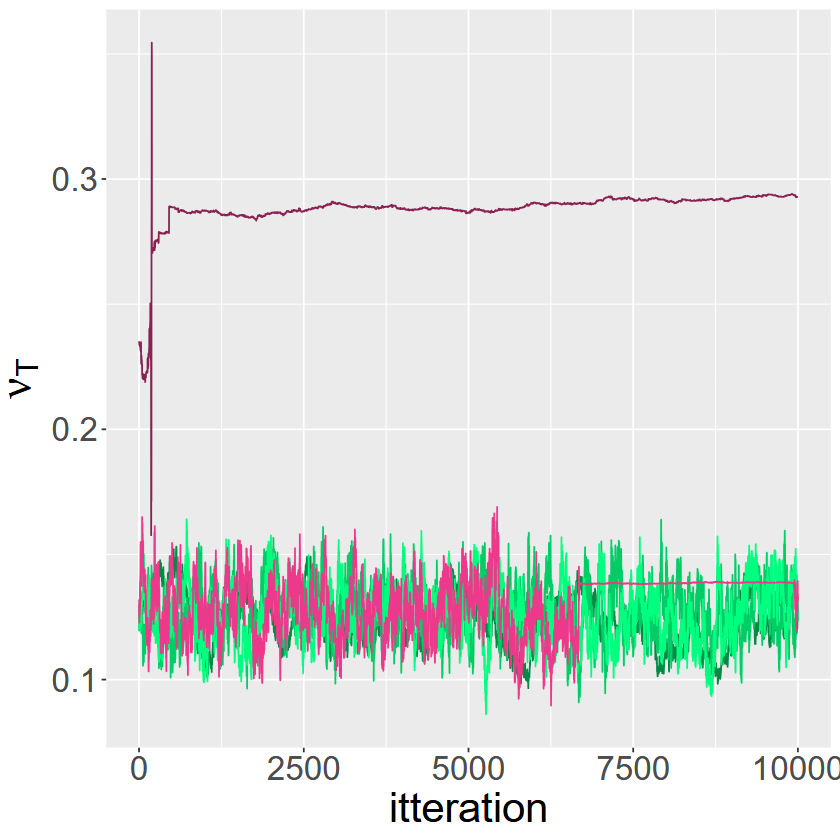}
        \caption{$\nu_\tau$}
    \end{subfigure}
    ~
    \begin{subfigure}{0.25\textwidth}
        \includegraphics[width=\linewidth]{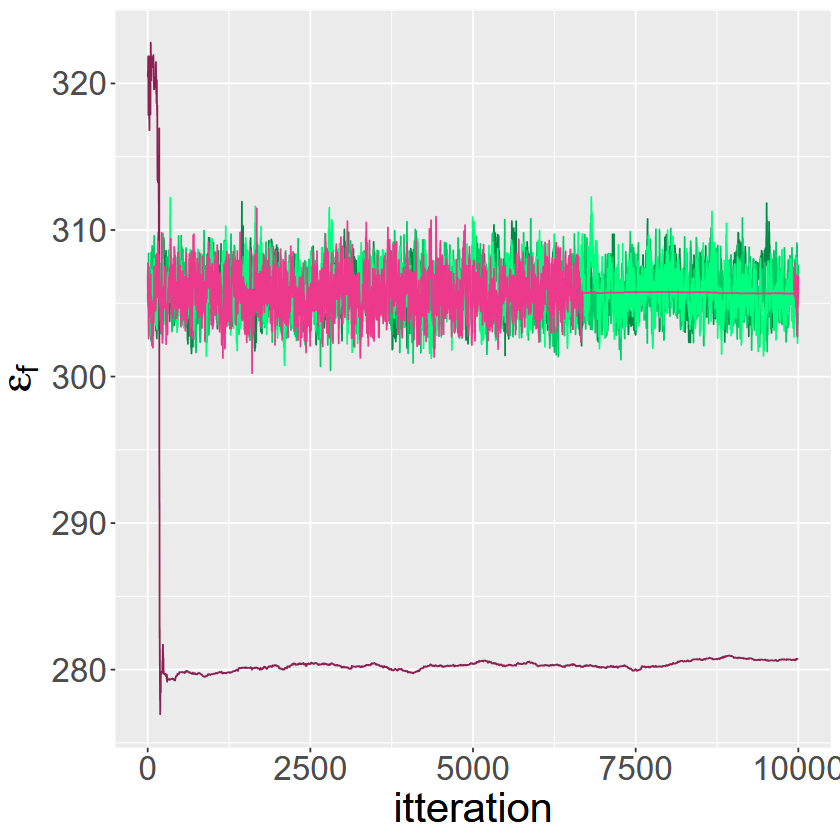}
        \caption{$\delta$}
    \end{subfigure}
    \\
    \begin{subfigure}{0.25\textwidth}
        \includegraphics[width=\linewidth]{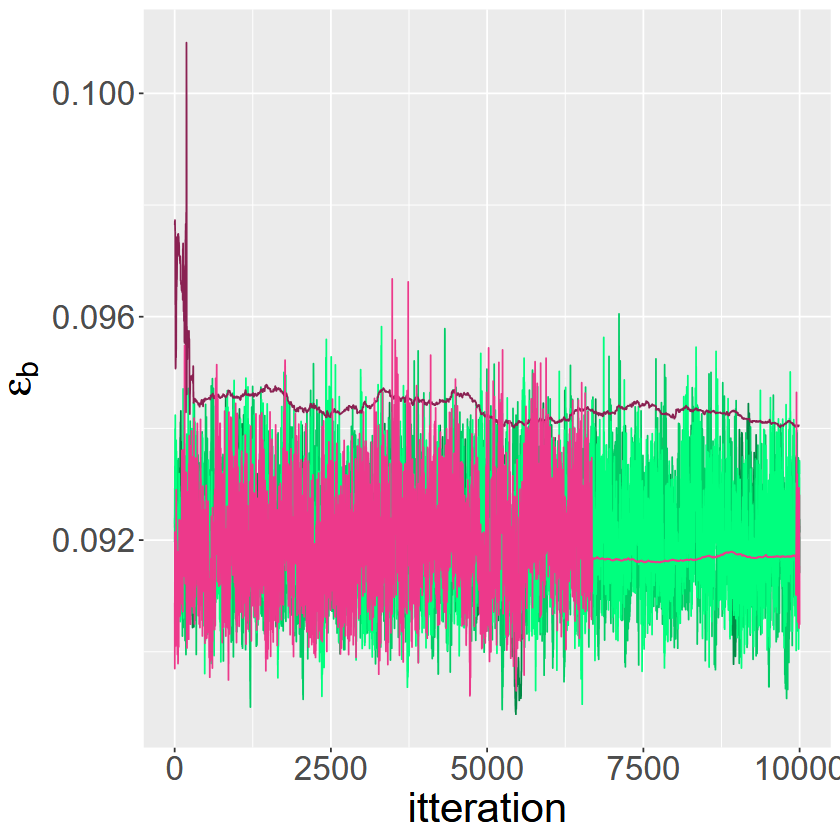}
        \caption{$\epsilon$}
    \end{subfigure}~
        \begin{subfigure}{0.25\textwidth}
        \includegraphics[width=\linewidth]{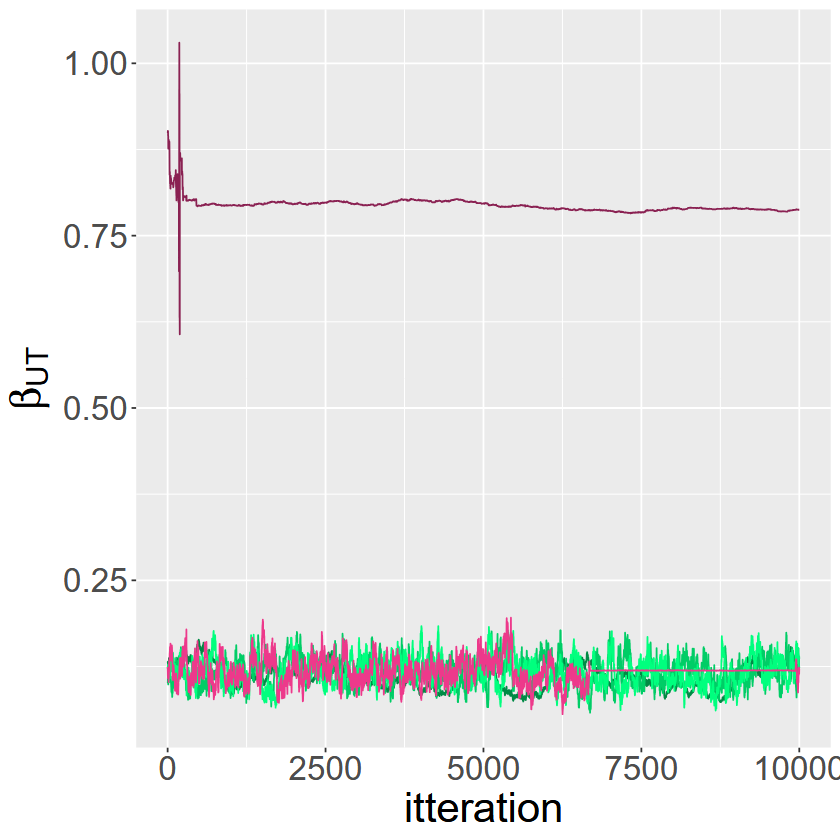}
        \caption{$\beta_{\omega\tau}$}
    \end{subfigure}~
    \begin{subfigure}{0.25\textwidth}
        \includegraphics[width=\linewidth]{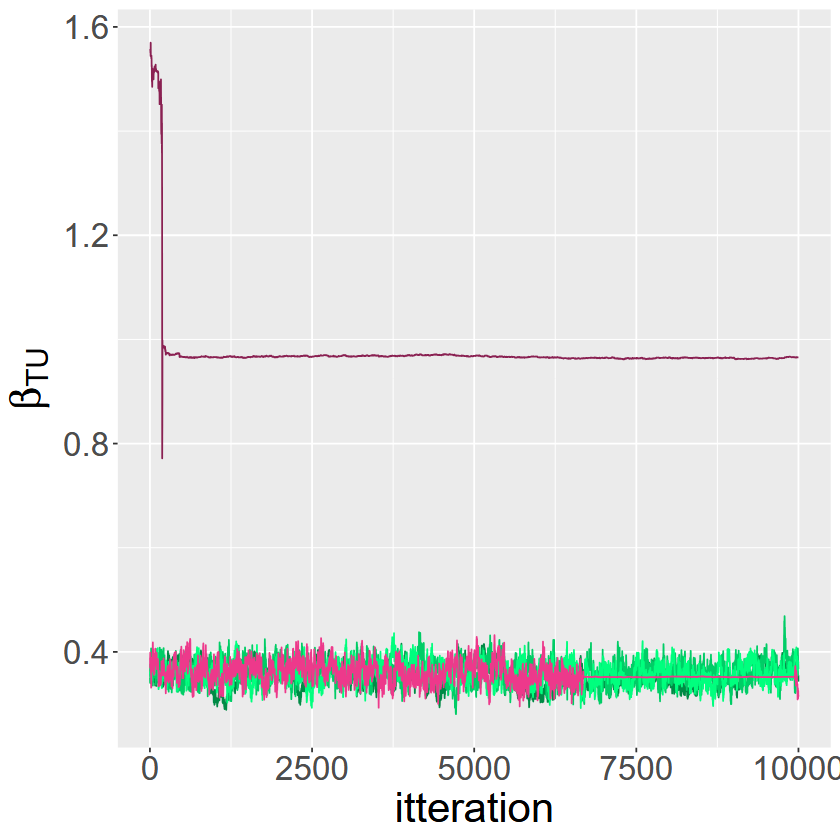}
        \caption{$\beta_{\tau\omega}$}
    \end{subfigure}
    \caption{Trace plots of the five Ram \it et al. \rm model fit MCMC chains.}
    \label{fig:Ram Traces}
\end{figure}

\FloatBarrier
Figures~\ref{fig:Multi-Richards Traces},~\ref{fig:Multi-LV Traces},~\ref{fig:Ayala Traces} and~\ref{fig:Ram Traces} show the traces for the fitted parameters in the hybrid Richards/Gompertz model, Lotka-Volterra model, Gilpin-Ayala model and the model by Ram \it et al. \rm respectively. Five traces of length 10,000 are used in each case and are shown after their initial burn-in period of 2500 steps. All trace plots satisfied the Gelman-Rubin convergence diagnostics~\cite{gelman_inference_1992} in spite of some traces clearly representing bad fits.

Figure~\ref{fig:Multi-Richards Traces} shows that our hybrid Richards/Gompertz model consistently converged for all five chains.  
Figure~\ref{fig:Multi-LV Traces} shows inconsistency between some of the traces for the Lotka-Volterra model. The three dark pink traces found a separate local maximum from the two green traces. We reject the dark pink traces for having values of $\kappa_\omega$ and $\kappa_\tau$ which are inconsistent with the single species fits and our presented results consist of only the two green traces. It is possible that with further refinement of the priors, the consistency of convergence could be improved. However, this primarily reflects that the underlying logistic model is a relatively crude representation of the data, particularly of the initial concentrations (see section~\ref{C}).

The three colours in figure~\ref{fig:Ayala Traces} represent three modes that the five chains converged to, all of which are rejected. The pink chains present values of $\kappa$ which are much lower than the single-species model, and the parameter $\beta_{\omega\tau}$ is interacting with the hard bound at $0$. The blue and brown chains are mostly consistent with each other, with the exception of $\kappa$ values. The brown chains have $\kappa_\omega > \kappa_\tau$, which is consistent with single-species posteriors, whereas the blue chains do not. However, both the blue and brown chains are clearly constrained by the hard boundary set on $\epsilon$, and thus have not found a genuine maximum liklihood for the Gilpin-Ayala model.

Figure~\ref{fig:Ram Traces} shows consistency between three chains for the Ram \textit{et al.} model. A further chain showed consistency but then got stuck in a local maximum. mostly converged to a single distribution. Our presented results are based on the three consistent green chains. 

\end{document}